\documentclass[aps,prb,superscriptaddress,10pt]{revtex4-2}
\usepackage[utf8]{inputenc}
\usepackage[T1]{fontenc}
\usepackage{threeparttable}
\usepackage{booktabs}
\usepackage{multirow}
\usepackage{graphicx}
\usepackage{dcolumn}
\usepackage{bookmark}
\usepackage{xcolor}
\usepackage{amsmath,amssymb,bm}
\usepackage{makecell}
\begin{document}

\title{Co-designing interatomic potentials with molecular dynamics shifts the accuracy--speed Pareto frontier}

\author{Yongchao Wu}
\email{yongchao.wu@aalto.fi}
\affiliation{CSM group, Department of Applied Physics, Aalto University, P.O. Box 15600, 00076 Aalto, Espoo, Finland}

\author{Xiaoya Chang}
\affiliation{MSP group, Department of Applied Physics, Aalto University, P.O. Box 15600, 00076 Aalto, Espoo, Finland}

\author{Tero M\"{a}kinen}
\affiliation{CSM group, Department of Applied Physics, Aalto University, P.O. Box 15600, 00076 Aalto, Espoo, Finland}

\author{Amin Esfandiarpour}
\affiliation{NOMATEN Centre of Excellence, National Centre for Nuclear Research, A. Soltana 7 St., 05-400 Otwock, Poland}

\author{Tapio Ala-Nissila}
\affiliation{MSP group, Department of Applied Physics, Aalto University, P.O. Box 15600, 00076 Aalto, Espoo, Finland}
\affiliation{{Interdisciplinary Centre for Mathematical Modelling and Department of Mathematical Sciences, Loughborough University, Loughborough, Leicestershire LE11 3TU, United Kingdom}}

\author{Mikko Alava}
\email{mikko.alava@aalto.fi}
\affiliation{CSM group, Department of Applied Physics, Aalto University, P.O. Box 15600, 00076 Aalto, Espoo, Finland}

\date{\today}

\begin{abstract}
Machine-learned interatomic potentials trained across the periodic table approach
quantum-mechanical accuracy, yet their computational and memory costs limit simulations
to relatively short time and length scales. These costs are often regarded as inherent
to high accuracy, but here we show that they partly arise from designing potentials
independently of their simulation engines. We introduce MIRAP, a family of universal
interatomic potentials co-designed with a GPU-accelerated molecular dynamics engine,
combining efficient, memory-saving computational operations with runtime specialisation
of trained models. Trained on OMat24, MIRAP runs up to 80 times faster than potentials
of the same accuracy on the same GPU and enables simulations of more than ten billion
atoms on 128 GPUs. Across diverse datasets, MIRAP matches or surpasses the accuracy of
existing models for materials discovery, molecules and alloys. Our results show that
model–engine co-design can substantially improve the computational efficiency and
scalability of accurate universal interatomic potentials.
\end{abstract}

\maketitle

Molecular dynamics (MD) with machine-learned interatomic potentials (MLIPs) offers
near-quantum-mechanical accuracy at length and time scales inaccessible to density
functional theory (DFT)~\cite{behler2007generalized,bartok2010gaussian,zhang2018deep}.
Universal potentials, trained on millions of DFT calculations, carry this accuracy across
the periodic table without additional training data~\cite{chen2022universal,deng2023chgnet,batatia2023foundation,
barrosoluque2026open,wood2025uma}.
Their accuracy has improved with equivariant message-passing
networks~\cite{batzner2022e3,batatia2022mace,liao2024equiformerv2,fu2025learning}, which
combine high-order spherical-harmonic features through tensor products on every edge over
several layers.
In MD these choices are costly: tensor products can dominate the runtime~\cite{lee2025flashtp},
edge features can take megabytes of memory per atom, and each layer widens the interatomic
dependencies and the communication in parallel
simulations~\cite{musaelian2023learning,park2024scalable}.
Many such models can therefore hold only thousands to tens of thousands of atoms on a GPU, far
below the millions to billions needed to study phenomena at larger length scales, such as plasticity, fracture, solidification or
radiation damage.

Two lines of research have extended
MLIP-based
MD to larger scales.
Potentials built on local descriptors, such as SNAP, ACE and
NEP~\cite{thompson2015spectral,ralf2019atomic,fan2021neuroevolution}, have run simulations of
tens of billions to more than a trillion atoms~\cite{nguyencong2021billion,suo2026trillion},
but their compact functional forms have generally been less accurate than message-passing
architectures~\cite{musaelian2023learning}.
Other studies accelerate more expressive architectures: Allegro removes message passing to reach
$10^8$ atoms~\cite{musaelian2023learning}, other models reduce the cost of
tensor products~\cite{passaro2023reducing}, and fused kernels, compilation and dedicated
inference engines speed up existing models
several-fold~\cite{lee2025flashtp,kavanagh2026fast,fu2026train}.
DPA4C goes further and designs a compact equivariant potential together with its GPU
operators, which places it at the high-throughput end of the accuracy--speed
frontier~\cite{li2026dpa4c}.
Yet models trained on the same data to comparable accuracy still differ in MD speed by more
than an order of magnitude, far more than the several-fold gains from optimising the
execution of a fixed architecture.

This disparity partly reflects how interatomic potentials are designed.
Apart from potentials such as NEP, developed alongside their MD implementation, most models
are built in deep-learning frameworks as graphs of generic tensor operations for training on
batches of small structures and implemented in MD later.
In MD, however, each step evaluates one large configuration whose composition usually stays
fixed, and the memory per atom, rather than the arithmetic, sets the largest system that fits.
Operations that are efficient in training, such as batched tensor products on every edge, can
then become bottlenecks, while fixed contraction patterns and known compositions remain
unexploited.
In deep learning, algorithms designed around the GPU memory hierarchy have expanded the range
of practical models~\cite{dao2022flashattention,hooker2021hardware}.
For MLIPs, model--engine co-design has so far produced compact potentials at the
high-throughput end of the frontier. Whether it can also speed up models as accurate as
equivariant message-passing networks remains an open question.

Here we address this problem with MIRAP (moment-invariant radial--angular potential), a family
of universal interatomic potentials co-designed with a GPU-resident MD engine in
LAMMPS~\cite{lammps} using Kokkos~\cite{trott2022kokkos}.
Fixed patterns of many-body contractions are compiled into straight-line GPU code; a fitting
network shared by all elements runs as dense matrix products on tensor
cores~\cite{ootomo2022recovering}; composition-gated experts~\cite{wood2025uma} merge into one
network for the simulated composition; and chunked evaluation keeps the memory per atom
constant.
With message-passing layers built on the same descriptor, the family spans five tiers, from
MIRAP-S, which runs as fast as local-descriptor potentials, to the equivariant MIRAP-X.
Trained on OMat24, the tiers lie on the accuracy--speed frontier, run up to 80 times faster than
models of comparable accuracy on the same GPU and simulate more than ten billion atoms on
128 GPUs; on datasets for materials discovery, molecules and alloys, they match or surpass
published models trained on the same data.
This demonstrates that the cost--accuracy barrier can be substantially lowered by co-designing an MLIP with its simulation engine.

\section{Results}

\subsection{A potential designed with its MD engine}
\begin{figure}[tbp]
\centering
\includegraphics[width=\textwidth]{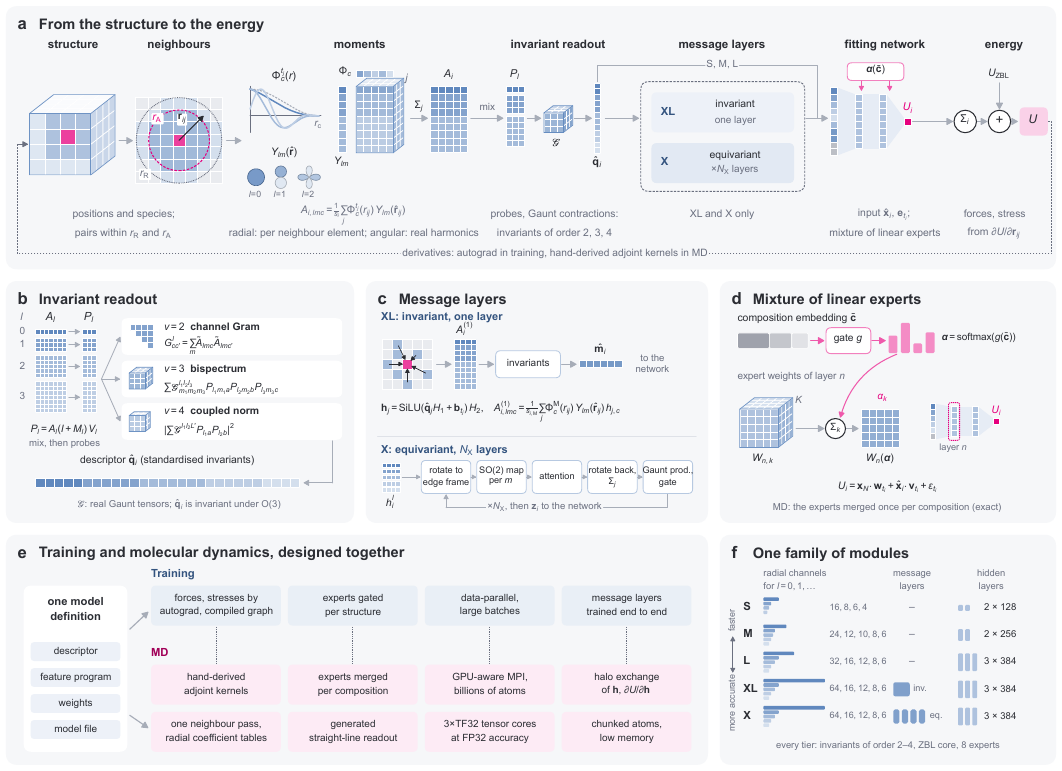}
\caption{\textbf{The MIRAP family.} \textbf{a}, From the structure to the energy. The neighbours of atom $i$ within
the radial and angular cutoffs are summed once into the moments $A_i$, products of radial functions that depend on the
element $t_j$ of the neighbour and real spherical harmonics ($\Psi$ in place of $\Phi$ for $l \ge 1$, Methods). The
invariant readout turns them into the descriptor $\hat{\mathbf q}_i$; XL and X add message layers, whose features
($\hat{\mathbf m}_i$ for XL, $\mathbf z_i$ for X) join it to give $\hat{\mathbf x}_i$; a fitting network with
a learned element embedding $\mathbf e_{t_i}$ gives the atomic energies, which are summed with a screened nuclear
repulsion. Forces and stress are derivatives of the energy (dashed line). \textbf{b}, The invariant readout: the
moments of each degree are mixed and projected onto learned probes, and real Gaunt tensors contract them into
invariants of order $\nu = 2$, 3 and 4. \textbf{c}, The message layers: XL builds moments of the neighbours' features
in one invariant layer; X updates equivariant features in $N_\text{X}$ layers, each in the frame of an edge. \textbf{d}, The
composition of a structure, through its embedding $\bar{\mathbf c}$, weights the experts of every hidden layer; for a given composition they
merge into one network. \textbf{e}, Each choice of the model with its implementation in training and in the MD
kernel. \textbf{f}, The preset architectures of the tiers, from the fastest (S) to the most accurate (X): the radial
channels for each degree $l$ (bars, colours as in \textbf{a} and \textbf{b}), the message layers, and the hidden
layers of the fitting network (columns, height proportional to the width); the OMat24, fine-tuned and MPtrj XL use
one hidden layer of 512 instead (Methods).}
\label{fig:arch}
\end{figure}

MIRAP maps the neighbourhood of each atom to the invariants of its local moments, and these
to an atomic energy through a fitting network; the two most accurate tiers insert message layers
between the two (Fig.~\ref{fig:arch}a).
Each part is designed for its accuracy in training and its cost in MD (Fig.~\ref{fig:arch}e).
One pass over the neighbours accumulates the moments of an atom's neighbour density, the sums of
a radial function times a spherical harmonic for every radial channel $c$ and degree $l$, as in
NEP~\cite{fan2022improving,song2024general} and ACE~\cite{ralf2019atomic}.
The radial functions are expanded in the Chebyshev basis of NEP~\cite{fan2021neuroevolution} and
modulated by the element of the neighbour as in DPA4C~\cite{li2026dpa4c}, so that their parameters
grow linearly rather than quadratically with the number of elements. The modulation keeps every
trained radial function a plain Chebyshev expansion, which the MD kernel can tabulate.
From these moments alone the invariant readout extracts the many-body information
(Fig.~\ref{fig:arch}b): learned linear maps mix the radial channels of each degree and project
them onto a few probes~\cite{darby2023tensor}, and real Gaunt tensors contract them into
invariants of correlation order two to four (channel Gram matrices, which generalise the angular
descriptors of NEP; bispectrum components, as in GAP and
SNAP~\cite{bartok2010gaussian,thompson2015spectral}; and norms of coupled products).
This readout replaces the per-edge tensor products of equivariant networks; its cost does not
depend on the number of neighbours, and its fixed contractions are compiled by the MD kernel
into straight-line code, much as model-specialised code generation does for
MACE~\cite{fu2026train}.

A single fitting network serves all elements, which enter through a learned
embedding~\cite{batzner2022e3,batatia2022mace} so that its hidden layers do not grow with the number
of elements and each of its layers becomes one dense matrix product over all atoms in MD; NEP4,
by contrast, gives every element its own network~\cite{song2024general}.
MIRAP adds capacity instead with hidden layers of linear experts, weighted by the composition of
the structure as in UMA~\cite{wood2025uma}; for a given composition, the experts merge into a
single network (Fig.~\ref{fig:arch}d).
The message layers extend the receptive field (Fig.~\ref{fig:arch}c): MIRAP-XL adds one invariant layer that builds
moments of the same kind from the features of the neighbours, much as MACE builds its atomic
basis~\cite{batatia2022mace}, and MIRAP-X adds four equivariant layers that mix features up to
degree four in the frame of each edge by SO(2) convolutions~\cite{passaro2023reducing,fu2025learning}
with attention~\cite{liao2024equiformerv2}.
The five tiers differ in the size of the descriptor, the message layers and the fitting network
(Fig.~\ref{fig:arch}f).
Finally, to hold more atoms per GPU, the kernel evaluates the atoms in chunks of about a million,
so that its buffers scale with the chunk rather than with the system.

\subsection{What each component contributes}

\begin{figure}[tbp]
\centering
\includegraphics[width=\textwidth]{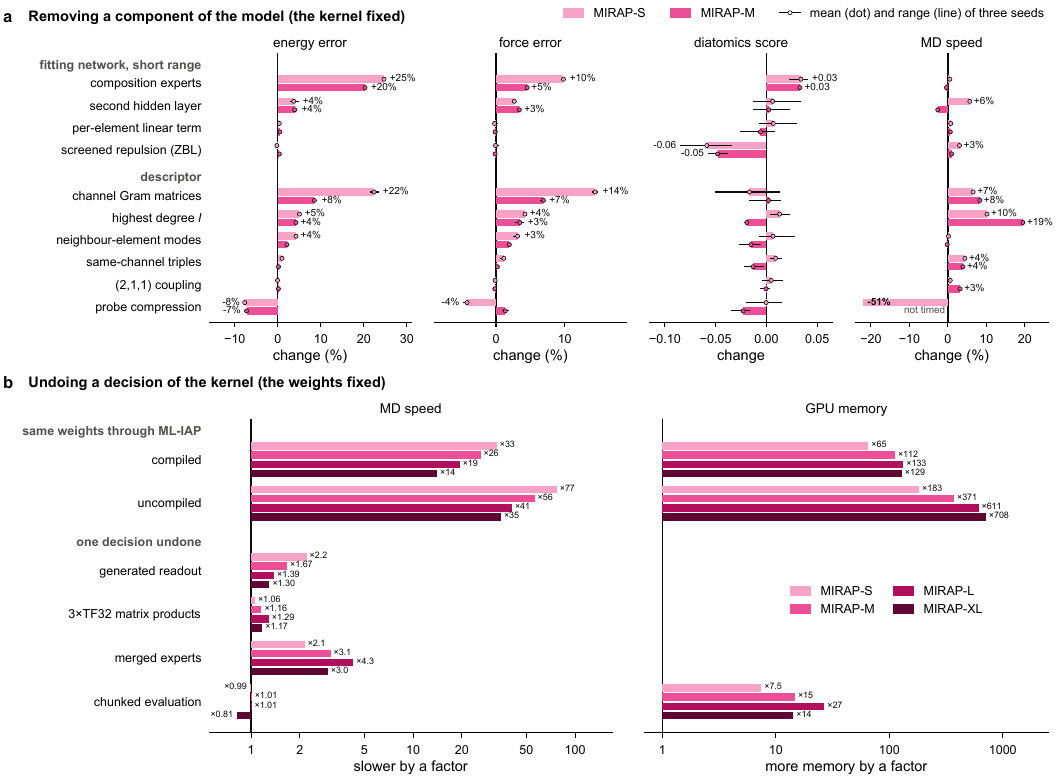}
\caption{\textbf{What each component and each kernel decision contributes.} \textbf{a}, The model varied in a
fixed kernel: MIRAP-S and MIRAP-M trained on the PBE data of MatPES (150 epochs) with one component removed, each
three times (66 trainings, 39 GPU hours in all). The columns give the change against the full model of the test energy and force mean absolute errors,
of the diatomics score of Matbench Discovery, and of the MD speed in \texttt{mirap/kk} (one NVIDIA GH200, random fcc
CrCoNi, the better of $10^6$ and $2\times10^6$ atoms; changes below 3\% are within the spread of repeated timings).
M without probes was not timed: its 4,043 invariants exceed the 1,024 for which the buffers of the kernel are sized.
Bars and dots: the mean of the three seeds; lines: their range. \textbf{b}, The kernel varied with the weights fixed:
the OMat24 models of Fig.~\ref{fig:speed} on one GH200, with the same weights and merged experts run in PyTorch
through LAMMPS' ML-IAP interface (compiled with Inductor or not; the best system size), or in \texttt{mirap/kk} at
$10^6$ atoms ($2\times10^6$ for chunked evaluation) with one decision undone. The GPU memory was measured for the
ML-IAP rows and chunked evaluation only (Methods, Supplementary Table~S5).}
\label{fig:ablation}
\end{figure}

To measure what each component contributes to accuracy and to speed, we trained variants of the
model on MatPES~\cite{kaplan2025foundational}, about 435,000 PBE structures across the periodic table,
mostly MD snapshots, on which one training of MIRAP-M takes 23 minutes on one GH200 instead of
8.3 hours on OMat24 (Supplementary Table~S1).
Starting from the default architectures of MIRAP-S and MIRAP-M (Supplementary
Table~S2), we removed one component at a time, trained each variant three times
(Supplementary Section~S1\,H) and timed it with the same MD kernel
(Fig.~\ref{fig:ablation}a).
Every variant was also scored in the diatomics task of Matbench
Discovery~\cite{riebesell2025framework}, which rates the energy curves of isolated dimers against
PBE, far from the training structures.

Two components carry most of the accuracy.
Without the composition experts the test energy error rises by 25\% (S) and 20\% (M), while MD
gains nothing, because the experts are merged; their only cost is a diatomics score lower by 0.03
(0.77 against 0.80 for S, 0.79 against 0.82 for M).
Without the channel Gram matrices the energy error rises by 22\% and 8\%, for 7--8\% more speed.
The highest degree, the neighbour-element modes of the radial functions and the second hidden
layer each lower the energy error by 2--5\%, and the same-channel triples and the $(2,1,1)$
coupling by at most 1\%; only the highest degree costs much speed: without it, MD runs 10\% (S)
and 19\% (M) faster.
The probes trade accuracy for speed: without them the descriptor of S grows from 119 to 671
invariants, lowering the energy error by 8\% but halving the MD speed, and that of M from 393 to
4,043, beyond the buffers of our kernel (7\% lower energy error, unchanged force error).
The per-element linear term and the screened nuclear
repulsion~\cite{ziegler1985stopping,liu2023largescale} leave the test errors unchanged, but the
repulsion raises the diatomics score from 0.71 to 0.77 (S) and from 0.74 to 0.79 (M).
Therefore, the default architectures used by all the models below keep every component tested.

The complete tiers (Supplementary Tables~S2 and S3) can be compared with the models released with MatPES~\cite{chen2022universal,deng2023chgnet,simeon2023tensornet} (Table~\ref{tab:matpes}).
Each tier was trained once on the PBE data and tested on the official split; the random split behind the
published errors is not available, so the comparison is indicative.
MIRAP-S has the energy error of CHGNet, the best of these models, a 7\% lower force error and a
higher stress error; MIRAP-M has 18\% lower energy (25.4 against 31~meV/atom) and 16\% lower force errors than CHGNet and a
lower stress error, and MIRAP-X less than half its force error.
The property benchmarks of the MatPES paper separate the models less, but every tier predicts the
bulk moduli better than the three published models, and MIRAP-X relaxes perturbed structures
more closely to DFT than any of them and has a 40\% lower heat-capacity error than TensorNet.
The order is the same on the r$^2$SCAN data, except for the nearly equal force errors of MIRAP-M and -L
(Supplementary Table~S4).

\begin{table}[tbp]
\caption{\textbf{MatPES-PBE.} Mean absolute errors of the energy, forces and stress (over the nine tensor
components, as the MatGL code computes it), as training / validation / test errors, and the MatCalc-Bench properties of the
MatPES paper: the fingerprint distance $d$ (CrystalNN) between the relaxed and the DFT structure and the error of
the formation energy $E_\text{f}$ after relaxing perturbed WBM~\cite{wang2021predicting} structures; the force softening $|F_i|$, the mean
deviation in \% of the slope of the predicted against the DFT forces from one, on the 979 WBM high-energy-state
materials; the errors of the bulk and shear moduli ($K_\text{VRH}$, $G_\text{VRH}$, Materials Project binaries) and
of the constant-volume heat capacity at 300~K ($C_V$, Alexandria binaries). The property errors are over the
structures that every model completed (825 relaxations, 3,860 elastic and 1,162 phonon calculations). M3GNet, CHGNet
and TensorNet: energy, force and stress errors from Table~1 of Ref.~\cite{kaplan2025foundational} (a random 90 / 5 /
5\% split; test set of 21,737 structures); properties computed here with the MatPES-PBE models distributed with
matgl 1.2.7 (FP32) and the same MatCalc protocol as for MIRAP (Supplementary Section~S2). MIRAP: one training of 150 epochs per tier
(391,393 / 21,659 / 21,660 structures: the official split of MatPES 2025.2 applied to the 2025.1 data by structure
identifier); FP32 for the errors, FP64 for the properties. Smaller numbers in each column indicate better performance.}
\label{tab:matpes}
\begin{ruledtabular}
\begin{tabular}{lccccccccc}
model & $E$ & $F$ & $\sigma$ & $d$ & $E_\text{f}$ & $|F_i|$ & $K_\text{VRH}$ & $G_\text{VRH}$ & $C_V$ \\
 & (meV/atom) & (meV/\AA) & (GPa) & & (meV/atom) & (\%) & (GPa) & (GPa) & (J/mol/K) \\
\colrule
M3GNet & 40/45/45 & 155/177/181 & 0.73/0.90/0.89 & 0.34 & 101 & 9.7 & 26.0 & 25.4 & 28.0 \\
CHGNet & 27/32/31 & 81/124/136 & 0.38/0.62/0.64 & 0.35 & 71 & 10.8 & 23.7 & 20.7 & 23.2 \\
TensorNet & 33/36/36 & 121/138/148 & 0.60/0.70/0.70 & 0.30 & 72 & 10.8 & 17.9 & 14.7 & 13.6 \\
\colrule
MIRAP-S & 28/30/31 & 111/127/127 & 0.70/0.74/0.72 & 0.30 & 74 & 10.7 & 16.8 & 13.8 & 14.0 \\
MIRAP-M & 19/24/25 & 76/115/114 & 0.53/0.61/0.60 & 0.31 & 65 & 8.7 & 15.1 & 14.8 & 13.8 \\
MIRAP-L & 14/22/23 & 45/114/114 & 0.43/0.59/0.59 & 0.32 & 65 & 10.1 & 17.3 & 14.7 & 13.3 \\
MIRAP-XL & 12/20/21 & 34/101/100 & 0.37/0.55/0.54 & 0.29 & 82 & 9.1 & 17.7 & 17.2 & 12.9 \\
MIRAP-X & 10/15/17 & 27/65/64 & 0.27/0.38/0.38 & 0.21 & 52 & 7.0 & 15.5 & 14.3 & 8.1 \\
\end{tabular}
\end{ruledtabular}
\end{table}

The kernel can be tested without retraining, since its decisions leave the weights unchanged.
\texttt{mirap/kk} tabulates the radial functions, generates the readout code and obtains the forces
from hand-derived adjoints (Supplementary Section~S3, Algorithm~S1).
For the OMat24 models S to XL with identical weights and merged experts,
\texttt{mirap/kk} achieves 14-fold (XL) to 33-fold (S) speedups over
Inductor-compiled PyTorch via the LAMMPS ML-IAP interface, while reducing
memory consumption per atom by factors of 65--133
(Fig.~\ref{fig:ablation}b; Supplementary Table~S5).
Individual ablations reveal speedups of 1.3 (XL) to 2.2 (S) from the generated readout; of
1.06 (S) to 1.29 (L) over the FP32 products of cuBLAS from tensor-core matrix products, which
split each FP32 operand into two TF32 parts to preserve FP32 accuracy~\cite{ootomo2022recovering};
and of 2.1 to 4.3 from merging the eight experts rather than evaluating them separately.
Multiplied together, these three factors come to 4.5--7.6.
Chunked evaluation lowers the memory by a factor of 7.5 to 27, at no cost in speed for S, M and L
and at 19\% for XL above one million atoms.

\subsection{Universal models trained on OMat24}

\begin{figure*}[tbp]
\centering
\includegraphics[width=\textwidth]{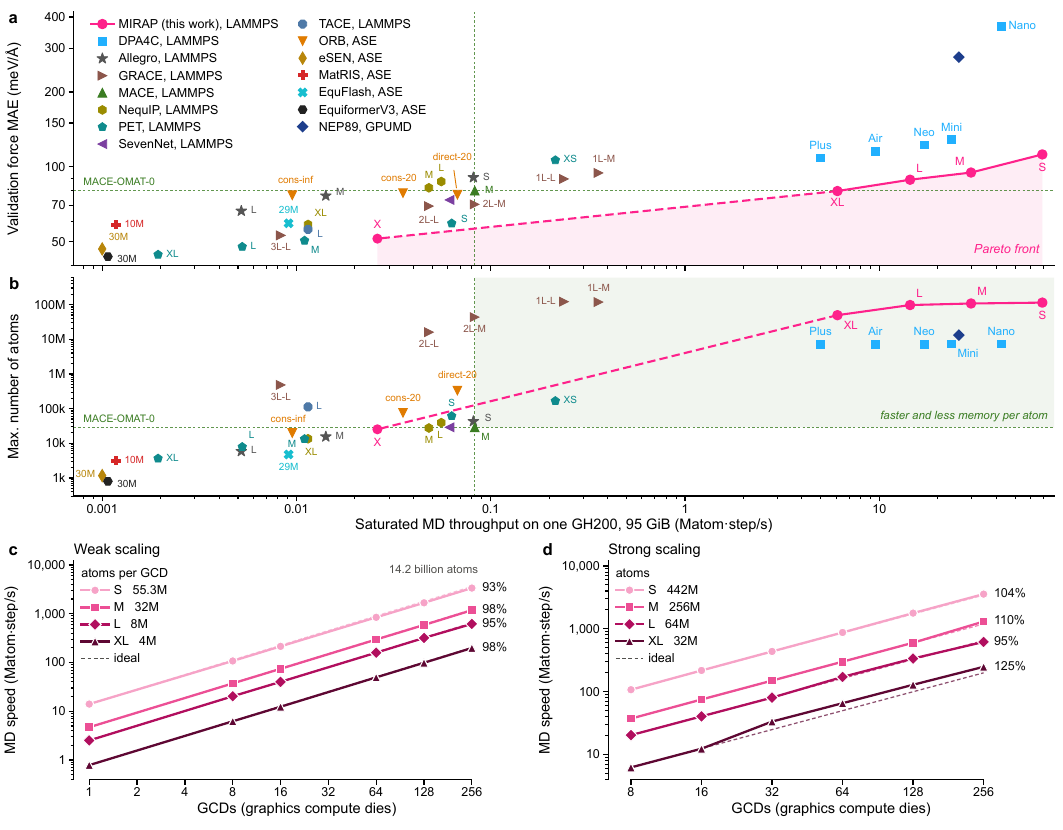}
\caption{\textbf{Accuracy, speed, memory and parallel scaling.} \textbf{a}, Force mean absolute error on all
1,077,382 frames of the OMat24 validation set against the saturated MD throughput on one NVIDIA GH200 (96~GB), for
MIRAP, 31 models of 13 other families trained on OMat24~\cite{li2026dpa4c,kavanagh2026fast,lysogorskiy2026graph,
batatia2022mace,bigi2026pushing,park2024scalable,rhodes2025orbv3,fu2025learning,zhou2026matris,
lee2025flashtp,liao2026equiformerv3,xu2025tace}, and NEP89~\cite{liang2025nep89} (energy errors: Supplementary Fig.~S1, in which MIRAP-M
has the energy error of MACE-OMAT-0 at 360 times its throughput and MIRAP-XL that of the medium two-layer GRACE
model at 74 times).
\textbf{b}, The largest system that fits on the GPU. MIRAP-S, M, L and XL run in \texttt{pair\_style mirap/kk},
MIRAP-X and most other models through their LAMMPS interfaces (ORB, eSEN, MatRIS, EquFlash and EquiformerV3, which
have none, through ASE; NEP89 in GPUMD); random face-centred cubic CrCoNi, NVE, FP32 arithmetic for every model. The dashed segment
joins XL to X, which runs through the ML-IAP interface of LAMMPS. \textbf{c}, \textbf{d}, Weak (\textbf{c}, a fixed
number of atoms per die, legend) and strong (\textbf{d}, each tier's 8-GCD system) scaling of \texttt{mirap/kk} on
AMD MI250X GPUs (one graphics compute die (GCD) per MPI rank, GPU-aware MPI), random fcc CrCoNi, NVE, 250 steps,
timed over steps 50 to 250; dashed lines: ideal scaling from the first point, numbers: the parallel efficiency at the
last point. In \textbf{d} the throughput per die of M, L and XL steps up by 9\%, 7\% and 35\% at the point where a die
holds less than one chunk of atoms; that of S, which is evaluated in chunks at every point, rises by 4\% from 8 to
256 GCDs. The largest run,
$1.42\times10^{10}$ atoms with MIRAP-S on 256 GCDs, conserves the total energy to $10^{-6}$ over its 250 steps.}
\label{fig:speed}
\end{figure*}

We compared the five tiers with the 31 published models of 13 families trained on OMat24, using their
errors on the official validation set and their throughput with the same MD
protocol on one NVIDIA GH200 (Fig.~\ref{fig:speed}a, Supplementary Table~S6, Methods). We added NEP89, a fast universal
potential trained on 537,641 structures (0.5\% of OMat24) from OMat24 and ten other datasets. Every MIRAP tier lies on the
Pareto front of force error against throughput, and the four tiers in \texttt{mirap/kk} form the
whole front above 1~Matom$\cdot$step/s: each runs at least 13 times faster than any other model
with the same or a lower force error. MIRAP-S (22.7~meV/atom, 112~meV/\AA) runs at
69~Matom$\cdot$step/s, the fastest of all 37 models, at 14 times the throughput of DPA4C-Plus
(19.5~meV/atom, 108~meV/\AA) and 2.7 times that of NEP89, whose force error is 2.5 times larger.
MIRAP-M and MIRAP-L (95 and 89~meV/\AA) run about 80 and 60 times faster than the one-layer GRACE
models of the same accuracy~\cite{lysogorskiy2026graph}, and MIRAP-XL (15.1~meV/atom,
79.9~meV/\AA) is more accurate than MACE-OMAT-0 (18.0~meV/atom, 80.2~meV/\AA) at 74 times its
throughput. MIRAP-X (11.8~meV/atom, 51.4~meV/\AA) approaches the accuracy of the largest equivariant
models (PET-OMat~\cite{bigi2026pushing}, eSEN-30M~\cite{fu2025learning} and
EquiformerV3~\cite{liao2026equiformerv3}, 44--51~meV/\AA) and runs faster than all of them, although as a
PyTorch model it is two orders of magnitude slower than MIRAP-XL. The energy errors give the same picture
(Supplementary Fig.~S1).

With chunked evaluation the local tiers need about 0.85~kB per atom (XL 1.6~kB), so that one GH200
holds $1.1\times10^8$ atoms with MIRAP-S and $4.9\times10^7$ with MIRAP-XL, against
$10^3$--$10^5$ atoms for most equivariant models (Fig.~\ref{fig:speed}b). Larger systems run on
several GPUs, including AMD MI250X GPUs through the HIP backend of Kokkos, where weak
scaling from one to 256 graphics compute dies (GCDs) keeps 93--98\% of the throughput per die and
strong scaling from 8 to 256 GCDs 95--125\% parallel efficiency, above 100\% once a GCD holds few enough atoms
to evaluate them in a single chunk (Fig.~\ref{fig:speed}c,d); the largest run, $1.42\times10^{10}$
atoms with MIRAP-S on 256 GCDs, advances at 3,350~Matom$\cdot$step/s. On one node of four NVIDIA
GH200, every tier keeps 97--101\%
of the single-GPU throughput per GPU (Supplementary
Table~S7).

\begin{figure}[tbp]
\centering
\includegraphics[width=\textwidth]{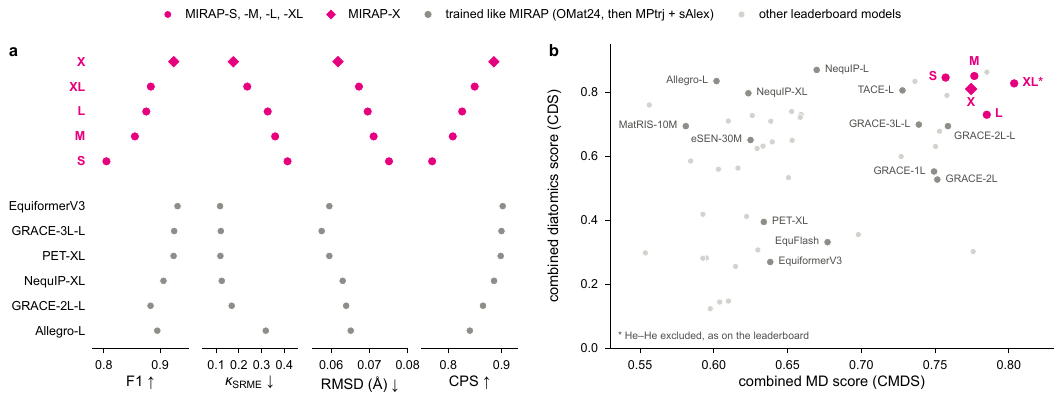}
\caption{\textbf{Matbench Discovery.} \textbf{a}, The combined performance score, CPS $= 0.5\,\mathrm{F1} +
0.4\,(1-\kappa_\mathrm{SRME}/2) + 0.1\,(1-\mathrm{RMSD}/0.15$~\AA), and its parts: the discovery F1 on the unique
prototypes, the error of the thermal conductivity $\kappa_\mathrm{SRME}$ and the RMSD of the relaxed structures, for
MIRAP fine-tuned on MPtrj and sAlex and six leaderboard models trained the same way (pretrained on OMat24 and
fine-tuned on MPtrj and sAlex; names without the suffix OAM), the three with the highest CPS and three faster LAMMPS
models. \textbf{b}, Combined molecular dynamics score (CMDS) against combined diatomics score (CDS) for MIRAP, the 13
leaderboard models trained the same way (labelled) and the other leaderboard models with both scores (light grey).
$^*$The He--He curve is left out of the CDS of MIRAP-XL, as the leaderboard allows (Supplementary
Section~S5). The scores follow the leaderboard's formulas, from the leaderboard's results and,
for MIRAP, from our runs of the benchmark's code; all components are in Supplementary
Tables~S8--S11 (leaderboard of 31 October 2026, Methods).}
\label{fig:matbench}
\end{figure}

We then tested the tiers on Matbench Discovery~\cite{riebesell2025framework}, the standard benchmark of universal
interatomic potentials, whose combined performance score (CPS) joins stability prediction, structure relaxation
and thermal conductivity, with molecular dynamics and isolated dimers scored separately. Fine-tuned on MPtrj and sAlex (Methods), the tiers can be compared with the 13
leaderboard models trained in the same way, by their scores and measured MD speed rather than by parameter
counts, which architectures define differently (Fig.~\ref{fig:matbench}). The CPS rises from 0.769 for
MIRAP-S to 0.849 for MIRAP-XL, between Allegro-OAM-L (0.840) and NequIP-OAM-L (0.870), and MIRAP-X
reaches 0.886, the score of NequIP-OAM-XL and eSEN-30M-OAM (0.886--0.888;
Fig.~\ref{fig:matbench}a, Supplementary Table~S8). In discovery F1 (0.924) and
the RMSD of the relaxed structures (0.062~\AA), MIRAP-X comes close to the four models of the
highest CPS (0.910--0.931 and 0.058--0.061~\AA); its gap to them lies mainly in the thermal
conductivity ($\kappa_\mathrm{SRME}$ 0.176 against 0.118--0.126).

In the two tasks away from equilibrium the tiers stand out (Fig.~\ref{fig:matbench}b). In
molecular dynamics, MIRAP-M, -L, -XL and -X score higher than any of the 13 models (0.774--0.804
against at most 0.759) and complete
the 17 trajectories of the task in 2,000--3,800~s on one GPU (MIRAP-X 16,800~s), against
11,700--511,000~s for the other models (Supplementary Table~S9). In the
diatomics task, MIRAP-M and MIRAP-S (0.851 and 0.846) follow NequIP-OAM-L (0.870) and score
higher than the other 12 models (Supplementary Tables~S10 and
S11); MIRAP-X scores 0.810, MIRAP-L 0.730 and MIRAP-XL 0.828 without the
He--He curve (Supplementary Section~S5).

\subsection{Smaller and specialised datasets}

\begin{figure}[!t]
\centering
\includegraphics[width=\textwidth]{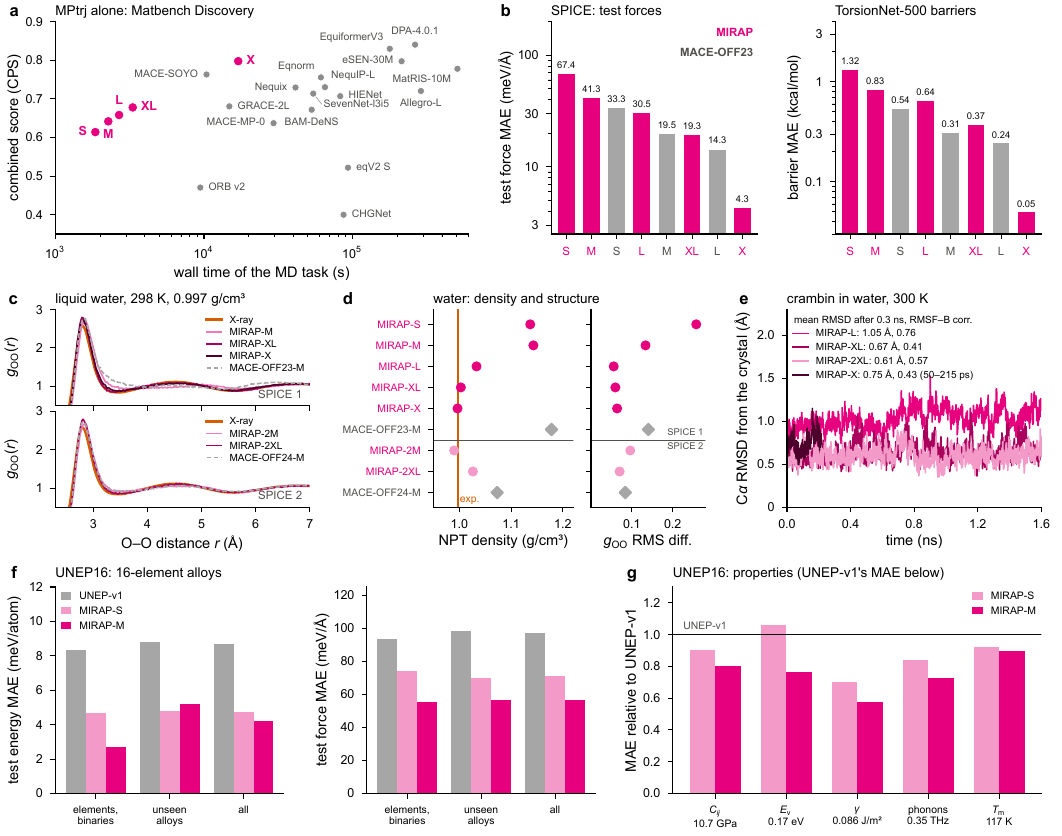}
\caption{\textbf{MIRAP trained on smaller and specialised datasets.} \textbf{a}, Matbench Discovery for models
trained on MPtrj alone: combined performance score against the wall time of the molecular dynamics task, for the
five MIRAP tiers and the leaderboard models with both results. \textbf{b}, Force mean absolute error (MAE) on the
SPICE test set of MACE-OFF23 and barrier MAE on TorsionNet-500~\cite{rai2022torsionnet}, for the five MIRAP tiers
trained on its training set (magenta) and the three MACE-OFF23 models (grey), ordered by force error.
\textbf{c}--\textbf{e}, MD with the SPICE models: \textbf{c}, O--O radial distribution function of liquid water at
298~K and the experimental density against X-ray diffraction~\cite{skinner2013benchmark} (band: its uncertainty),
for models trained on SPICE~1 (top) and with the additions of SPICE~2 (bottom); \textbf{d}, density at 298~K and
1~atm and root-mean-square difference of the radial distribution function from experiment over 2.3--8~\AA;
\textbf{e}, C$\alpha$ RMSD of crambin in water at 300~K from its crystal structure, with the mean after 0.3~ns and
the correlation of the C$\alpha$ fluctuations with the crystallographic B factors (MIRAP-X: a 215-ps run, mean
after 50~ps). \textbf{f}, \textbf{g}, MIRAP-S
and MIRAP-M trained on the 16-element alloy dataset UNEP16, against UNEP-v1~\cite{song2024general}: \textbf{f}, test
energy and force MAE on the elements and binary alloys, on the ternary to quinary alloys absent from training and on
the whole test set (MIRAP-M has a higher energy error than UNEP-v1 on two of the eight unseen subsets,
Supplementary Table~S18); \textbf{g}, MAE of the elastic constants, vacancy formation energies, surface energies and
phonon frequencies against DFT and of the melting points against PBE-level values, relative to those of UNEP-v1
(its MAE below the labels). Protocols and every model: Supplementary Sections~S5,
S6 and S7.}
\label{fig:datasets}
\end{figure}

Many applications train on far smaller datasets, often of one class of systems; we trained
the tiers on three: MPtrj for inorganic crystals, SPICE for molecules and UNEP16 for metallic alloys
(Fig.~\ref{fig:datasets}).

MPtrj, 1.6 million frames of Materials Project relaxations, is the only training set allowed in
the compliant setting of Matbench Discovery (Methods). Trained on it alone,
MIRAP-X reaches a CPS of 0.798, level with eSEN-30M-MP (0.797) and third among the compliant
models in Fig.~\ref{fig:datasets}a, behind DPA-4.0.1-Pro and EquiformerV3+DeNS (0.840 and 0.830),
which take 16 and 10 times its time for the MD task (Supplementary Table~S12).
MIRAP-S to -XL score 0.614--0.678, MIRAP-L above MACE-MP-0 in CPS and MD score in a tenth of its
MD time.

For molecules we trained the five tiers from scratch on the SPICE~\cite{eastman2023spice} training
set of MACE-OFF23~\cite{kovacs2025maceoff} (906,246 frames of organic molecules, peptides
and water; Methods). The force errors of the local tiers
fall from 67 (S) to 30~meV/\AA{} (L), below the 33~meV/\AA{} of MACE-OFF23 small, and the message
layer counts far more than on OMat24: MIRAP-XL lowers the force error of MIRAP-L by 37\% (10\% on
OMat24) to 19.3~meV/\AA, the level of MACE-OFF23 medium. MIRAP-X at 4.3~meV/\AA{} has a third of
the force error of MACE-OFF23 large (Fig.~\ref{fig:datasets}b,
Supplementary Table~S13). The torsion barriers of
TorsionNet-500~\cite{rai2022torsionnet} follow the force errors within each family, but at a similar force error
MACE-OFF23 has the lower barrier error (0.31 against 0.37~kcal/mol for MACE-OFF23 medium and MIRAP-XL); for
MIRAP-X the error is one fifth of that of MACE-OFF23 large (Supplementary Table~S14).

In condensed-phase MD the larger tiers agree with experiment (Fig.~\ref{fig:datasets}c--e,
Supplementary Table~S15). The O--O radial distribution function of liquid water
from MIRAP-L, -XL and -X is closer to X-ray diffraction~\cite{skinner2013benchmark} than that of
MACE-OFF23-M (Fig.~\ref{fig:datasets}d, Supplementary Fig.~S2), and at 1~atm MIRAP-X and -XL give densities of 0.997 and
1.003~g/cm$^3$ (measured 0.997~g/cm$^3$), while MIRAP-S and -M overestimate it by 14--15\%, as
MACE-OFF23-M does by 18\%. Trained with the water clusters and solvated molecules that SPICE~2
adds, MIRAP-2M gives 0.990~g/cm$^3$ (MACE-OFF24-M 1.073~g/cm$^3$). For 64 water molecules MIRAP-S
runs at 152~ns/day and MIRAP-XL at 53~ns/day, against 1.5--2.8~ns/day for MACE-OFF23
(Supplementary Table~S16). The protein crambin in water keeps its crystal
structure (C$\alpha$ RMSD 0.6--1.1~\AA) over 1.6~ns with MIRAP-L, -XL and -2XL and over 215~ps
with MIRAP-X (Supplementary Fig.~S3); with MIRAP-S and -2M, backbone amide hydrogens leave
the protein within tens of picoseconds. SPICE holds no stretched bonds, and at 1500~K every SPICE
model of the tiers S to XL breaks a bond of the peptide Ace-(Ala)$_{15}$-Nme within 53~ps, whereas
MIRAP-X and MACE-OFF24-M keep every bond for 100~ps: in these tiers an atom pulled away from its
neighbours keeps much of the energy of a bound one (Supplementary Table~S17).

UNEP16~\cite{song2024general} (105,464 training structures of 16 metals and their alloys) comes
with its own published model, UNEP-v1.
Trained with the universal recipe (Methods), MIRAP-S and MIRAP-M without experts
have test errors of 4.8 and 4.2~meV/atom and 71 and 57~meV/\AA, against 8.7~meV/atom and
97~meV/\AA{} for UNEP-v1 (Fig.~\ref{fig:datasets}f). On the eight test
subsets of ternary to quinary alloys, whose element combinations never occur in the training data,
MIRAP-M lowers the mean force error from 98 to 57~meV/\AA{} and the stress error from 0.34 to
0.10~GPa, and both MIRAP models have lower force and stress errors than UNEP-v1 on every subset.
The energy transfers less accurately: the mean energy error of MIRAP-M rises from 2.7 to 5.2~meV/atom on
these alloys, still below the 8.8~meV/atom of UNEP-v1 (Supplementary Fig.~S4 and
Table~S18).

The physical properties follow the test errors (Methods). MIRAP-M lowers the mean absolute errors (MAEs) of UNEP-v1 against DFT in the elastic
constants (from 10.7 to 8.6~GPa), the vacancy formation energies (0.17 to 0.13~eV), the surface
energies (0.086 to 0.049~J/m$^2$) and the phonon dispersions (0.35 to 0.26~THz), and MIRAP-S three
of them (Fig.~\ref{fig:datasets}g, Supplementary Fig.~S5,
Tables~S19--S21). The melting points of the 16 elements
deviate from PBE-level values by 117~K (UNEP-v1), 108~K (MIRAP-S) and 105~K (MIRAP-M); from
experiment all three deviate as much as PBE itself does (181--201 against
196~K)~\cite{andolina2024predicting,zhu2017efficient}.

\section{Discussion}

The central question in this work has been whether model--engine co-design could increase the speed of MLIPs across a wide range of accuracies. For the
four tiers in \texttt{mirap/kk} it does: from the accuracy of fast local potentials to that of MACE-OMAT-0, each tier runs
at least 13 times faster on OMat24 than any published model with the same or a lower force error, and one GPU can hold up
to $10^8$ atoms. Moment descriptors with at most one invariant message layer recover much of the accuracy usually
attributed to message passing. What deep equivariant layers add depends on the data: from MIRAP-XL to MIRAP-X the
force error falls from 80 to 51~meV/\AA{} on OMat24 and by a factor of 4.5 on SPICE. MIRAP-X approaches the accuracy of
the largest equivariant models and runs faster than them, but as a PyTorch model.
A kernel of its own is a far
larger task: its four equivariant layers must be evaluated and differentiated edge by edge and their features
exchanged between GPUs at every layer, so whether co-design brings the same gains at this end of the frontier
remains to be shown.

The kernel, 14 to 33 times faster than the same weights in compiled PyTorch, rests on decisions that follow from the
MD step rather than from training, and none of them is specific to MIRAP: any architecture with a fixed contraction
pattern and a shared readout network can adopt them.

Beyond a kernel for MIRAP-X, two directions remain. The first is the thermal conductivity, in which MIRAP-X still
trails the best models on Matbench Discovery. The second is physics that the models do not yet describe: long-range electrostatics
and dispersion, and magnetic moments, charges and polarisation~\cite{muhli2025atom}, which call for vector and tensor outputs. Each raises
the accuracy at a cost in speed; co-designing them with the MD engine to keep that cost small remains an important
problem. More generally, the speed of a potential in MD is not fixed by its accuracy: it is a design target, to be set
together with the model rather than inherited from its training framework, and worth reporting with its errors under
a common protocol.

\section{Methods}

\subsection{Descriptor}

The energy of a
given configuration
is $U = \sum_i U_i + U_\text{ZBL}$, a sum of atomic energies and the screened nuclear
repulsion of Ziegler, Biersack and Littmark~\cite{ziegler1985stopping}, added as in NEP~\cite{liu2023largescale}
(Supplementary Section~S1\,F). For atom $i$, a radial list within $r_\text{R}$ and an angular list within $r_\text{A} \le r_\text{R}$
give the moments
\begin{equation}
A_{i,0c} = \frac{1}{s_{i,0}}\sum_{j:\,r_{ij}<r_\text{R}} \Phi^{t_j}_c(r_{ij}),\qquad
A_{i,lmc} = \frac{1}{s_{i,\text{A}}}\sum_{j:\,r_{ij}<r_\text{A}} \Psi^{t_j}_c(r_{ij})\,Y_{lm}(\hat{\mathbf r}_{ij}),
\quad l = 1,\dots,L,
\end{equation}
with $\mathbf r_{ij} = \mathbf r_j - \mathbf r_i$, $t_j$ the element of atom $j$, real spherical harmonics $Y_{lm}$
normalised so that every degree has the same scale, and the smooth coordination numbers $s_i = (\sum_j
\chi(r_{ij})^2 + 1/4)^{1/2}$ over the radial and the angular list ($s_{i,0}$ and $s_{i,\text{A}}$). The radial functions are built on the Chebyshev basis of
NEP~\cite{fan2021neuroevolution}, $f_k(r) = [T_k(2(r/r_\text{c}-1)^2-1)+1]/2$, and the cosine envelope $\chi(r) =
[\cos(\pi r/r_\text{c})+1]/2$, with $r_\text{c}$ the cutoff of the list ($r_\text{R}$ or $r_\text{A}$). Each set ($\Phi$ with $W_0$ channels, $\Psi$ with $W_1$, of which degree $l$ uses the
first $W_l$) has channel functions $g_c = \chi\sum_k \Gamma_{kc}f_k$ and a few modes $\varphi_\mu = \chi\sum_k
\Lambda_{k\mu}f_k$ that are shared by all elements and modulated by the element $t$ of the neighbour by feature-wise linear
modulation (FiLM)~\cite{perez2018film}, with shared modes as in DPA4C~\cite{li2026dpa4c},
\begin{equation}
\Phi^t_c = (1+\gamma^t_c)\,g_c + \beta^t_c\,\chi + \sum_\mu u^t_{c\mu}\,\varphi_\mu ,
\end{equation}
and likewise for $\Psi^t_c$. Because this form is linear in the basis, every trained function is a plain Chebyshev
expansion for each neighbour element, which the MD kernel tabulates.

The moments of degree $l \ge 1$ form a $(2l+1)\times W_l$ matrix $A_l$. A learned channel mix $\tilde A_l = A_l(I +
M_l)$ and learned probes $P_l = \tilde A_l V_l$ with $K_l \le W_l$ columns, shared by all elements, a low-rank
reduction of the channels before their products~\cite{darby2023tensor}, precede the contractions with the real Gaunt
coefficients $\mathcal G^{l_1l_2l_3}$, which are used only for degree triples with an even sum, so that every feature
is invariant under rotations and reflections. The descriptor $\mathbf q_i$ concatenates the scalar moments $A_{0c}$;
the channel Gram matrices of the low degrees, $G^l_{cc'} = \sum_m \tilde A_{lmc}\tilde A_{lmc'}$ (correlation order
$\nu = 2$), the power spectrum of SOAP~\cite{bartok2013representing}; the bispectrum of the probes,
$B^{l_1l_2l_3}_{abc} = \sum_{m_1m_2m_3} \mathcal G^{l_1l_2l_3}_{m_1m_2m_3} P_{l_1m_1a}P_{l_2m_2b}P_{l_3m_3c}$ ($a$,
$b$, $c$ number the probes; $\nu = 3$), as in GAP and SNAP~\cite{bartok2010gaussian,thompson2015spectral}; the norms of couplings of two probes,
$Q^{l_1l_2L'}_{ab} = \sum_M(\sum_{m_1m_2}\mathcal G^{l_1l_2L'}_{m_1m_2M}P_{l_1m_1a}P_{l_2m_2b})^2$ ($\nu = 4$),
invariants of the ACE and MTP types~\cite{ralf2019atomic,shapeev2016moment}; the Gram diagonals of the higher
degrees and the same-channel triples of NEP4~\cite{song2024general}; and $s_0$ and $s_\text{A}$. The degrees and
couplings that enter are part of the architecture (Supplementary Table~S2). Of a symmetric
contraction only the independent entries are kept, weighted so that each block keeps the norm of the full tensor.
Each feature is centred and divided by its range on the training data, both computed once before training, which
gives $\hat{\mathbf q}_i$.
Supplementary Section~S1 gives the equations of every part of the model.

\subsection{Fitting network and experts}

One multilayer perceptron with SiLU activations, shared by all elements, maps $\mathbf x_0 = [\hat{\mathbf x}_i,
\mathbf e_{t_i}]$ through $N$ hidden layers to
\begin{equation}
U_i = \mathbf x_N\cdot\mathbf w_{t_i} + \hat{\mathbf x}_i\cdot\mathbf v_{t_i} + \varepsilon_{t_i},
\end{equation}
where $\hat{\mathbf x}_i$ is the standardised descriptor $\hat{\mathbf q}_i$, extended by the features of the
message layers where a model has them, $\mathbf e_t$ a learned element embedding and $\mathbf x_N$ the last hidden
layer.
The per-element linear term $\mathbf v_t$ carries the part of the energy that is linear in the features; $\mathbf
w_t$ and $\mathbf v_t$ start at zero. The element references
$\varepsilon_t$ are not trained by the optimiser but set in closed form: a ridge fit on the compositions at the start,
a least-squares correction on the residuals after each epoch, and a final L1 fit on every training frame with the
model of the last epoch.

Optionally, every hidden layer is a mixture of $K$ linear experts~\cite{wood2025uma},
\begin{equation}
\mathbf x_n = \mathrm{SiLU}\Big(\sum_{k=1}^{K}\alpha_k\,(\mathbf x_{n-1}W_{n,k}+\mathbf b_{n,k})\Big),\qquad
\boldsymbol\alpha = \mathrm{softmax}\big(g(\bar{\mathbf c})\big),
\end{equation}
with the weights from a small gating network $g$ of the composition embedding $\bar{\mathbf c} = \sum_t
c_t\tilde{\mathbf e}_t$ ($c_t$ the fraction of element $t$ in the structure). The weights depend only on the
composition, so for a given composition the mixture is one network with the weights $W_n(\boldsymbol\alpha) =
\sum_k\alpha_kW_{n,k}$ and biases $\mathbf b_n(\boldsymbol\alpha) = \sum_k\alpha_k\mathbf b_{n,k}$. In training each structure uses its own
composition; in MD the pair style merges the experts once for the simulated composition, so that the model runs
at the cost of one without experts.

\subsection{Message layers}

Message layers between the descriptor and the fitting network are optional. In the invariant message layer of
MIRAP-XL each atom computes features $\mathbf h_j = \mathrm{SiLU}(\hat{\mathbf q}_jH_1+\mathbf b_{t_j})H_2$ from its
standardised descriptor, and the message moments
\begin{equation}
A^{(1)}_{i,lmc} = \frac{1}{s_{i,\text{M}}}\sum_{j:\,r_{ij}<r_\text{M}} \Phi^\text{M}_c(r_{ij})\,
Y_{lm}(\hat{\mathbf r}_{ij})\,h_{j,c},\qquad l = 0,\dots,L_\text{M},
\end{equation}
with $s_{i,\text{M}}$ the coordination number within $r_\text{M}$ and radial functions $\Phi^\text{M}_c$ that are the same
for every pair of elements, are read out with their own
mix, probes and contractions into the message features $\hat{\mathbf m}_i$, standardised as $\hat{\mathbf q}_i$ (on a sample of the training
atoms), so
that $\hat{\mathbf x}_i = [\hat{\mathbf q}_i, \hat{\mathbf m}_i]$. The $N_\text{X}$ equivariant message layers of
MIRAP-X carry features of every degree up to $L_\text{X}$.
Each layer rotates the features of both edge endpoints into the edge frame
and mixes them through an SO(2) convolution with one linear map per order
$m$~\cite{passaro2023reducing,fu2025learning}. This convolution also commutes with reflections,
so the model is O(3)-equivariant.
Messages are weighted by multi-head sigmoid attention~\cite{liao2024equiformerv2}
and the envelope.
Node updates use per-degree mixing, channel-wise Gaunt products and a gated
feed-forward network, each operating on RMS-normalised features. The stack starts from scalar features $h^0_i$, an affine map of
$[\hat{\mathbf q}_i, \boldsymbol\tau_{t_i}]$ with $\boldsymbol\tau_t$ an element embedding of its own (the features
of degree $l \ge 1$ start at zero), and its
normalised final scalar features $\mathbf z_i$ give $\hat{\mathbf x}_i = [\hat{\mathbf q}_i, \mathbf z_i]$. The sizes
of these layers are given in Supplementary Table~S3.

\subsection{Training}

The loss is a weighted sum of the MAE of the energy per atom, the mean Euclidean norm of the force
error and the MAE of the virial per atom. The weight matrices of the radial
functions, readouts, fitting network and message layers are updated by Muon~\cite{jordan2024muon,liu2025muon} (five
quintic Newton--Schulz steps, update scaled to the RMS of an AdamW step), and the element embeddings and modulations,
the gate of the experts, the linear term, biases, scales and the product weights of X by AdamW~\cite{loshchilov2019decoupled} with amsgrad, under one learning rate
with a linear warm-up and cosine decay. The energy and its gradients with respect to the pair vectors are compiled
with PyTorch Inductor~\cite{ansel2024pytorch2}. Equations and details are given in Supplementary
Section~S1\,H, and the recipe, hardware and time of every training in Supplementary
Table~S1.

\textit{OMat24.} The bases were trained on the 100,824,585 training frames of OMat24~\cite{barrosoluque2026open}
(PBE/PBE+U) for 12 epochs (MIRAP-X: 5) with batches of 30,000 atoms, a learning rate from $4\times10^{-3}$ to
$2\times10^{-6}$ after a 0.05-epoch warm-up, and validation on 50,000 frames of the original validation set after
each epoch. S, M, L and XL were each trained on one NVIDIA GH200, in 3.7, 8.3, 16.5 and 24.6 hours, and MIRAP-X on
four H200 with data parallelism in 34.7 hours (139 GPU hours). The model after the last epoch, with its
references refit, is the result; there is no checkpoint selection. The tier architectures are listed in
Supplementary Table~S2; XL used one hidden layer of 512 instead of the three of 384 of its preset, which extrapolates
more smoothly to compressed dimers (Supplementary Section~S5).

\textit{Fine-tuning for Matbench Discovery.} One epoch from the base on MPtrj~\cite{deng2023chgnet} (eight times per
epoch), sAlex~\cite{barrosoluque2026open} and 5\% of OMat24 with forces and stresses only, in batches of 30,000 atoms
with a learning rate from $3\times10^{-4}$ to $10^{-6}$ after a 0.1-epoch warm-up, an energy weight of 160, and the
element references refit on the new data before the first step.

\textit{MatPES.} The tiers (with experts and the linear term) were trained on MatPES 2025.1 for 150 epochs, with the
train, validation and test assignment of the official 2025.2 split mapped by structure identifier (structures that
2025.2 removed as duplicates were assigned to training), in batches of 8,192 atoms with a learning rate from
$4\times10^{-3}$ to $2\times10^{-6}$ after a one-epoch warm-up and the loss weights of OMat24.

\textit{MPtrj.} MIRAP-S, -M, -L and -XL (the tier architectures, XL with one hidden layer of 512 as on OMat24) were
trained from scratch on the 1,564,254 training frames of MPtrj (the split of the fine-tuning data) for 100 epochs
with the OMat24 recipe (batches of 30,000 atoms, a learning rate from $4\times10^{-3}$ to $2\times10^{-6}$ after a
one-epoch warm-up), the energy weight raised eightfold for the last third of the training and the short range
handed over to the screened repulsion (Supplementary Section~S1\,F), and evaluated on Matbench Discovery as the fine-tuned models. MIRAP-X used the same recipe with
batches of 8,192 atoms, on four GH200 with data parallelism, in 27.7 hours (111 GPU hours).

\textit{SPICE.} The five tiers (presets; XL with three hidden layers of 384) were trained from scratch on the
training set of MACE-OFF23~\cite{kovacs2025maceoff} (SPICE~\cite{eastman2023spice}; 906,246 frames, after the frames of 4.7\% of
the molecules were held out for validation) with the MatPES recipe for 100 epochs, the short range handed over to
the screened repulsion as for MPtrj, and evaluated in FP32 on its
test set of 50,195 frames. The released MACE-OFF23 models were evaluated with the same script, which reproduces their
published errors. Only 42 of the test frames also occur in the training set; the split is by conformer, so most test
molecules have other conformers in training, for every model alike. MIRAP-2M and -2XL were trained in the same way on these data plus the neutral molecules of the
SPICE~2 subsets that MACE-OFF24 adds (amino acid--ligand pairs, solvated PubChem molecules, water clusters; 161,245
frames, split by molecule into training, validation and test; 1,051,487 training frames in all).

\textit{UNEP16.} The S and M architectures without experts were trained on the 105,464 training frames of the
16-element dataset of Ref.~\cite{song2024general} (9,284 of them held out for validation) for 150 epochs with batches of 128
frames, a learning rate from $3\times10^{-3}$ to $2\times10^{-6}$ after two warm-up epochs, and the typewise ZBL term.
The test set of 1,673 frames in 14 subsets is that of Ref.~\cite{song2024general}.

\subsection{Benchmarks}

\textit{Ablations.} Each variant of MIRAP-S and MIRAP-M differs from the tier in one component and was trained with
the MatPES recipe on the PBE data with three seeds; its MD speed was measured with a build of \texttt{mirap/kk} that
contains its generated readout and compared with that of the full model on the same build. For the kernel the OMat24 models of S, M, L
and XL stay as they are and one decision is undone in \texttt{mirap/kk}: the FP32 GEMM of cuBLAS replaces the
$3\times$TF32 products; the architecture-independent readout replaces the generated one; or every
matrix product of the fitting network is repeated eight times in both directions, the cost of eight experts evaluated
separately without their mixing; this variant runs in a test build whose unmodified path matches the released kernel
within 0.2\%.
Each variant was benchmarked on $10^6$ atoms using the speed benchmark
protocol described below, alongside the full kernel in the same job.
The faster of two runs was recorded.
The same checkpoints with merged experts ran through ML-IAP in FP32 without TF32, uncompiled and with the
parts of the model compiled one by one (\texttt{torch.compile} with Inductor) on cells up to
the largest that fit. Throughput and memory follow the speed benchmark.
At 108,000 atoms, the kernel and the FP32 ML-IAP implementation agree
within 4~$\mu$eV/atom in energy, 1.4~bar in pressure and
$6\times10^{-6}$~eV/\AA{} in the largest force component.
For XL, the uncompiled ML-IAP model does not fit this system in GPU memory.
Comparisons with FP64 calculations are provided in Supplementary Section~S3.

\textit{MatPES.} Errors are MAEs in FP32 on the test structures of the official split, with the stress
over its nine components as the MatGL code computes it. The properties follow the MatCalc-Bench protocols of the
MatPES paper with MatCalc~\cite{liu2024matcalc}, MIRAP in FP64 (Supplementary Section~S2).

\textit{Accuracy.} Errors on OMat24 are MAEs on all 1,077,382 frames of the original validation set
in FP32: energy per atom, every force component, and the stress over its nine components. The other models of
Fig.~\ref{fig:speed} were evaluated in the same way with their own codes on the same frames; their energies were
compared after an L1 refit of their element references on $10^6$ training frames (Supplementary Table~S6).

\textit{Speed and memory.} Random face-centred cubic CrCoNi cells of $10^5$ to $8\times10^6$ atoms were run in LAMMPS
(NVE, 1~fs, from 300~K, 1~\AA{} skin) on one NVIDIA GH200 (96~GB), with 20 warm-up and 200 timed steps
(100 and 1,000 at $10^5$ atoms, 10 and 50 from $4\times10^6$ atoms). The throughput is the best over the sizes that fit; the memory per atom is the slope of the peak GPU
memory between the two largest sizes, from which the largest system is extrapolated to 95~GiB. The other models ran
through the LAMMPS interfaces recommended in their official repositories or, where none exists, through ASE, and NEP89 in GPUMD (protocol and full results: Supplementary Section~S4).

\textit{Scaling.} On AMD MI250X GPUs (four per node, two GCDs each, one MPI rank per GCD, GPU-aware MPI, 64-bit
atom identifiers) random fcc CrCoNi cells built in LAMMPS were run in NVE (1~fs, from 300~K) for 250 steps; the
throughput is taken from the wall time of steps 50 to 250. Weak scaling keeps a fixed number of atoms per GCD
(MIRAP-S $5.5\times10^7$, M $3.2\times10^7$, L $8\times10^6$, XL $4\times10^6$) from one to 256 GCDs; strong scaling
spreads the eight-GCD system over 16 to 256 GCDs. The models are the released tiers exported with all 89
elements, run with a HIP build of mirap/kk (the generated readouts of S, M, L and XL, chunks of
$2^{20}$ atoms); one GCD runs MIRAP-S at 14.1, -M at 4.7, -L at 2.5 and -XL at 0.79~Matom$\cdot$step/s. Three runs
at 256 GCDs that lost atoms on a faulty node were repeated on other nodes; the two repeated strong-scaling runs follow
the 128-GCD trajectories to the printed digits. With 64-bit atom identifiers the forces of atoms with identifiers above
$2.2\times10^9$ in a $2.4\times10^9$-atom cell agree with those of the small reference cell to 0.013~meV/\AA. On one node of four GH200 (CUDA-aware OpenMPI, one
rank per GPU) the kernel of the speed benchmarks, built with MPI, ran the 2-million-atom cell replicated once per
GPU (weak, 2.0 million atoms per GPU) and four times (strong, 8.2 million atoms) for 100 timed steps after 20 (L:
50; XL: 20 after 5), with the same trajectory on one, two and four GPUs to the printed digits.

\textit{Matbench Discovery.} The fine-tuned models were evaluated with the benchmark's own code~\cite{riebesell2025framework} and protocols
(discovery F1 on WBM~\cite{wang2021predicting}, $\kappa_\mathrm{SRME}$, RMSD, the combined score CPS, and the molecular dynamics and diatomics
tasks); the results were not submitted to the leaderboard. The other models of Fig.~\ref{fig:matbench} are the 13
leaderboard models that were pretrained on OMat24 and fine-tuned on MPtrj and sAlex according to their papers or
model cards (the benchmark's commit 8869a88 of 31 October 2026, the last scored with the rules of our runs; models
with the same training sets but no stated training scheme are left out, Supplementary Section~S5), and all combined scores are computed from their components with the
leaderboard's formulas. The fine-tunes start from the OMat24 models of Fig.~\ref{fig:speed} (Supplementary
Table~S2).

\textit{SPICE.} MD of water and proteins (Supplementary Section~S6\,A): \texttt{mirap/kk} (MIRAP-X and MACE-OFF through ML-IAP) in
FP32 on one GH200, 1~fs; water: 512 molecules, NVT at 0.997~g/cm$^3$ and 298.15~K for 200~ps (analysis after
50~ps) and NPT at 298.15~K and 1~atm for 500~ps (mean over 100--500~ps), Nos\'e--Hoover thermostat and barostat;
crambin: PDB 1EJG~\cite{jelsch2000accurate} with hydrogens added, in 3,776 waters, minimised, NPT at 300~K for 1.6~ns (MIRAP-X 215~ps);
Ace-(Ala)$_{15}$-Nme in
vacuum, Langevin at 300~K for 0.5~ns and a ramp to 900~K over 3~ns (three replicas), and at 1500~K for 100~ps with
0.5-fs steps (bond integrity).

\textit{UNEP16 properties.} Elastic constants, vacancy formation energies, surface energies of three low-index
surfaces and phonon dispersions follow the protocol of the TorchNEP evaluation~\cite{wu2026torchnep} of the published
models, from the experimental lattice constants; the prismatic and pyramidal hcp slabs end in the low-energy
termination of the DFT reference. Melting points come from two-phase coexistence in cells of
3,840--8,450 atoms that evolve at zero pressure for 500~ps after half of each cell is melted; a run counts when both
phases survive, otherwise it is repeated from another starting temperature (Supplementary Section~S7).

\section{Data availability}

OMat24~\cite{barrosoluque2026open}, MPtrj~\cite{deng2023chgnet}, sAlex~\cite{barrosoluque2026open},
MatPES~\cite{kaplan2025foundational}, SPICE~\cite{eastman2023spice}, TorsionNet-500~\cite{rai2022torsionnet},
WBM~\cite{wang2021predicting} and the UNEP16 dataset~\cite{song2024general} are publicly available from their original
publications, and the crambin structure from the Protein Data Bank (1EJG). The trained MIRAP models are
publicly available at \url{https://github.com/mushroomfire/MIRAP_models}.

\section{Code availability}

The MIRAP code, with its training, its ASE calculator and the LAMMPS pair style \texttt{mirap/kk}, is available at
\url{https://github.com/mushroomfire/mirap}. The simulations used LAMMPS~\cite{lammps} (\url{https://www.lammps.org}),
and the properties of the UNEP16 models were computed with MDAPY~\cite{mdapy} (\url{https://github.com/mushroomfire/mdapy}).

\section{Author Contributions Statement}

Y.W. developed the code, performed the simulations, analysed the data, visualised the results, and contributed to
writing the manuscript.
X.C. contributed to code testing and validation, data visualisation and manuscript preparation.
T.M., A.E. and T.A.-N. contributed to results analysis and manuscript preparation. M.A. conceived and supervised the project and contributed to manuscript preparation.
All authors reviewed and approved the final manuscript.

\section{Competing interests}

The authors declare no competing interests.

\begin{acknowledgments}

Y.~W., T.~M. and M.~A. acknowledge the support from FinnCERES flagship (grant no.~151830423), Business Finland
(grant nos.~211835, 211909, and 211989), the Research Council of Finland (grant no.~13361245), and the Future Makers
program. M.~A. acknowledges support from the Academy of Finland Center of Excellence program (program nos. 278367
and 317464), as well as the Finnish Cultural Foundation.
T.~M. acknowledges support from the Research Council of Finland (grant no.~130265).
A.~E. acknowledges support from the European Union Horizon
2020 research and innovation program under Grant Agreement No.~857470, from the European Regional Development Fund
under the Foundation for Polish Science International Research Agenda PLUS program (Grant No.~MAB PLUS/2018/8), and
from the initiative of the Ministry of Science and Higher Education ``Support for the activities of Centers of
Excellence established in Poland under the Horizon 2020 program'' (Agreement No.~MEiN/2023/DIR/3795). T.A.-N. and
X.C. have been supported in part by the Academy of Finland grants nos. 370057 and 373647. The authors acknowledge the
computational resources provided by the Aalto University School of Science ``Science-IT'' project, CSC (Finland)
\textit{via} the project 2015437, as well as Finnish LUMI Extreme Scale Access project 462001507.

\end{acknowledgments}

\bibliography{myref}

\end{document}


\title{\texorpdfstring{Supplementary Information for\\
``Co-designing interatomic potentials with molecular dynamics shifts the accuracy--speed Pareto
frontier''}{Supplementary Information}}

\author{Yongchao Wu}
\email{yongchao.wu@aalto.fi}
\affiliation{CSM group, Department of Applied Physics, Aalto University, P.O. Box 15600, 00076 Aalto, Espoo, Finland}

\author{Xiaoya Chang}
\affiliation{MSP group, Department of Applied Physics, Aalto University, P.O. Box 15600, 00076 Aalto, Espoo, Finland}

\author{Tero M\"{a}kinen}
\affiliation{CSM group, Department of Applied Physics, Aalto University, P.O. Box 15600, 00076 Aalto, Espoo, Finland}

\author{Amin Esfandiarpour}
\affiliation{NOMATEN Centre of Excellence, National Centre for Nuclear Research, A. Soltana 7 St., 05-400 Otwock, Poland}

\author{Tapio Ala-Nissila}
\affiliation{MSP group, Department of Applied Physics, Aalto University, P.O. Box 15600, 00076 Aalto, Espoo, Finland}
\affiliation{{Interdisciplinary Centre for Mathematical Modelling and Department of Mathematical Sciences, Loughborough University, Loughborough, Leicestershire LE11 3TU, United Kingdom}}

\author{Mikko Alava}
\email{mikko.alava@aalto.fi}
\affiliation{CSM group, Department of Applied Physics, Aalto University, P.O. Box 15600, 00076 Aalto, Espoo, Finland}

\date{\today}

\maketitle

\tableofcontents
\listoftables
\listoffigures

\clearpage
\section{The MIRAP model and its training}
\label{sec:model}

This section states the equations of the model in the order of evaluation (Methods summarises them), then its
training with every training run of this work, and lists the architectures of the tiers at its end. Cutoffs, widths
and the other sizes are settings of a model and appear as symbols; Section~\ref{sec:training} gives the values of
every training of this work and Section~\ref{sec:tiers} those of the tiers.

\subsection{Radial functions and moments}

The network gives the energy of a given configuration as a sum of atomic energies, to which all tiers add the screened nuclear
repulsion $U_\text{ZBL}$ (Section~\ref{sec:zbl}),
\begin{equation}
U = \sum_i U_i + U_\text{ZBL},
\label{eq:energy}
\end{equation}
with $U_i$ the energy of atom $i$ (Eq.~\ref{eq:readout_energy}). For a pair list of cutoff $r_\text{c}$ the envelope and the Chebyshev basis of
NEP~\cite{fan2021neuroevolution} are
\begin{equation}
\chi(r) = \tfrac12\left[\cos(\pi r/r_\text{c}) + 1\right],\qquad
f_k(r) = \tfrac12\left[T_k\!\left(2(r/r_\text{c}-1)^2-1\right)+1\right],\quad k = 0,\dots,N_\text{b}-1,
\end{equation}
for $r < r_\text{c}$, with $\chi(r) = 0$ beyond and $T_k$ the Chebyshev polynomials of the first kind. Two sets of radial
functions are built on them: $\Phi$ on the radial list ($r_\text{c} = r_\text{R}$, $W_0$ channels) and $\Psi$
on the angular list ($r_\text{c} = r_\text{A} \le r_\text{R}$, $W_1$ channels). Each set has its own channel functions
and $N_\text{m}$ modes,
\begin{equation}
g_c(r) = \chi(r)\sum_{k} \Gamma_{kc}f_k(r),\qquad
\varphi_\mu(r) = \chi(r)\sum_{k} \Lambda_{k\mu}f_k(r),\quad \mu = 1,\dots,N_\text{m},
\end{equation}
shared by all elements and modulated by the element $t$ of the neighbour by feature-wise linear modulation
(FiLM)~\cite{perez2018film}, with shared modes as in DPA4C~\cite{li2026dpa4c},
\begin{equation}
\Phi^t_c(r) = (1+\gamma^t_c)\,g_c(r) + \beta^t_c\,\chi(r) + \sum_{\mu=1}^{N_\text{m}} u^t_{c\mu}\,\varphi_\mu(r),
\label{eq:film}
\end{equation}
and $\Psi^t_c$ likewise; $\gamma$ and $\beta$ start at zero and $u$ at random values of standard deviation 0.1. Since $f_0 = 1$, every
trained function is a Chebyshev expansion, $\Phi^t_c = \chi\sum_k[(1+\gamma^t_c)\Gamma_{kc} + \beta^t_c\delta_{k0} +
\sum_\mu u^t_{c\mu}\Lambda_{k\mu}]f_k$, of which the MD kernel stores one set of coefficients per neighbour element. With $\mathbf r_{ij} = \mathbf r_j - \mathbf r_i$ and $t_j$ the element of
atom $j$, the moments of atom $i$ are
\begin{equation}
A_{i,0c} = \frac{1}{s_{i,0}}\sum_{j:\,r_{ij}<r_\text{R}}\Phi^{t_j}_c(r_{ij}),\qquad
A_{i,lmc} = \frac{1}{s_{i,\text{A}}}\sum_{j:\,r_{ij}<r_\text{A}}\Psi^{t_j}_c(r_{ij})\,Y_{lm}(\hat{\mathbf r}_{ij}),
\label{eq:moments}
\end{equation}
for $l = 1,\dots,L$, $m = -l,\dots,l$ and $c = 1,\dots,W_l$ (degree $l$ uses the first $W_l$ channels of $\Psi$),
normalised by the smooth coordination numbers
\begin{equation}
s_{i,0} = \Big(\sum_{j:\,r_{ij}<r_\text{R}}\chi(r_{ij})^2 + \tfrac14\Big)^{1/2},\qquad
s_{i,\text{A}} = \Big(\sum_{j:\,r_{ij}<r_\text{A}}\chi(r_{ij})^2 + \tfrac14\Big)^{1/2},
\end{equation}
each with the envelope of its list. The real spherical harmonics $Y_{lm}$ are Schmidt semi-normalised,
$\sum_m Y_{lm}(\hat{\mathbf u})Y_{lm}(\hat{\mathbf v}) = P_l(\hat{\mathbf u}\cdot\hat{\mathbf v})$, so that every
degree has the same scale.

\subsection{Invariants}

For one atom, whose index is dropped in this section, the moments of degree $l \ge 1$ form a $(2l+1)\times W_l$
matrix $A_l$. A channel mix and probes,
\begin{equation}
\tilde A_l = A_l\,(I + M_l),\qquad P_l = \tilde A_l V_l,
\end{equation}
with $M_l \in \mathbb R^{W_l\times W_l}$ starting at zero and $V_l \in \mathbb R^{W_l\times K_l}$ at orthonormal
columns ($V_l = I$, not trained, where $K_l = W_l$), are learned and shared by all elements. The contractions use the real Gaunt coefficients
\begin{equation}
\mathcal G^{l_1l_2l_3}_{m_1m_2m_3} \propto \frac{1}{4\pi}\oint Y_{l_1m_1}Y_{l_2m_2}Y_{l_3m_3}\,\mathrm d\Omega,
\end{equation}
scaled to unit Frobenius norm for each triple of degrees, with the first nonzero entry positive. Only triples that
satisfy the triangle rule with an even sum $l_1+l_2+l_3$ are used, which makes every contraction below invariant under
rotations and reflections. The descriptor $\mathbf q_i$ concatenates, in this order, the scalar moments $A_{0c}$
($c \le W_0$), the channel Gram matrices of a set of low degrees,
\begin{equation}
G^l_{cc'} = \sum_m \tilde A_{lmc}\tilde A_{lmc'},\qquad c \le c',
\label{eq:gram}
\end{equation}
the bispectrum of the probes and the norms of couplings of two probes,
\begin{equation}
B^{l_1l_2l_3}_{abc} = \sum_{m_1m_2m_3}\mathcal G^{l_1l_2l_3}_{m_1m_2m_3}P_{l_1m_1a}P_{l_2m_2b}P_{l_3m_3c},\qquad
Q^{l_1l_2L'}_{ab} = \sum_{M}\Big(\sum_{m_1m_2}\mathcal G^{l_1l_2L'}_{m_1m_2M}P_{l_1m_1a}P_{l_2m_2b}\Big)^2,
\label{eq:bispectrum}
\end{equation}
over a set of degree triples $l_1 \le l_2 \le l_3 \le L$, a set of coupling paths $(l_1, l_2, L')$ and the probe
indices $a \le K_{l_1}$, $b \le K_{l_2}$, $c \le K_{l_3}$, the Gram diagonals of the degrees without a Gram matrix
and the same-channel triples of NEP4~\cite{song2024general},
\begin{equation}
d^l_c = \sum_m \tilde A_{lmc}^2,\qquad
T^{l_1l_2l_3}_c = \sum_{m_1m_2m_3}\mathcal G^{l_1l_2l_3}_{m_1m_2m_3}\tilde A_{l_1m_1c}\tilde A_{l_2m_2c}
\tilde A_{l_3m_3c}\ \ (c \le \min(W_{l_1}, W_{l_2}, W_{l_3})),
\end{equation}
and the normalisers $s_0$ and $s_\text{A}$. On the path $(2,1,1)$, with a probe of degree 2 as a symmetric traceless
matrix $\mathsf S$ and one of degree 1 as a vector $\mathbf p$, the norm $Q^{211}_{ab}$ is proportional to
$|\mathsf S\mathbf p|^2$, a contraction of the MTP type~\cite{shapeev2016moment}. Of a symmetric contraction only
the independent entries are kept (see \textit{Descriptor blocks} below). Each feature is then centred and divided
by its range on the training data, with the mean $\bar{\mathbf q}$ and the extremes $\mathbf q^\text{max}$ and
$\mathbf q^\text{min}$ over all training atoms computed once before training,
\begin{equation}
\hat{\mathbf q}_i = \big(\mathbf q_i - \bar{\mathbf q}\big)\oslash\big(\mathbf q^\text{max} - \mathbf q^\text{min}\big),
\label{eq:standardise}
\end{equation}
with $\oslash$ the elementwise (Hadamard) division.

\subsection{Fitting network}

The input of the fitting network is $\hat{\mathbf x}_i = \hat{\mathbf q}_i$, extended by the features of the
message layers where a model has them: $[\hat{\mathbf q}_i, \hat{\mathbf m}_i]$ with the invariant message layer
(MIRAP-XL) and $[\hat{\mathbf q}_i, \mathbf z_i]$ with the equivariant layers (MIRAP-X; Eqs.~\ref{eq:mp_out} and
\ref{eq:x_out}). One network for all elements maps $\mathbf x_0 = [\hat{\mathbf x}_i, \mathbf e_{t_i}]$, with
$\mathbf e_t$ a learned element embedding, through $N$ hidden layers,
\begin{equation}
\mathbf x_n = \mathrm{SiLU}\Big(\sum_{k=1}^{K}\alpha_k\,(\mathbf x_{n-1}W_{n,k} + \mathbf b_{n,k})\Big),
\quad n = 1,\dots,N,
\label{eq:mole}
\end{equation}
to the atomic energy
\begin{equation}
U_i = \mathbf x_N\cdot\mathbf w_{t_i} + \hat{\mathbf x}_i\cdot\mathbf v_{t_i} + \varepsilon_{t_i},
\label{eq:readout_energy}
\end{equation}
where $\mathbf w_t$ and $\mathbf v_t$ (the linear term) start at zero and the references $\varepsilon_t$ are set in
closed form (Section~\ref{sec:training}). The $K$ experts of each hidden layer are mixed by weights that depend
only on the composition of the structure~\cite{wood2025uma},
\begin{equation}
\boldsymbol\alpha = \mathrm{softmax}\big(\mathrm{SiLU}(\bar{\mathbf c}\,\Omega_1 + \boldsymbol\omega_1)\,\Omega_2 + \boldsymbol\omega_2\big),
\qquad \bar{\mathbf c} = \sum_t c_t\,\tilde{\mathbf e}_t,
\end{equation}
with $c_t$ the fraction of atoms of element $t$, $\tilde{\mathbf e}_t$ a 16-dimensional embedding of its own and a
hidden width of 32. For a fixed composition the mixture is one network with the weights $W_n(\boldsymbol\alpha) =
\sum_k\alpha_kW_{n,k}$ and biases $\mathbf b_n(\boldsymbol\alpha) = \sum_k\alpha_k\mathbf b_{n,k}$, which the MD kernel
evaluates; with $K = 1$ the network has no experts.

\subsection{The message layer of MIRAP-XL}

Each atom computes $C_\text{M}$ features from its standardised descriptor, with one hidden layer,
\begin{equation}
\mathbf h_j = \mathrm{SiLU}(\hat{\mathbf q}_jH_1 + \mathbf b_{t_j})\,H_2,
\label{eq:mp_h}
\end{equation}
and these are summed over the neighbours within $r_\text{M}$ with radial functions that are the same for every
pair of elements, $\Phi^\text{M}_c(r) = \chi(r)\sum_k \Gamma^\text{M}_{kc}f_k(r)$ ($r_\text{c} = r_\text{M}$):
\begin{equation}
A^{(1)}_{i,lmc} = \frac{1}{s_{i,\text{M}}}\sum_{j:\,r_{ij}<r_\text{M}}\Phi^\text{M}_c(r_{ij})\,
Y_{lm}(\hat{\mathbf r}_{ij})\,h_{j,c},\qquad l = 0,\dots,L_\text{M},\ c \le W^\text{M}_l,
\end{equation}
with widths $W^\text{M}_l$, $Y_{00} = 1$ and the coordination number $s_{i,\text{M}} = (\sum_{j:\,r_{ij}<r_\text{M}}
\chi(r_{ij})^2 + 1/4)^{1/2}$ of this list. A readout of their own (mix, probes, Gram matrices, bispectrum, coupled
norms and Gram diagonals, as for the local descriptor) gives the message features $\mathbf m_i$, standardised as in
Eq.~\ref{eq:standardise},
\begin{equation}
\hat{\mathbf m}_i = \big(\mathbf m_i - \bar{\mathbf m}\big)\oslash\big(\mathbf m^\text{max} - \mathbf m^\text{min}\big),
\label{eq:mp_out}
\end{equation}
but with the statistics of the initial weights on training batches of about $3\times10^5$ atoms, also fixed before
training.
The elements enter through $\mathbf h_j$ and the fitting network. In MD only $\mathbf h$ ($C_\text{M}$ numbers per atom) is
exchanged with the ghost atoms.

\subsection{The equivariant layers of MIRAP-X}

Every atom carries features $h^l \in \mathbb R^{(2l+1)\times C}$ for $l = 0,\dots,L_\text{X}$, which start as
$h^0_i = [\hat{\mathbf q}_i, \boldsymbol\tau_{t_i}]\,E_0 + \mathbf b_{E_0}$ ($\boldsymbol\tau_t$ an element embedding
of its own) and $h^l_i = 0$ for $l \ge 1$; here and below $\mathbf b_E$ is the bias of the matrix $E$. The sub-layers
read the features through an RMS norm with one scale per atom and learned scales $\boldsymbol\zeta^l \in \mathbb R^C$
per degree and channel,
\begin{equation}
\mathcal N_{\boldsymbol\zeta}(h)^l_{mc} = \frac{\zeta^l_c\,h^l_{mc}}{(\rho + 10^{-6})^{1/2}},\qquad
\rho = \frac{1}{L_\text{X}+1}\sum_{l=0}^{L_\text{X}}\frac{1}{(2l+1)C}\sum_{m,c}\big(h^l_{mc}\big)^2,
\end{equation}
so that a degree that vanishes by symmetry stays small. Each of the $N_\text{X}$ layers acts on the pairs within $r_\text{X}$
($\chi$ and $f_k$ with $r_\text{c} = r_\text{X}$) as follows, every sub-layer with scales $\boldsymbol\zeta$ of its
own; $\sigma$ is the logistic sigmoid.
\begin{enumerate}
\item With $\tilde h = \mathcal N_{\boldsymbol\zeta}(h)$: an edge embedding and per-degree gains,
\begin{equation}
\boldsymbol\epsilon_{ij} = \mathrm{SiLU}\big([\chi f_0(r_{ij}),\chi f_1(r_{ij}),\dots, \boldsymbol\tau_{t_i},
\boldsymbol\tau_{t_j}]\,E_1 + \mathbf b_{E_1}\big),\qquad
\boldsymbol\gamma^l_{ij} = \big(\boldsymbol\epsilon_{ij}E_2 + \mathbf b_{E_2}\big)_l \in \mathbb R^{2C}.
\end{equation}
\item Messages by SO(2) convolution~\cite{passaro2023reducing,fu2025learning}: with $R_{ij}$ a rotation that takes
$\hat{\mathbf r}_{ij}$ to the $z$ axis and $D^l$ its real Wigner matrices, the features of both ends are rotated into
the edge frame, $x^l_{ij} = \boldsymbol\gamma^l_{ij}\odot D^l(R_{ij})\,[\tilde h^l_j, \tilde h^l_i] \in \mathbb
R^{(2l+1)\times 2C}$, and mixed by one matrix per order $m$,
\begin{equation}
y^l_{ij,\pm m} = \sum_{l'=m}^{L_\text{X}} x^{l'}_{ij,\pm m}\,S^{(m)}_{l'l},\qquad l \ge m,\quad m = 0,\dots,L_\text{X},
\end{equation}
with $S^{(m)}_{l'l} \in \mathbb R^{2C\times C}$ the same for $+m$ and $-m$. A map of this form commutes with the
rotations about $z$ and the reflections in planes that contain $z$, the stabiliser of the edge in O(3); the messages
therefore do not depend on the choice of $R_{ij}$, and the model is O(3)-equivariant.
\item Attention~\cite{liao2024equiformerv2} and aggregation: sigmoid weights for $H$ heads, each acting on $C/H$ channels,
\begin{equation}
\mathbf a_{ij} = \sigma\big(\mathrm{SiLU}([\boldsymbol\epsilon_{ij}, \tilde h^0_i, \tilde h^0_j]\,O_1 +
\mathbf b_{O_1})\,O_2 + \mathbf b_{O_2}\big),\qquad
\mu^l_i = \frac{1}{s_{i,\text{X}}}\sum_j \chi(r_{ij})\,\mathbf a_{ij}\odot D^l(R_{ij})^{\mathsf T}y^l_{ij},
\end{equation}
with $s_{i,\text{X}} = (\sum_j\chi(r_{ij})^2 + 1/4)^{1/2}$, and the update $h^l \leftarrow h^l + \mu^lJ_l$ (with a bias
for $l = 0$).
\item Channel-wise Gaunt products, with $\tilde h = \mathcal N_{\boldsymbol\zeta}(h)$,
\begin{equation}
h^{l_3}_{m_3c} \leftarrow h^{l_3}_{m_3c} + \sum_{(l_1,l_2):\,l_1\le l_2}\lambda^{l_1l_2l_3}_c\sum_{m_1m_2}
\mathcal G^{l_1l_2l_3}_{m_1m_2m_3}\,\tilde h^{l_1}_{m_1c}\,\tilde h^{l_2}_{m_2c},
\end{equation}
over every pair of degrees $\le L_\text{X}$ that couples to $l_3$.
\item A feed-forward network on the scalars and gated updates of the other degrees, with $\tilde h = \mathcal
N_{\boldsymbol\zeta}(h)$ and a hidden width that is a multiple of $C$,
\begin{equation}
\mathbf o = \mathrm{SiLU}(\tilde h^0F_1 + \mathbf b_{F_1}),\qquad h^0 \leftarrow h^0 + \mathbf oF_2 + \mathbf b_{F_2},\qquad
h^l \leftarrow h^l + (\tilde h^l\Xi_l)\odot\sigma(\mathbf oF_3 + \mathbf b_{F_3})_l\ \ (l \ge 1).
\end{equation}
\end{enumerate}
$J_l$, $\lambda$, $F_2$ and $\Xi_l$ start at zero, so every layer starts as the identity. The output appended to
$\hat{\mathbf q}_i$ is the normalised scalar channel,
\begin{equation}
\mathbf z_i = \mathcal N_{\boldsymbol\zeta}(h)^0_i \in \mathbb R^{C}.
\label{eq:x_out}
\end{equation}

\subsection{Short-range repulsion}
\label{sec:zbl}

The screened nuclear repulsion of Eq.~\ref{eq:energy} is that of Ziegler, Biersack and
Littmark~\cite{ziegler1985stopping} combined with the network as in NEP~\cite{liu2023largescale} and with the
typewise cutoffs of GPUMD~\cite{fan2022gpumd}:
\begin{equation}
U_\text{ZBL} = \sum_{i<j}\frac{e^2}{4\pi\varepsilon_0}\frac{Z_iZ_j}{r_{ij}}\,\phi\Big(\frac{r_{ij}}{a_{ij}}\Big)
f_\text{s}(r_{ij}),\qquad a_{ij} = \frac{0.46848~\text{\AA}}{Z_i^{0.23} + Z_j^{0.23}},
\label{eq:zbl}
\end{equation}
with $Z_i$ the atomic number of atom $i$, $e^2/4\pi\varepsilon_0 = 14.399645$~eV\,\AA,
$\phi(x) = 0.18175\,\mathrm e^{-3.1998x} + 0.50986\,\mathrm e^{-0.94229x} + 0.28022\,\mathrm e^{-0.4029x} + 0.02817\,\mathrm e^{-0.20162x}$, and the
switch $f_\text{s}(r) = \frac12[\cos(\pi r/r_\text{Z}) + 1]$ for $r < r_\text{Z}$ (zero beyond),
$r_\text{Z} = \min(\kappa(R_{t_i} + R_{t_j}), r_\text{Z}^\text{max})$, where $R_t$ is the covalent radius of element
$t$ (the table of GPUMD) and $\kappa$ and
$r_\text{Z}^\text{max}$ are settings of a model. The repulsion is part of the energy in training, so the network
learns the difference to it.

The models trained on SPICE and MPtrj, whose data hold no pairs below the bonding distances, also hand the short
range over to the repulsion. In units of $R_{t_i} + R_{t_j}$, the data edge $x_\text{d}$ of an element pair is the
distance, in bins of 0.01, below which the training data hold fewer than ten pairs of it. A pair with
$x_\text{d} < 1$ gets the window $x_\text{out} = \max(\min(x_\text{d}, x_\text{cap}), 0.3)$, $x_\text{in} =
x_\text{out} - 0.1$, with a cap $x_\text{cap}$ set per training; a pair with data only beyond $R_{t_i} + R_{t_j}$
gets $r_\text{out}$ at its data edge, and a pair with fewer than ten pairs in all $r_\text{out} = r_\text{R}$, so
that the network does not see it, both with $r_\text{in} = r_\text{out} - 0.1(R_{t_i} + R_{t_j})$ and $r_\text{out}
\le r_\text{R}$. In these models every radial function and envelope of the network (hence also the coordination
numbers $s$), including $\Phi^\text{M}$ and the edge embedding of X, is evaluated below $r_\text{out}$ at
\begin{equation}
r_\text{eff} = r_\text{out} - w\,p(\xi),\qquad p(\xi) = \xi - \xi^3 + \xi^4/2,\qquad \xi = \min\big((r_\text{out} -
r)/w,\ 1\big),\qquad w = (r_\text{out} - r_\text{in})/2,
\label{eq:takeover}
\end{equation}
with the true directions. $r_\text{eff}$ follows $r$ to second order at $r_\text{out}$ and stays at
$r_\text{out} - w/2$ from the middle of the window, $r = r_\text{out} - w$, inwards. The network thus sees no distance
shorter than a quarter of the window below $r_\text{out}$, and closer in only the repulsion changes with $r$; since
hardly any training pairs lie below $r_\text{out}$, the windows could also be set after training.
The OMat24 models, whose rattled and AIMD frames reach short distances, do without.

\subsection{Forces, virial and stress}

The energy depends on the positions through the pair vectors. With $\mathbf g_{ij} = \partial U/\partial\mathbf r_{ij}$
summed over every list a pair belongs to,
\begin{equation}
\mathbf F_k = -\frac{\partial U}{\partial\mathbf r_k} = \sum_{j}\mathbf g_{kj} - \sum_{i}\mathbf g_{ik},\qquad
W = -\sum_{(i,j)}\mathbf r_{ij}\otimes\mathbf g_{ij},\qquad \sigma = -W/V,
\end{equation}
over the ordered pairs; $\mathbf g_{ij}$ comes from automatic differentiation in training and from the hand-derived
adjoint in the MD kernel.

\subsection{Training}
\label{sec:training}

This part gives the equations of the training that Methods summarises; Table~\ref{tab:runs} lists every training
of this work with its recipe, loss weights, hardware and time.

\begin{table}[H]
\caption[Training runs]{\textbf{Training runs} of every model of the main text and of this Supplementary Information:
the training frames, epochs, atoms per step, the learning rate from $\eta_\text{max}$ to $\eta_\text{min}$
(Eq.~\ref{eq:lr}) with the linear warm-up in epochs, the GPUs of one training and its GPU hours (wall time times
GPUs; the evaluation not included). All trainings run in FP32 with TF32 matrix products and compiled force graphs,
with the loss weights $\lambda_E/\lambda_F/\lambda_W = 20/20/5$ unless stated and the weight decay
$\lambda_\text{d} = 10^{-3}$. GH200 with 96 or 144~GB.
$^a$One epoch of MPtrj (eight times), sAlex and 5\% of OMat24 without its energies, from the OMat24 model, with
$\lambda_E = 160$. $^b$The ablation of main-text Fig.~2a: the full model and its ten variants for MIRAP-S and for
MIRAP-M, three seeds each; GPU hours of all 33 trainings of a tier, of which M without probes takes 13.8 (4.6 per
training, 11 times the 0.43 of the full M, the mean of its three seeds). $^c$$\lambda_E = 160$ for the last third of the steps; the short range handed over to the repulsion
($x_\text{cap} = 0.6$). $^d$SPICE as split by MACE-OFF23
(the frames of 4.7\% of the training molecules, 44,759, held out for validation); with the neutral SPICE~2 subsets of
MACE-OFF24, MIRAP-2M and -2XL (161,245 new frames, split by molecule into training, validation and test); the short range handed over to the repulsion ($x_\text{cap} = 1.0$). $^e$MIRAP-S and -M without experts; 9,284 of the 105,464 frames held out for validation
(10\% of each kind of structure, with the small cells and the rarest kinds kept in training).}
\label{tab:runs}
\begin{ruledtabular}
\footnotesize
\begin{tabular}{lcccccccccc}
 & & & & & \multicolumn{5}{c}{GPU hours} \\
data (training frames) & epochs & atoms per step & learning rate (warm-up) & GPUs & S & M & L & XL & X \\
\colrule
OMat24 (100,824,585) & 12 (X: 5) & 30,000 & $4{\times}10^{-3}\to2{\times}10^{-6}$ (0.05) & 1 GH200 (X: 4 H200) & 3.7 & 8.3 & 16.5 & 24.6 & 138.6 \\
Matbench fine-tune$^a$ & 1 & 30,000 & $3{\times}10^{-4}\to10^{-6}$ (0.1) & 1 GH200 (X: 4) & 0.15 & 0.30 & 0.53 & 0.81 & 9.7 \\
MatPES PBE (391,393) & 150 & 8,192 & $4{\times}10^{-3}\to2{\times}10^{-6}$ (1) & 1 GH200 (X: 2) & 0.30 & 0.38 & 0.57 & 0.89 & 8.9 \\
MatPES r$^2$SCAN (349,242) & 150 & 8,192 & $4{\times}10^{-3}\to2{\times}10^{-6}$ (1) & 1 GH200 (X: 2) & 0.24 & 0.29 & 0.45 & 0.71 & 7.1 \\
ablation$^b$ (391,393) & 150 & 8,192 & $4{\times}10^{-3}\to2{\times}10^{-6}$ (1) & 1 GH200 & 12.4 & 26.8 & -- & -- & -- \\
MPtrj$^c$ (1,564,254) & 100 & 30,000 (X: 8,192) & $4{\times}10^{-3}\to2{\times}10^{-6}$ (1) & 1 GH200 (X: 4) & 1.2 & 2.4 & 4.2 & 6.7 & 110.8 \\
SPICE$^d$ (906,246) & 100 & 8,192 & $4{\times}10^{-3}\to2{\times}10^{-6}$ (1) & 1 GH200 & 1.9 & 2.1 & 2.7 & 3.9 & 28.0 \\
SPICE + SPICE~2$^d$ (1,051,487) & 100 & 8,192 & $4{\times}10^{-3}\to2{\times}10^{-6}$ (1) & 1 GH200 & -- & 2.6 & -- & 4.7 & -- \\
UNEP16$^e$ (96,180) & 150 & 128 frames & $3{\times}10^{-3}\to2{\times}10^{-6}$ (2) & 1 GH200 & 0.56 & 0.67 & -- & -- & -- \\
\end{tabular}
\end{ruledtabular}
\end{table}

\textit{Loss.} For a batch of frames $s$ with $N_s$ atoms, model predictions $\hat E_s$, $\hat{\mathbf F}_i$,
$\hat W_s$ and labels $E_s$, $\mathbf F_i$, $W_s$,
\begin{equation}
\mathcal L = \frac{\lambda_E}{n_E}\sum_s\frac{|\hat E_s - E_s|}{N_s}
+ \frac{\lambda_F}{n_F}\sum_i\big\|\hat{\mathbf F}_i - \mathbf F_i\big\|
+ \frac{\lambda_W}{n_W}\sum_s\frac{1}{6N_s}\sum_{a\le b}\big|\hat W_{s,ab} - W_{s,ab}\big|,
\label{eq:loss}
\end{equation}
where $n_E$ and $n_W$ count the frames with an energy and a virial label and $n_F$ the atoms with a force label, and
each sum runs over the labelled frames or atoms.

\textit{Optimiser.} Every weight matrix (those of the radial channel functions and modes, the readout mixes and probes,
the experts, each orthogonalised separately, the output vectors $\mathbf w_t$ and the matrices of the message and X
layers) is updated by Muon~\cite{jordan2024muon,liu2025muon}. For a matrix $\Theta \in \mathbb R^{d_1\times d_2}$ with
gradient $G_k$ at step $k$,
\begin{equation}
B_k = 0.95\,B_{k-1} + G_k,\qquad \Theta_k = (1 - \eta_k\lambda_\text{d})\,\Theta_{k-1}
- 0.2\sqrt{\max(d_1,d_2)}\;\eta_k\,\mathrm{NS}(G_k + 0.95\,B_k),
\label{eq:muon}
\end{equation}
with weight decay $\lambda_\text{d}$ and $\mathrm{NS}(X)$ five quintic Newton--Schulz steps towards the orthogonal
polar factor $(XX^{\mathsf T})^{-1/2}X$ of $X$: from $X/\|X\|_\text{F}$ (transposed if $d_1 > d_2$), each step
replaces $X$ by $aX + (bS + cS^2)X$ with $S = XX^{\mathsf T}$ and $(a,b,c) = (3.4445, -4.7750, 2.0315)$. The factor
$0.2\sqrt{\max(d_1,d_2)}$ gives the update the RMS size of an AdamW step. All other parameters (the FiLM modulations
$\gamma$, $\beta$ and $u$, the element embeddings, the gate of the experts, the biases, the linear term $\mathbf v_t$,
the scales and product weights of X, and a probe with a single column) are updated by
AdamW~\cite{loshchilov2019decoupled} with amsgrad~\cite{reddi2018onthe} ($\beta_1 = 0.9$, $\beta_2 = 0.999$, no weight
decay), under the same learning rate. The gradient is clipped to a global norm of 10 before each step.

\textit{Learning rate.} With $S$ steps in all and $S_\text{w}$ warm-up steps,
\begin{equation}
\eta_k = \begin{cases}
\eta_\text{max}\,(0.1 + 0.9\,k/S_\text{w}), & k < S_\text{w},\\[2pt]
\eta_\text{min} + \tfrac12(\eta_\text{max} - \eta_\text{min})\big[1 + \cos\big(\pi(k - S_\text{w})/(S -
S_\text{w})\big)\big], & k \ge S_\text{w},
\end{cases}
\label{eq:lr}
\end{equation}
with the values of each training in Table~\ref{tab:runs}. The energy and its gradients with respect to the pair vectors are traced
once as a graph and compiled with PyTorch Inductor~\cite{ansel2024pytorch2}.

\textit{Energy references.} The references $\varepsilon_t$ of Eq.~\ref{eq:readout_energy} are set in closed form.
Before the first step they are fitted to the training energies by ridge least squares,
$\boldsymbol\varepsilon = (C^{\mathsf T}C + \lambda_\text{r} I)^{-1}C^{\mathsf T}\mathbf E$, with $C_{st}$ the number of
atoms of element $t$ in frame $s$, $\mathbf E$ the training energies and $\lambda_\text{r}$ $10^{-6}$ times the mean
diagonal element of $C^{\mathsf T}C$, so that the network starts from the right per-atom scale. After every epoch, the
per-atom residuals $\Delta_s = (\hat E_s - E_s)/N_s$ of that epoch's batches are regressed on the element fractions
$c_{st} = C_{st}/N_s$, and the references are shifted by the least-squares correction, $\boldsymbol\varepsilon
\leftarrow \boldsymbol\varepsilon - \arg\min_{\boldsymbol\delta}\sum_s(\Delta_s - \mathbf c_s\cdot\boldsymbol\delta)^2$
(as the per-epoch bias solve of NEP). The final model's references are shifted in the same way by the L1 fit
$\arg\min_{\boldsymbol\delta}\sum_s|\Delta_s - \mathbf c_s\cdot\boldsymbol\delta|$ on every training frame (30 steps
of iteratively reweighted least squares), the estimator that matches the loss. On OMat24 this refit lowers the validation energy
error by 1.1--1.5~meV/atom (S: from 24.8 to 23.7, XL: from 17.8 to 16.3~meV/atom on the 50,000 validation frames
monitored during training) and leaves forces and stresses unchanged. A fine-tune starts by refitting the references
of the loaded model on the new data, since the per-element energies move with the DFT settings (pseudopotentials,
Hubbard corrections) of another data set.

\subsection{The tiers}
\label{sec:tiers}

Table~\ref{tab:tiers} lists the architectures of the five tiers as trained on OMat24 and MatPES (the presets of the
code); the other data sets use the same architectures, with the exceptions stated in Methods.

\begin{table}[H]
\caption[The MIRAP tiers]{\textbf{The MIRAP tiers} (OMat24 and MatPES models). Shared by all tiers: 89 elements, radial cutoff
$r_\text{R} = 6$~\AA, $N_\text{b} = 9$ Chebyshev functions, FiLM radial functions with $N_\text{m} = 4$ modes,
channel Gram matrices on degrees 1 and 2, the coupling path $(2,1,1)$, a 32-dimensional element embedding, $K = 8$
composition experts in every hidden layer, the per-element linear term (except the OMat24 X and its OAM fine-tune, below) and the typewise ZBL repulsion
($\kappa = 0.7$, $r_\text{Z}^\text{max} = 2.5$~\AA). Widths: radial channels per degree $l = 0,\dots,L$; probe ranks:
probes per degree $l \ge 1$. $D$: the input of the fitting network (local descriptor plus the features of the
message or X layers). XL has two fitting networks: $3\times384$ on MatPES and SPICE (the preset), $1\times512$ on
OMat24, in the OAM fine-tune and on MPtrj, where one wide layer extrapolates more smoothly to isolated dimers. The OMat24 X was trained
before the linear term existed and has none, nor has its fine-tune.}
\label{tab:tiers}
\begin{ruledtabular}
\begin{tabular}{lccccc}
 & S & M & L & XL & X \\
\colrule
angular cutoff $r_\text{A}$ (\AA) & 5 & 5 & 5 & 6 & 6 \\
widths & [16, 8, 6, 4] & [24, 12, 10, 8, 6] & [32, 16, 12, 8, 6] & [64, 16, 12, 8, 6] & [64, 16, 12, 8, 6] \\
probe ranks & [2, 2, 1] & [4, 4, 2, 2] & [8, 4, 4, 2] & [8, 4, 4, 2] & [4, 2, 2, 1] \\
Gram diagonals & $l = 3$ & $l = 3, 4$ & $l = 3, 4$ & $l = 3, 4$ & $l = 3, 4$ \\
same-channel triples & 4 & 5 & 5 & 5 & 5 \\
hidden layers & $2\times128$ & $2\times256$ & $3\times384$ & $3\times384$ / $1\times512$ & $3\times384$ \\
further layers & -- & -- & -- & 1 invariant message layer & 4 equivariant layers \\
$D$ & 119 & 393 & 792 & 824 + 1,016 & 411 + 64 \\
\end{tabular}
\end{ruledtabular}
\end{table}

Same-channel triples: $(2,2,2)$, $(1,1,2)$, $(1,2,3)$, $(2,3,3)$, and for $L = 4$ also $(1,3,4)$.

\textit{Descriptor blocks.} The local descriptor concatenates, in this order, the scalar moments ($W_0$), the channel
Gram matrices of degrees 1 and 2 ($W_l(W_l+1)/2$ each, the off-diagonal entries weighted by $\sqrt2$), the
bispectrum of the probes, the coupled norms of the $(2,1,1)$ path ($K_2K_1$), the Gram diagonals of the degrees
$l \ge 3$ ($W_l$ each), the same-channel triples (the smallest width of their degrees each) and the normalisers
$s_0$ and $s_\text{A}$. In
that order the local $D$ of Table~\ref{tab:tiers} is $16+57+16+4+4+20+2 = 119$ (S), $24+133+162+16+14+42+2 = 393$
(M), $32+214+452+32+14+46+2 = 792$ (L), $64+214+452+32+14+46+2 = 824$ (XL) and $64+214+63+8+14+46+2 = 411$ (X).
The bispectrum runs over every degree triple
$l_1 \le l_2 \le l_3 \le L$ that satisfies the triangle rule with an even sum: $(1,1,2)$, $(1,2,3)$, $(2,2,2)$ and
$(2,3,3)$ for $L = 3$, and also $(1,3,4)$, $(2,2,4)$, $(2,4,4)$, $(3,3,4)$ and $(4,4,4)$ for $L = 4$. Where a triple
repeats a degree, only the probe indices in sorted order are kept, each weighted by the square root of the number of
index tuples it stands for, so that the block keeps the norm of the full tensor; the probes of degree 1 of MIRAP-L,
for example, give $K_1(K_1+1)K_2/2 = 144$ invariants on $(1,1,2)$. The atom's moments hold $\sum_l (2l+1)W_l$
numbers: 98 (S), 220 (M), 250 (L) and 282 (XL, X).

The message layer of XL and the layers of X are given by Eqs.~\ref{eq:mp_h}--\ref{eq:x_out}, with the settings of
Table~\ref{tab:layers}.

\begin{table}[H]
\caption[The message layers of MIRAP-XL and MIRAP-X]{\textbf{The message layers of MIRAP-XL and MIRAP-X}
(Eqs.~\ref{eq:mp_h}--\ref{eq:x_out}). The 1,016 message features of XL are the 64 scalar moments, the Gram matrices
of degrees 1 and 2 (528 and 136), the bispectrum (240), the norms of the path $(2,1,1)$ (32) and the Gram diagonals of
degree 3 (16).}
\label{tab:layers}
\begin{ruledtabular}
\begin{tabular}{lcc}
 & XL: invariant message layer & X: equivariant layers \\
\colrule
layers & 1 & $N_\text{X} = 4$ \\
cutoff (\AA) & $r_\text{M} = 6$ & $r_\text{X} = 5$ \\
Chebyshev functions & 8 & 8 \\
degrees & $L_\text{M} = 3$ & $L_\text{X} = 4$ \\
features per atom & $C_\text{M} = 64$ (hidden layer 64) & $C = 64$ per degree \\
widths & [64, 32, 16, 16] & -- \\
probe ranks & [8, 4, 2] & -- \\
edge embedding & -- & 64 \\
element embedding & -- & 32 \\
attention heads & -- & $H = 4$ \\
feed-forward width & -- & $4C$ \\
features to the fitting network & 1,016 & 64 \\
\end{tabular}
\end{ruledtabular}
\end{table}

\clearpage
\section{MatPES}
\label{sec:matpes}

This section gives the training, validation and test errors of every tier on MatPES for both functionals and the
protocol of the property benchmarks of main-text Table~1.

\textit{Errors.} Table~\ref{tab:matpes_r2scan} gives the errors of every tier trained on the PBE and on the
r$^2$SCAN data (main-text Table~1 lists the PBE errors). In each of the three test errors the eight models fall
in the same order for both functionals, except MIRAP-M and MIRAP-L in the force error: 114.2 against 113.9~meV/\AA{}
on PBE, 142.0 against 143.5~meV/\AA{} on r$^2$SCAN.

\begin{table}[H]
\caption[MatPES errors, PBE and r$^2$SCAN]{\textbf{MatPES errors, PBE and r$^2$SCAN.} Mean absolute errors (MAEs) of the energy (meV/atom), forces
(meV/\AA) and stress (GPa, over the nine tensor components, as the MatGL code~\cite{ko2025materials} computes it), as training / validation / test
MAEs. M3GNet, CHGNet and TensorNet: Table~1 of Ref.~\cite{kaplan2025foundational} (random 90 / 5 / 5\% splits).
MIRAP: one training of 150 epochs per tier and functional, the official split of MatPES 2025.2 applied to the 2025.1
data (PBE 391,393 / 21,659 / 21,660 structures; r$^2$SCAN test 19,328 structures), FP32. Lower is better.}
\label{tab:matpes_r2scan}
\begin{ruledtabular}
\begin{tabular}{lcccccc}
 & \multicolumn{3}{c}{PBE} & \multicolumn{3}{c}{r$^2$SCAN} \\
model & $E$ & $F$ & $\sigma$ & $E$ & $F$ & $\sigma$ \\
\colrule
M3GNet & 40/45/45 & 155/177/181 & 0.73/0.90/0.89 & 38/45/44 & 172/208/210 & 0.77/0.98/0.97 \\
CHGNet & 27/32/31 & 81/124/136 & 0.38/0.62/0.64 & 26/27/30 & 86/150/156 & 0.36/0.71/0.74 \\
TensorNet & 33/36/36 & 121/138/148 & 0.60/0.70/0.70 & 32/34/34 & 139/163/163 & 0.65/0.75/0.75 \\
\colrule
MIRAP-S & 28/30/31 & 111/127/127 & 0.70/0.74/0.72 & 26/31/30 & 130/158/155 & 0.77/0.81/0.81 \\
MIRAP-M & 19/24/25 & 76/115/114 & 0.53/0.61/0.60 & 18/24/23 & 86/144/142 & 0.58/0.68/0.67 \\
MIRAP-L & 14/22/23 & 45/114/114 & 0.43/0.59/0.59 & 13/22/21 & 48/146/143 & 0.47/0.67/0.66 \\
MIRAP-XL & 12/20/21 & 34/101/100 & 0.37/0.55/0.54 & 11/20/19 & 36/130/127 & 0.40/0.62/0.61 \\
MIRAP-X & 10/15/17 & 27/65/64 & 0.27/0.38/0.38 & 9/15/14 & 29/86/85 & 0.29/0.42/0.42 \\
\end{tabular}
\end{ruledtabular}
\end{table}

\textit{MatCalc-Bench protocol.} The properties of main-text Table~1 use the benchmarks of MatCalc 0.6.0~\cite{liu2024matcalc} with the
2025.1 data sets of the MatPES paper~\cite{kaplan2025foundational}, unchanged except that every model runs through its
ASE calculator (MIRAP in float64 on the GPU; M3GNet, CHGNet and TensorNet as the MatPES-PBE models of matgl 1.2.7).
Elastic moduli: the Materials Project binaries, the structure relaxed to a residual force of 0.05~eV/\AA, normal strains
of $\pm0.5$ and $\pm1\%$ and shear strains of $\pm3$ and $\pm6\%$, $K_\text{VRH}$ and $G_\text{VRH}$ from the fitted
elastic tensor. Heat capacity: the Alexandria~\cite{schmidt2024improving} binaries, relaxed as above, finite-displacement phonons
(phonopy~\cite{phonopy}) in a
$2\times2\times2$ supercell with displacements of 0.015~\AA, $C_V$ at 300~K. Structures and formation energies: the WBM
sample, each DFT structure perturbed by random displacements of 0.1~\AA\ and relaxed to 0.05~eV/\AA; $d$ is the
CrystalNN fingerprint distance~\cite{zimmermann2020local,pan2021benchmarking} between the relaxed and the DFT structure, and the formation energy uses the Materials
Project elemental references relaxed with the same model. Force softening:
for each of the 979 WBM high-energy-state materials, the slope of the predicted against the DFT force components
(one means no softening). A calculation that fails (a relaxation that does not converge or a structure that falls
apart) is counted and left out; the table compares the models over the structures that all of them completed. The
property benchmarks are PBE data, so the r$^2$SCAN models are compared by their test errors only
(Table~\ref{tab:matpes_r2scan}), as in the MatPES paper.

\clearpage
\section{The LAMMPS implementation}
\label{sec:lammps}

This section details the pair style \texttt{mirap/kk} of the main text: its setup, the steps of a force call
(Algorithm~\ref{alg:force}), the parts that make it fast, its memory, where its time goes, the checks of its
correctness and, in the last part, what each of its decisions contributes to the speed (main-text Fig.~2b).

\textit{Setup.} \texttt{pair\_style mirap/kk [experts auto|dynamic] [chunk $N$|off]} and \texttt{pair\_coeff * *
model.txt El$_1$ El$_2$ \dots} read the exported model and map the LAMMPS atom types to its elements; the elements
that the simulation does not use are dropped. The pair style copies to the GPU, in FP32, the Chebyshev coefficients
of every radial function for every neighbour element (the trained functions of Eq.~\ref{eq:film} written as plain
Chebyshev expansions; the table is indexed by the elements of the centre and the neighbour, with the same entries for
every centre), the mixes, probes and standardisation of the readout, and the fitting network. The element
embedding enters only the first hidden layer, where $\mathbf e_t$ times its rows of $W_1(\boldsymbol\alpha)$ is
stored as a bias per element, so that the network in MD takes the descriptor alone as its input. The experts are merged for the simulated
composition: at the first force call of every run (\texttt{experts auto}, the default) or at every call
(\texttt{experts dynamic}, for simulations in which the composition changes), the pair style counts the atoms of each
element over all MPI ranks and, if the counts have changed, evaluates the gate, forms $W_n(\boldsymbol\alpha)$ and
$\mathbf b_n(\boldsymbol\alpha)$ in double precision on the host, and uploads the merged network.
Between merges a force call costs that of a model without experts.

\textit{The force call.} Algorithm~\ref{alg:force} lists the steps of one force call. Every step runs on the GPU;
at $10^6$ atoms kernels fill 99.4--99.9\% of a call. LAMMPS provides a full neighbour list within the largest
cutoff (\texttt{newton on}). The moment kernel runs one team of threads per atom over this list, keeps the pairs
within $r_\text{A}$ as the atom's angular list, and evaluates the radial functions from this coefficient table, which each team stages in its shared memory. The readout from the moments to the standardised
descriptor, and its adjoint, are generated code for the released architectures (below). The fitting network runs
as one matrix product per layer and direction over all atoms of a chunk, with elementwise kernels for the bias, the
activation and the energy; on NVIDIA GPUs the backward pass recomputes $\mathrm{SiLU}'$ from the stored
pre-activations. Two pair kernels then turn $\partial U/\partial A_i$ into the pair gradients $\mathbf g_{ij}$ over the
angular and the radial list and add them to the forces of both atoms of the pair, ghosts included. The pair style
then computes the virial from the forces and positions of the owned and ghost atoms, and LAMMPS returns the forces of
the ghost atoms to their owners (reverse communication). The screened repulsion is a pair kernel of its own.

\begin{algorithm}[H]
\caption[One force call of \texttt{mirap/kk}]{\textbf{One force call of \texttt{mirap/kk}} for a local tier; the
steps marked (M) are those of the message layer of XL. Without chunks the whole system is one chunk.}
\label{alg:force}
\begin{algorithmic}[1]
\If{the model has experts and this is the first call of the run (or \texttt{experts dynamic})}
  \State count the atoms of each element over all ranks; if the counts changed, merge the experts and upload the network
\EndIf
\For{each chunk $C$ of the owned atoms}
  \For{$i \in C$ \textbf{in parallel}, one team of threads per atom}
    \State angular list of $i$; moments $A_i$, $s_{i,0}$, $s_{i,\text{A}}$ from the coefficient table
    \Comment{Eq.~\ref{eq:moments}}
    \State $\hat{\mathbf q}_i \gets$ generated readout of $A_i$ \Comment{Eqs.~\ref{eq:gram}--\ref{eq:bispectrum}}
  \EndFor
  \State (M) $\mathbf h_i$, $i \in C$; forward communication of $\mathbf h$ to the ghosts; message moments and
  readout $\to \hat{\mathbf m}_i$
  \State $X_0 \gets [\hat{\mathbf x}_i]_{i\in C}$ (one row per atom)
  \For{$n = 1, \dots, N$} \Comment{Eq.~\ref{eq:mole}, experts merged}
    \State $Z_n \gets X_{n-1}W_n(\boldsymbol\alpha)$ (3$\times$TF32 GEMM); \quad $X_n \gets \mathrm{SiLU}(Z_n + B_n)$
    \Comment{$B_n$: rows $\mathbf b_n(\boldsymbol\alpha)$; $B_1$: a bias per element}
  \EndFor
  \State $U_i \gets (X_N)_i\cdot\mathbf w_{t_i} + \hat{\mathbf x}_i\cdot\mathbf v_{t_i} + \varepsilon_{t_i}$; \quad
  $(\bar X_N)_i \gets \mathbf w_{t_i}$ \Comment{Eq.~\ref{eq:readout_energy}; $\bar X = \partial U/\partial X$}
  \For{$n = N, \dots, 1$}
    \State $\bar X_{n-1} \gets \big(\bar X_n\odot\mathrm{SiLU}'(Z_n + B_n)\big)\,W_n(\boldsymbol\alpha)^{\mathsf T}$
    (3$\times$TF32 GEMM)
  \EndFor
  \State $\partial U/\partial\hat{\mathbf x}_i \gets (\bar X_0)_i + \mathbf v_{t_i}$
  \State (M) adjoint of the message readout $\to$ pair gradients and $\partial U/\partial\mathbf h_j$; reverse
  communication of $\partial U/\partial\mathbf h$; $\partial U/\partial\hat{\mathbf q}_i$ += adjoint of the feature
  network
  \State $\partial U/\partial A_i \gets$ generated adjoint readout of $\partial U/\partial\hat{\mathbf q}_i$
  \For{pairs $(i, j)$, $i\in C$, of the angular and the radial list \textbf{in parallel}}
    \State $\mathbf g_{ij} \gets \partial U/\partial\mathbf r_{ij}$ from $\partial U/\partial A_i$; \quad
    $\mathbf f_i$ += $\mathbf g_{ij}$, \ $\mathbf f_j$ $-$= $\mathbf g_{ij}$ (atomic adds)
  \EndFor
  \State repulsion: energy and forces of the pairs of $C$ \Comment{Eq.~\ref{eq:zbl}}
\EndFor
\State virial $\sum_k\mathbf r_k\otimes\mathbf f_k$ over owned and ghost atoms; LAMMPS: forces of the ghosts to
their owners (reverse communication)
\end{algorithmic}
\end{algorithm}

\textit{The message layer.} In XL the features $\mathbf h_j$ (Eq.~\ref{eq:mp_h}) are computed for the owned atoms
and sent to their ghost copies by the forward communication of LAMMPS before the message moments are built. In the
backward pass the gradients $\partial U/\partial\mathbf h_j$ that accumulate on ghost atoms are returned to their
owners by the reverse communication, and the adjoint of the feature network adds them to $\partial U/\partial\hat{\mathbf
q}_j$ before the local readout is differentiated. Only $\mathbf h$ and $\partial U/\partial\mathbf h$, 64 numbers per
atom, cross the MPI domains, and one cutoff of ghost atoms suffices. The radial functions of the message layer, the
same for every pair of elements, are read from cubic Hermite spline tables.

\textit{Generated readouts.} For each released architecture \texttt{kokkos/tools/gen\_atom.py} writes the readout and
its adjoint as straight-line code in which every index and Gaunt coefficient is a compile-time constant; the code
depends on the architecture only, so every model of a tier runs on it. Its speed is limited by instruction fetch
rather than by arithmetic. Other architectures run on an architecture-independent readout that reads the model's
shape at start-up; on a GH200 it runs S, M, L and XL at 45\%, 60\%, 72\% and 77\% of the speed of their generated
readouts (last part of this section).

\textit{Matrix products.} Each FP32 operand $a$ of the network's GEMMs is split into its TF32 rounding $a_\text{hi}$ and the
TF32 rounding of the rest, $a_\text{lo}$, and the product is accumulated as $a_\text{hi}b_\text{hi} + a_\text{hi}b_\text{lo} + a_\text{lo}b_\text{hi}$ in FP32 on the tensor
cores~\cite{ootomo2022recovering}: on Hopper with a \texttt{wgmma} kernel of mirap, on Ampere and Ada with CUTLASS.
Against cuBLAS's FP32 GEMM this raises the MD speed at $10^6$ atoms by 6\% (S), 16\% (M), 29\% (L) and 17\% (XL) on a
GH200 (last part of this section) and, measured earlier, by 8\%, 21\% and 40\% (S, M, L) on an A100, with LAMMPS
forces as close to an FP64 evaluation as with cuBLAS (largest deviation 4.7 against $4.1\times10^{-5}$~eV/\AA). HIP
builds use the FP32 GEMMs of rocBLAS.

\textit{Chunked evaluation and memory.} With
\texttt{chunk $N$} (by default $N = 2^{20}$) a system of more than $N$ owned atoms is evaluated in chunks of $N$
atoms, each running the steps of Algorithm~\ref{alg:force} with per-atom buffers sized by the chunk, while the
positions, the neighbour list and the forces remain those of the whole system. A chunk of a local tier needs nothing
from the other chunks. In XL the message moments of an atom need $\mathbf h$ of all its neighbours, so the chunked
mode runs three passes over the chunks and keeps only $\mathbf h$ and $\partial U/\partial\mathbf h$ for all atoms:
the first computes $\hat{\mathbf q}$ and $\mathbf h$, followed by the forward communication; the second recomputes
$\hat{\mathbf q}$, builds the message moments, evaluates the network, applies the direct part of $\partial
U/\partial\hat{\mathbf q}$ to the forces and accumulates $\partial U/\partial\mathbf h$, followed by the reverse
communication; the third recomputes $\hat{\mathbf q}$ and applies the part of $\partial U/\partial\hat{\mathbf q}$
that passes through $\mathbf h$. Since the forces are linear in $\partial U/\partial\hat{\mathbf q}$, the two parts
can be applied one after the other; the descriptor of XL is thus computed three times per step. Evaluated all at
once, the per-atom buffers of the readout and the network take 6.3 (S), 12.5 (M),
22.7 (L) and 22.6~kB (XL) per atom, and a 95-GiB GH200 holds 16, 8.1, 4.5 and 4.4 million atoms. In chunks of
$2^{20}$ only the neighbour list and the per-atom inputs and outputs scale with the system: 0.85~kB per atom for the
local tiers and 1.6~kB for XL, or 114, 107, 97 and 49 million atoms. Up to $2^{20}$ atoms the two modes are the same
evaluation. Above, S, M and L change by about 1\% or less, and XL,
whose message layer is evaluated per chunk, runs 19\% slower (4.8 against 5.9~Matom$\cdot$step/s, at both 2 and 4 million
atoms; main-text Fig.~3 uses the chunked mode, and the best throughput of XL is at $10^6$ atoms).

\textit{Where the time goes.} With $10^6$ random CrCoNi atoms on one GH200 (Nsight Systems, 50 force calls of the
kernel of main-text Fig.~3) a force call takes 14.5~ms with MIRAP-S, 34.3~ms with M, 70.1~ms with L and 162~ms with XL (the rest of an MD step
and the profiler add a few per cent).
In S the neighbour passes dominate (angular pairs 27\%, moments 21\%, radial pairs 7\%), and the GEMMs and the
readouts take 16\% each. In the wider tiers the network and the readout take over: GEMMs 29\% (M) and 45\% (L),
readouts 29\% and 27\%, while the moments fall to 13\% and 8\%. In XL the GEMMs take 36\%, the message pair kernels
27\% and the readouts of the local and the message layer 25\%.

\textit{Correctness.} For every tier the forces of the GPU kernels in FP32 agree with an FP64 evaluation of the same
model in the training code to within $4.8\times10^{-5}$~eV/\AA{} (CrCoNi cells of 108 and 6,912 atoms, with and
without the virial), and those of a CPU build in double precision to within $5\times10^{-11}$~eV/\AA{} (random models
of each architecture, with and without the ZBL takeover). One, two and four MPI ranks give the same forces to FP32
rounding, also in cells smaller than two cutoffs. Against an FP64 evaluation through ML-IAP the FP32 energy of the kernel
lies 2--5~$\mu$eV/atom and its pressure 1.0--1.8~bar above (MIRAP-S at about $-18{,}800$~bar: 5~$\mu$eV/atom, and
1.8~bar at 32,000 atoms, 1.3 and 1.5~bar in two cells of 108,000 and 1.3~bar at 500,000; MIRAP-M: 2~$\mu$eV/atom and
1.0~bar), so this small offset does not grow with the system.

\subsection{What each decision contributes}
\label{sec:kernel_ablation}

Main-text Fig.~2b compares \texttt{mirap/kk} with the same weights run as a PyTorch model through the ML-IAP
interface and undoes one decision of the kernel at a time (Methods); Table~\ref{tab:kernel_ablation} gives the
speeds and memories behind it. Multiplied together, the factors of the generated readout, the 3$\times$TF32
products and the merged experts come to 5.0 (S), 6.0 (M), 7.6 (L) and 4.5 (XL).

\begin{table}[H]
\caption[What each decision of \texttt{mirap/kk} contributes]{\textbf{What each decision of \texttt{mirap/kk} contributes} (main-text Fig.~2b; Methods): the OMat24 models of
main-text Fig.~3 with their weights fixed on one GH200. Speed in Matom$\cdot$step/s (best of two rounds; at
$10^6$ atoms for \texttt{mirap/kk}, the best size for ML-IAP) and in parentheses how many times slower than the full
kernel. The rows from the full kernel to the eight products per layer are from one job, so that their ratios are
exact; its GPU ran the full kernel 0.3--6\% faster than that of the speed benchmark (69.1, 29.7, 14.4 and
6.09~Matom$\cdot$step/s in main-text Fig.~3), within the spread between nodes. Without chunks:
at $2\times10^6$ atoms from the speed benchmark, chunked against not chunked. Memory: the slope of the peak GPU memory
between the two largest sizes, and the largest system on 95~GiB. MIRAP-XL uncompiled holds 32,000 atoms and runs out of
memory at 108,000, so its value comes from the one size, less the fixed memory of the compiled path.}
\label{tab:kernel_ablation}
\begin{ruledtabular}
\begin{tabular}{lcccc}
 & MIRAP-S & MIRAP-M & MIRAP-L & MIRAP-XL \\
\colrule
\multicolumn{5}{l}{\textit{Speed}} \\
full kernel & 69.3 & 30.1 & 15.1 & 6.44 \\
ML-IAP, compiled & 2.11 (32.9) & 1.15 (26.1) & 0.778 (19.4) & 0.457 (14.1) \\
ML-IAP, uncompiled & 0.899 (77.1) & 0.535 (56.2) & 0.370 (40.8) & 0.185 (34.8) \\
architecture-independent readout & 31.5 (2.20) & 18.0 (1.67) & 10.9 (1.39) & 4.96 (1.30) \\
FP32 GEMM of cuBLAS & 65.6 (1.06) & 26.0 (1.16) & 11.7 (1.29) & 5.48 (1.17) \\
eight products per layer & 32.4 (2.14) & 9.72 (3.09) & 3.53 (4.28) & 2.17 (2.97) \\
chunked / not chunked, $2\times10^6$ atoms & 69.1 / 69.8 & 29.7 / 29.4 & 14.4 / 14.3 & 4.80 / 5.90 \\
\multicolumn{5}{l}{\textit{Memory per atom (kB)}} \\
chunked & 0.85 & 0.85 & 0.85 & 1.58 \\
not chunked & 6.3 & 12.5 & 22.7 & 22.6 \\
ML-IAP, compiled & 55.5 & 95.2 & 113 & 204 \\
ML-IAP, uncompiled & 155 & 315 & 519 & $\approx$1,100 \\
\multicolumn{5}{l}{\textit{Largest system (million atoms)}} \\
chunked & 114 & 107 & 97 & 49 \\
not chunked & 16 & 8.1 & 4.5 & 4.4 \\
ML-IAP, compiled & 1.8 & 1.06 & 0.89 & 0.49 \\
ML-IAP, uncompiled & 0.66 & 0.31 & 0.19 & $\approx$0.09 \\
\end{tabular}
\end{ruledtabular}
\end{table}

\clearpage
\section{MD speed, memory and scaling}
\label{sec:speed}

This section gives the protocol and the full results of the speed benchmark of main-text Fig.~3 and the scaling of
\texttt{mirap/kk} across the four NVIDIA GH200 of one node.

\subsection{MD speed and memory}

\textit{Protocol.} Every model of main-text Fig.~3 ran on one NVIDIA GH200 (96~GB of HBM3 usable, 72 Grace cores;
CUDA 12.9, driver 595) with the same structures, MD settings and measurement. The structures are random
fcc solid solutions of Cr, Co and Ni in equal parts at $a = 3.53$~\AA, generated once with a fixed seed: $30^3$
cells (108,000 atoms), $63^3$ (1,000,188) and $80^3$ (2,048,000); larger MIRAP systems replicate the last. The
dynamics is NVE with a time step of 1~fs from velocities drawn at 300~K (the systems settle at 160--180~K) and a
neighbour skin of 1~\AA. A warm-up run (100 steps at 108,000 atoms, 20 at 1 and 2 million, 10 from 4 million on) is
followed by a timed run of 1,000, 200 or 50 steps, whose throughput is reported as atoms times steps per second of wall time
(Matom$\cdot$step/s). The saturated throughput of a model is the best over the sizes it holds; models that do
not hold 108,000 atoms ran fcc cells of $4n^3$ atoms up to the largest that fits, with the same settings. GPU memory is
sampled with \texttt{nvidia-smi} every 100~ms during the run, as the peak minus the idle baseline, and the largest
system per GPU is extrapolated linearly from the two largest sizes run to 95~GiB. Every model runs with FP32
arithmetic, without TF32, FP16 or BF16 (ORB's default TF32 matrix products would be 3.8--4.1 times faster). Repeats on
other nodes agree within a few per cent.

\textit{MIRAP.} S, M, L and XL run with \texttt{pair\_style mirap/kk} (mirap commit 5a65992; LAMMPS 2 Sep 2026,
Kokkos 5.2 with the CUDA backend; \texttt{-k on g 1 -sf kk -pk kokkos newton on neigh half}) from the released files
with all 89 elements,
whose composition experts the pair style merges for the simulated composition, in the default chunked mode (chunks of
$2^{20}$ atoms). MIRAP-X runs as its PyTorch model through LAMMPS' ML-IAP interface with Kokkos, compiled in float32 with
its fused edge operations.

\textit{Other potentials.} Each model ran in its fastest official configuration on this GPU: through its LAMMPS
interface where it has one, with the accelerations that interface supports, and through its authors' ASE calculator
only where it has no usable LAMMPS interface.
\begin{itemize}
\item DPA4C: \texttt{deepmd/kk} (DeePMD-kit 3.2.0.dev, commit f7e7b9e; LAMMPS 22 Jul 2025 update 4, Kokkos 4.6.2)
with compressed AOTInductor archives exported on the GH200 (\texttt{DP\_CUDA\_INFER=2}, \texttt{dp --pt-expt
compress}), a full neighbour list and \texttt{newton off}, as the style requires. The archives reproduce the
checkpoints to $2\times10^{-7}$~eV/atom and $1.3\times10^{-5}$~eV/\AA.
\item NEP89: GPUMD (commit 6d10c5ef of 27 September 2026, compiled for sm\_90).
\item MACE-OMAT-0, SevenNet (7net-omat) and Allegro: LAMMPS ML-IAP with Kokkos and cuEquivariance kernels, exported
in FP32 (MACE's default FP64 export takes 1.45 times as long); Allegro with \texttt{torch.compile}.
\item NequIP: ML-IAP with Kokkos, OpenEquivariance and \texttt{torch.compile} (L, XL), and NequIP-M through
\texttt{pair\_style nequip} (AOTInductor), whose ML-IAP path gave wrong forces. Compiled NequIP models intermittently
gave wrong forces on the GH200, so every NequIP run was checked against the model's ASE energies in the same job, and
only passing runs are reported.
\item TACE: ML-IAP with Kokkos, as an AOTInductor package with the EquivariantX kernels (TACE's documented workflow).
\item GRACE: the native Kokkos pair styles \texttt{grace/1l/kk/fp32}, \texttt{grace/2l/kk/fp32} and
\texttt{grace/3l/kk/fp32} (no TensorFlow).
\item PET: \texttt{metatomic/kk} with conservative forces. The official exports of S--XL make LAMMPS build neighbour
lists out to 15--50~\AA\ and receive empty ones from 4,000 atoms on, so they were re-exported with the same weights
for a single GPU; the re-exports match PET's ASE calculator to 0.003~meV/atom and 0.007~meV/\AA\ and its speed within
3\%.
\item ORB v3, eSEN-30M-OMat, MatRIS-10M-OMat, EquFlash and EquiformerV3, which have no usable LAMMPS interface: the
authors' ASE calculators, timed as single points (energy and forces) at growing cell sizes, the best throughput
reported. ORB with \texttt{torch.compile} and its GPU neighbour graph, eSEN with conservative forces, MatRIS in its
fast mode, EquFlash with cuEquivariance, EquiformerV3 in plain PyTorch (the official code has no fused kernels).
\end{itemize}
The PyTorch-based models were measured with PyTorch's \texttt{expandable\_segments} allocator, since the default
allocator reserves 80--95~GiB at almost any size. The software versions of every run are listed with the deposited
data.

\begin{figure}[H]
\centering
\includegraphics[width=\textwidth]{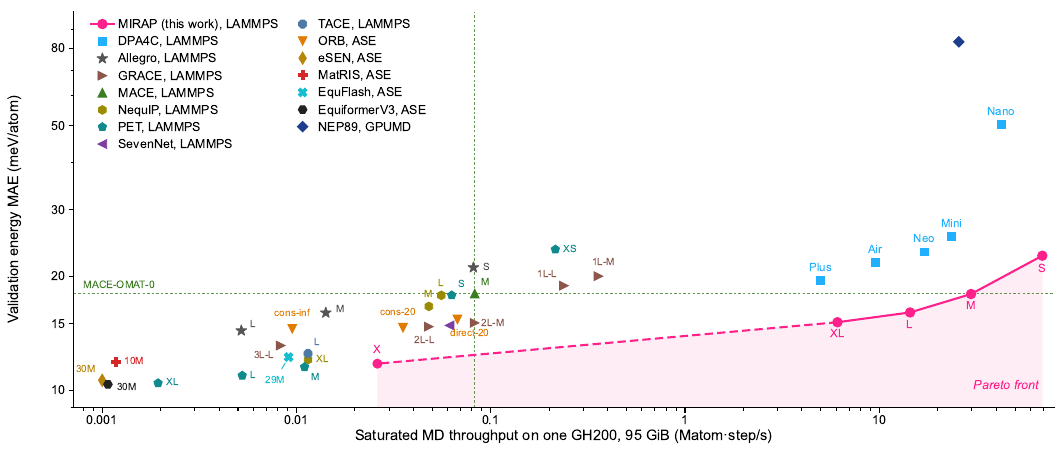}
\caption[Energy error on OMat24 against MD speed]{\textbf{Energy error on OMat24 against MD speed.} MAE of the energy on all 1,077,382 frames
of the OMat24 validation set against the saturated MD throughput on one NVIDIA GH200 (96~GB): the companion of
main-text Fig.~3a, which shows the force error, with the same models, markers and labels. Pink line and area: the
Pareto front of the MIRAP tiers (dashed on to MIRAP-X, another architecture, run through ML-IAP); dashed green lines:
the energy error and the speed of MACE-OMAT-0. The energies of the other models are taken with refitted element
references (Table~\ref{tab:omat24}).}
\label{fig:speed_energy}
\end{figure}

\textit{Values of every model.} Table~\ref{tab:omat24} lists the numbers behind main-text Fig.~3a,b and
Fig.~\ref{fig:speed_energy}: the energy, force and stress errors on the OMat24 validation set, the saturated
throughput and the largest system on one GH200 of each model.

\begin{table}[H]
\caption[OMat24 validation errors and MD speed of every model]{\textbf{OMat24 validation errors and MD speed of every
model} of main-text Fig.~3a,b and Fig.~\ref{fig:speed_energy}. MAEs on all 1,077,382 frames of the OMat24 validation
set: energy per atom (E), every force component (F) and the stress over its nine components (S); the saturated MD
throughput on one NVIDIA GH200 and the largest system that fits on it, measured as described in this section, with
the interface each model ran through. MIRAP S--XL in the chunked mode of \texttt{mirap/kk}. For the energies, here and
in Fig.~\ref{fig:speed_energy}, the per-element references of the other models were refitted by L1 on a fixed random
sample of $10^6$ OMat24 training frames (those of MIRAP are fitted on all training frames,
Section~\ref{sec:training}); with their own references their errors are at most 2.6~meV/atom higher. $^a$With its
own references, which come from training data computed with other DFT settings: 348.65~meV/atom.}
\label{tab:omat24}
\begin{ruledtabular}
\footnotesize
\begin{tabular}{lcccccc}
 & E & F & S & throughput & largest system & \\
model & (meV/atom) & (meV/\AA) & (GPa) & (Matom$\cdot$step/s) & (atoms) & interface \\
\colrule
MIRAP-S & 22.67 & 112.14 & 0.590 & 69.1 & $1.14{\times}10^{8}$ & \texttt{mirap/kk} \\
MIRAP-M & 17.95 & 94.81 & 0.529 & 29.7 & $1.07{\times}10^{8}$ & \texttt{mirap/kk} \\
MIRAP-L & 16.05 & 88.72 & 0.506 & 14.4 & $9.67{\times}10^{7}$ & \texttt{mirap/kk} \\
MIRAP-XL & 15.12 & 79.88 & 0.487 & 6.09 & $4.94{\times}10^{7}$ & \texttt{mirap/kk} \\
MIRAP-X & 11.75 & 51.41 & 0.408 & 0.0261 & $2.52{\times}10^{4}$ & ML-IAP \\
\colrule
NEP89 & 83.33$^a$ & 275.91 & 1.518 & 25.7 & $1.32{\times}10^{7}$ & GPUMD \\
\colrule
Allegro-OMat24-S 0.2 & 21.10 & 90.62 & 0.567 & 0.0814 & $4.30{\times}10^{4}$ & ML-IAP \\
Allegro-OMat24-M 0.2 & 16.02 & 76.50 & 0.511 & 0.0142 & $1.55{\times}10^{4}$ & ML-IAP \\
Allegro-OMat24-L 0.2 & 14.37 & 66.45 & 0.476 & 0.00520 & $5.87{\times}10^{3}$ & ML-IAP \\
\colrule
DPA4C-Nano & 50.42 & 367.02 & 0.957 & 42.5 & $7.30{\times}10^{6}$ & \texttt{deepmd/kk} \\
DPA4C-Mini & 25.47 & 128.34 & 0.628 & 23.6 & $7.30{\times}10^{6}$ & \texttt{deepmd/kk} \\
DPA4C-Neo & 23.19 & 122.48 & 0.607 & 17.0 & $7.20{\times}10^{6}$ & \texttt{deepmd/kk} \\
DPA4C-Air & 21.78 & 115.47 & 0.587 & 9.54 & $7.20{\times}10^{6}$ & \texttt{deepmd/kk} \\
DPA4C-Plus & 19.47 & 108.38 & 0.562 & 4.99 & $7.10{\times}10^{6}$ & \texttt{deepmd/kk} \\
\colrule
EquFlash-OMat24 & 12.23 & 59.25 & 0.443 & 0.00911 & $4.75{\times}10^{3}$ & ASE \\
EquiformerV3-OMat24 & 10.36 & 43.54 & 0.409 & 0.00107 & $7.99{\times}10^{2}$ & ASE \\
eSEN-30M-OMat & 10.62 & 46.73 & 0.423 & 0.00100 & $1.17{\times}10^{3}$ & ASE \\
\colrule
GRACE-1L-OMAT-medium-ft-E & 20.01 & 94.51 & 0.553 & 0.358 & $1.18{\times}10^{8}$ & \texttt{grace/kk} \\
GRACE-1L-OMAT-large-ft-E & 18.89 & 89.36 & 0.539 & 0.238 & $1.21{\times}10^{8}$ & \texttt{grace/kk} \\
GRACE-2L-OMAT-medium-ft-E & 15.06 & 70.60 & 0.480 & 0.0825 & $4.33{\times}10^{7}$ & \texttt{grace/kk} \\
GRACE-2L-OMAT-large-ft-E & 14.72 & 69.49 & 0.471 & 0.0480 & $1.60{\times}10^{7}$ & \texttt{grace/kk} \\
GRACE-3L-OMAT-large & 13.12 & 52.99 & 0.432 & 0.00830 & $4.81{\times}10^{5}$ & \texttt{grace/kk} \\
\colrule
MACE-OMAT-0 (medium) & 18.00 & 80.16 & 0.540 & 0.0827 & $2.87{\times}10^{4}$ & ML-IAP \\
MatRIS-10M-OMat & 11.86 & 58.59 & 0.423 & 0.00118 & $3.18{\times}10^{3}$ & ASE \\
\colrule
NequIP-OMat24-L 0.2 & 17.81 & 87.24 & 0.889 & 0.0556 & $3.92{\times}10^{4}$ & ML-IAP \\
NequIP-OMat24-M 0.2 & 16.65 & 82.31 & 0.538 & 0.0481 & $2.75{\times}10^{4}$ & \texttt{nequip} \\
NequIP-OMat24-XL 0.2 & 12.04 & 58.62 & 0.459 & 0.0115 & $1.35{\times}10^{4}$ & ML-IAP \\
\colrule
orb-v3-conservative-20-omat & 14.62 & 78.34 & 0.473 & 0.0353 & $7.55{\times}10^{4}$ & ASE \\
orb-v3-direct-20-omat & 15.38 & 77.23 & 0.485 & 0.0674 & $3.30{\times}10^{5}$ & ASE \\
orb-v3-conservative-inf-omat & 14.52 & 76.81 & 0.468 & 0.00951 & $1.97{\times}10^{4}$ & ASE \\
\colrule
PET-OMat-XS v1.0.0 & 23.55 & 106.35 & 0.542 & 0.215 & $1.66{\times}10^{5}$ & \texttt{metatomic/kk} \\
PET-OMat-S v1.0.0 & 17.82 & 59.23 & 0.419 & 0.0630 & $6.09{\times}10^{4}$ & \texttt{metatomic/kk} \\
PET-OMat-M v1.0.0 & 11.51 & 50.50 & 0.387 & 0.0110 & $1.33{\times}10^{4}$ & \texttt{metatomic/kk} \\
PET-OMat-L v1.0.0 & 10.93 & 47.69 & 0.378 & 0.00526 & $7.84{\times}10^{3}$ & \texttt{metatomic/kk} \\
PET-OMat-XL v1.0.0 & 10.44 & 44.34 & 0.368 & 0.00194 & $3.64{\times}10^{3}$ & \texttt{metatomic/kk} \\
\colrule
SevenNet (7net-omat) & 14.83 & 73.58 & 0.488 & 0.0614 & $2.88{\times}10^{4}$ & ML-IAP \\
TACE-OMat24-L & 12.49 & 56.00 & 0.446 & 0.0115 & $1.12{\times}10^{5}$ & ML-IAP \\
\end{tabular}
\end{ruledtabular}
\end{table}

\textit{Energy errors.} Main-text Fig.~3a plots the force errors; Fig.~\ref{fig:speed_energy} plots the energy errors
of the same models against the same throughputs.

\subsection{Parallel scaling on NVIDIA GPUs}
\label{sec:gh200_scaling}

Main-text Fig.~3c,d shows the scaling of \texttt{mirap/kk} on up to 256 GCDs of AMD MI250X GPUs; on the four NVIDIA
GH200 of one node it keeps 97--101\% of the single-GPU throughput per GPU (Methods, Table~\ref{tab:gh200_scaling}).

\begin{table}[H]
\caption[\texttt{mirap/kk} on one node of four GH200]{\textbf{\texttt{mirap/kk} on one node of four GH200} (one MPI rank per GPU; Methods): throughput in
Matom$\cdot$step/s on one, two and four GPUs, and in parentheses the efficiency against one GPU. Weak: the 2-million-atom
cell replicated once per GPU; strong: the cell replicated four times, 8.2 million atoms on every number of GPUs. At
2 million atoms per GPU MIRAP-XL runs chunked, which is why its throughput lies below the 6.1~Matom$\cdot$step/s of
main-text Fig.~3. Efficiencies above 100\% are within the run-to-run variation: the two single-GPU runs
of a tier differ by up to 1\%.}
\label{tab:gh200_scaling}
\begin{ruledtabular}
\begin{tabular}{lcccc}
model & & 1 GPU & 2 GPUs & 4 GPUs \\
\colrule
MIRAP-S & weak & 68.8 & 135.1 (98.1\%) & 266.1 (96.7\%) \\
 & strong & 68.1 & 134.7 (98.9\%) & 266.5 (97.9\%) \\
MIRAP-M & weak & 29.1 & 57.6 (98.9\%) & 116.4 (99.9\%) \\
 & strong & 29.0 & 57.5 (99.2\%) & 116.1 (100.1\%) \\
MIRAP-L & weak & 14.2 & 28.2 (98.9\%) & 57.6 (101.1\%) \\
 & strong & 14.2 & 28.2 (99.3\%) & 57.5 (101.3\%) \\
MIRAP-XL & weak & 4.82 & 9.44 (97.9\%) & 19.17 (99.3\%) \\
 & strong & 4.83 & 9.47 (98.2\%) & 19.19 (99.4\%) \\
\end{tabular}
\end{ruledtabular}
\end{table}

\clearpage
\section{Matbench Discovery}
\label{sec:matbench}

This section gives the Matbench Discovery results behind main-text Figs.~4 and 5a with all their components and the
short-range behaviour that the diatomics task tests.

The MIRAP models are the OMat24 tiers and MIRAP-X fine-tuned on MPtrj and sAlex (Methods), evaluated with the
benchmark's code: relaxations with FIRE and the Fr\'echet cell filter (force threshold 0.05~eV/\AA, at most 500
steps, float64), the $\kappa_{103}$ protocol, the 17 DynaMat trajectories and the diatomic sweep. The other models are
the 13 leaderboard models that were pretrained on OMat24 and fine-tuned on MPtrj and sAlex, as their papers or model
cards state, in the leaderboard of commit 8869a88 (31 October 2026). It is the last version scored with the rules of
our runs: on 1 November the DFT reference of the diatomics task was replaced and every model rescored, and on 23
November the RMSD AUC replaced the mean RMSD in the combined score and WBM was resynced to the current MP2020
corrections. Left out: models with the same training sets whose training scheme is not stated (AlphaNet-v1-OAM,
EquFlashV2, TECE-OAM-RRA-1.0, DPA-4.1-Air-OAM, DPA-4.1-Max-OAM, DPA-4.1C-Air-OAM, MACE-SOYO-OAM), models trained on
further data (DPA-4.1-Max-OAM-PFT, Prophet-OAME-MBD) and models the leaderboard marks as superseded. Their results are
those of the leaderboard's model files. All combined
scores in Tables~\ref{tab:mb_cps}--\ref{tab:mb_cds_parts} are computed with the leaderboard's formulas from the
listed components. The MIRAP runs used the GPUs at hand, A100, H200 and GH200 for the MD task and V100s for the
diatomic sweeps of MIRAP-M, -L and -XL, where the other models ran on H200s (GPU columns of Tables~\ref{tab:mb_cmds}
and \ref{tab:mb_cds}). The slower GPUs leave the MD scores unchanged, since the speed subscore of that task is full
below 9,000~s, and can only lower the speed subscore of the diatomics.

\squeezetable
\begin{table}[H]
\caption[Matbench Discovery: discovery, geometry and thermal conductivity]{\textbf{Matbench Discovery: discovery, geometry and thermal conductivity.} CPS $= 0.5\,\mathrm{F1} + 0.4\,(1-\kappa_\mathrm{SRME}/2) + 0.1\,(1-\mathrm{RMSD}/0.15$~\AA). F1 on the 215,488 unique prototypes. Models trained on OMat24 and fine-tuned on MPtrj and sAlex (the leaderboard models of this scheme: matbench-discovery commit 8869a88, 2026-10-31; MIRAP: our runs with the benchmark's code). $\uparrow$/$\downarrow$: higher/lower is better; in parentheses the weight in the combined score; best value in bold.}
\label{tab:mb_cps}
\begin{ruledtabular}
\begin{tabular}{l cccc}
model & CPS $\uparrow$ & F1 $\uparrow$ (0.5) & $\kappa_\mathrm{SRME}$ $\downarrow$ (0.4) & RMSD (\AA) $\downarrow$ (0.1) \\
\colrule
\textbf{MIRAP-S} & 0.769 & 0.805 & 0.414 & 0.0751 \\
\textbf{MIRAP-M} & 0.808 & 0.855 & 0.360 & 0.0711 \\
\textbf{MIRAP-L} & 0.826 & 0.875 & 0.327 & 0.0695 \\
\textbf{MIRAP-XL} & 0.849 & 0.883 & 0.237 & 0.0673 \\
\textbf{MIRAP-X} & 0.886 & 0.924 & 0.176 & 0.0618 \\
EquiformerV3+DeNS-OAM & \textbf{0.902} & \textbf{0.931} & \textbf{0.118} & 0.0595 \\
GRACE-3L-OAM-L & 0.900 & 0.925 & 0.121 & \textbf{0.0575} \\
PET-OAM-XL & 0.898 & 0.924 & 0.119 & 0.0595 \\
TACE-OAM-L & 0.889 & 0.910 & 0.126 & 0.0607 \\
eSEN-30M-OAM & 0.888 & 0.925 & 0.170 & 0.0608 \\
EquFlash & 0.888 & 0.919 & 0.158 & 0.0602 \\
Nequip-OAM-XL & 0.886 & 0.906 & 0.125 & 0.0630 \\
MatRIS-10M-OAM & 0.877 & 0.921 & 0.218 & 0.0601 \\
Nequip-OAM-L & 0.870 & 0.893 & 0.166 & 0.0647 \\
GRACE-2L-OAM-L & 0.865 & 0.883 & 0.169 & 0.0639 \\
Allegro-OAM-L & 0.840 & 0.895 & 0.319 & 0.0651 \\
GRACE-2L-OAM & 0.837 & 0.880 & 0.294 & 0.0666 \\
GRACE-1L-OAM & 0.761 & 0.824 & 0.517 & 0.0721 \\
\end{tabular}
\end{ruledtabular}
\end{table}

\squeezetable
\begin{table}[H]
\caption[Matbench Discovery: molecular dynamics]{\textbf{Matbench Discovery: molecular dynamics} (17 DynaMat NVT trajectories). Errors of the vibrational density of states (VDOS), angular distribution (ADF) and pressure in \%; time: wall time of all 17 rollouts; speed: its log-scale subscore (1 at 9,000~s, 0 at 300,000~s); GPU: as recorded with the predictions. Models trained on OMat24 and fine-tuned on MPtrj and sAlex (the leaderboard models of this scheme: matbench-discovery commit 8869a88, 2026-10-31; MIRAP: our runs with the benchmark's code). $\uparrow$/$\downarrow$: higher/lower is better; in parentheses the weight in the combined score; best value in bold.}
\label{tab:mb_cmds}
\begin{ruledtabular}
\begin{tabular}{l ccccccc}
model & CMDS $\uparrow$ & VDOS $\downarrow$ (0.3) & ADF $\downarrow$ (0.2) & pressure $\downarrow$ (0.3) & time (s) $\downarrow$ & speed $\uparrow$ (0.2) & GPU \\
\colrule
\textbf{MIRAP-S} & 0.757 & 25.5 & 1.64 & 54.4 & 2,493 & \textbf{1.000} & A100 \\
\textbf{MIRAP-M} & 0.777 & 24.4 & \textbf{1.26} & 49.2 & \textbf{2,034} & \textbf{1.000} & H200 \\
\textbf{MIRAP-L} & 0.785 & 24.0 & 1.26 & 46.8 & 2,184 & \textbf{1.000} & H200 \\
\textbf{MIRAP-XL} & \textbf{0.804} & 23.0 & 1.45 & 41.5 & 3,825 & \textbf{1.000} & A100 \\
\textbf{MIRAP-X} & 0.774 & 21.9 & 1.29 & \textbf{40.6} & 16,826 & 0.822 & GH200 \\
GRACE-2L-OAM-L & 0.759 & 22.8 & 1.39 & 43.1 & 18,446 & 0.795 & H200 \\
GRACE-2L-OAM & 0.751 & 23.3 & 1.43 & 50.3 & 13,960 & 0.875 & H200 \\
GRACE-1L-OAM & 0.749 & 24.8 & 1.49 & 52.9 & 11,657 & 0.926 & H200 \\
GRACE-3L-OAM-L & 0.739 & 22.0 & 1.28 & 43.2 & 27,173 & 0.685 & H200 NVL \\
TACE-OAM-L & 0.728 & 22.2 & 1.38 & 42.5 & 33,626 & 0.624 & H200 \\
EquFlash & 0.677 & 22.2 & 1.37 & 45.1 & 71,656 & 0.408 & H200 \\
Nequip-OAM-L & 0.670 & 22.4 & 1.46 & 49.1 & 65,074 & 0.436 & H200 \\
EquiformerV3+DeNS-OAM & 0.638 & 21.8 & 1.39 & 41.5 & 173,946 & 0.155 & H200 \\
PET-OAM-XL & 0.634 & \textbf{21.7} & 1.34 & 46.1 & 148,666 & 0.200 & H200 \\
eSEN-30M-OAM & 0.625 & 21.8 & 1.28 & 42.2 & 213,187 & 0.097 & H200 \\
Nequip-OAM-XL & 0.623 & 22.2 & 1.44 & 50.0 & 141,380 & 0.215 & H200 \\
Allegro-OAM-L & 0.602 & 23.2 & 1.44 & 47.1 & 228,312 & 0.078 & H200 \\
MatRIS-10M-OAM & 0.581 & 22.0 & 1.49 & 50.0 & 511,454 & 0.000 & H200 \\
\end{tabular}
\end{ruledtabular}
\end{table}

\squeezetable
\begin{table}[H]
\caption[Matbench Discovery: diatomics]{\textbf{Matbench Discovery: diatomics} (homonuclear dimers of H to U, 0.1 to 6~\AA, against PBE). CDS: the pillars weighted 4/9, 2/9, 1/9 and 2/9, times the fraction of the 87 elements completed; speed: log-scale subscore of the sweep's wall time (1 at 50~s, 0 at 5,000~s); excl.: formulas left out with a stated reason, as the leaderboard allows (MIRAP-XL: He--He, whose energy diverges below 0.39~\AA). Models trained on OMat24 and fine-tuned on MPtrj and sAlex (the leaderboard models of this scheme: matbench-discovery commit 8869a88, 2026-10-31; MIRAP: our runs with the benchmark's code). $\uparrow$/$\downarrow$: higher/lower is better; in parentheses the weight in the combined score; best value in bold.}
\label{tab:mb_cds}
\begin{ruledtabular}
\begin{tabular}{l cccccccc}
model & CDS $\uparrow$ & accuracy $\uparrow$ & geometry $\uparrow$ & speed $\uparrow$ & physicality $\uparrow$ & time (s) $\downarrow$ & excl. $\downarrow$ & GPU \\
\colrule
\textbf{MIRAP-S} & 0.846 & 0.785 & 0.801 & \textbf{1.000} & 0.936 & 50 & \textbf{0} & H200 \\
\textbf{MIRAP-M} & 0.851 & 0.815 & 0.820 & 0.900 & 0.929 & 79 & \textbf{0} & V100 \\
\textbf{MIRAP-L} & 0.730 & 0.645 & 0.666 & 0.882 & 0.886 & 86 & \textbf{0} & V100 \\
\textbf{MIRAP-XL} & 0.828 & 0.795 & 0.834 & 0.893 & 0.897 & 82 & 1 & V100 PCIe \\
\textbf{MIRAP-X} & 0.810 & 0.790 & \textbf{0.834} & 0.597 & 0.931 & 320 & \textbf{0} & H200 \\
Nequip-OAM-L & \textbf{0.870} & \textbf{0.860} & 0.809 & 0.981 & 0.893 & 55 & \textbf{0} & H200 \\
Allegro-OAM-L & 0.835 & 0.775 & 0.785 & \textbf{1.000} & 0.921 & \textbf{17} & \textbf{0} & H200 \\
TACE-OAM-L & 0.806 & 0.781 & 0.775 & 0.805 & 0.886 & 123 & \textbf{0} & H200 \\
Nequip-OAM-XL & 0.797 & 0.815 & 0.800 & 0.432 & \textbf{0.940} & 684 & \textbf{0} & H200 \\
GRACE-3L-OAM-L & 0.699 & 0.762 & 0.622 & 0.875 & 0.560 & 89 & \textbf{0} & H200 NVL \\
MatRIS-10M-OAM & 0.694 & 0.691 & 0.802 & 0.551 & 0.663 & 396 & \textbf{0} & H200 \\
GRACE-2L-OAM-L & 0.694 & 0.617 & 0.702 & 0.846 & 0.764 & 102 & \textbf{0} & H200 \\
eSEN-30M-OAM & 0.651 & 0.672 & 0.685 & 0.399 & 0.700 & 795 & \textbf{0} & H200 \\
GRACE-1L-OAM & 0.552 & 0.374 & 0.607 & 0.900 & 0.679 & 79 & \textbf{0} & H200 \\
GRACE-2L-OAM & 0.527 & 0.388 & 0.595 & 0.870 & 0.565 & 91 & \textbf{0} & H200 \\
PET-OAM-XL & 0.394 & 0.212 & 0.179 & 0.646 & 0.849 & 255 & \textbf{0} & H200 \\
EquFlash & 0.331 & 0.000 & 0.786 & 0.489 & 0.532 & 525 & 4 & H200 \\
EquiformerV3+DeNS-OAM & 0.269 & 0.372 & 0.099 & 0.456 & 0.141 & 613 & \textbf{0} & H200 \\
\end{tabular}
\end{ruledtabular}
\end{table}

\squeezetable
\begin{table}[H]
\caption[Matbench Discovery: the components of the diatomics pillars]{\textbf{Matbench Discovery: the components of the diatomics pillars.} Accuracy: energy (5/9) and force (4/9) MAE against PBE; geometry: repulsive-wall distance (1/2), bond length (1/3) and well depth (1/6) errors; physicality: energy jumps (2/5), force sign flips (2/5) and tortuosity (1/5). Models trained on OMat24 and fine-tuned on MPtrj and sAlex (the leaderboard models of this scheme: matbench-discovery commit 8869a88, 2026-10-31; MIRAP: our runs with the benchmark's code). $\uparrow$/$\downarrow$: higher/lower is better; in parentheses the weight in the combined score; best value in bold.}
\label{tab:mb_cds_parts}
\begin{ruledtabular}
\begin{tabular}{l cccccccc}
model & $E$ (eV) $\downarrow$ & $F$ (eV/\AA) $\downarrow$ & wall (\AA) $\downarrow$ & bond (\AA) $\downarrow$ & well (eV) $\downarrow$ & jump (eV) $\downarrow$ & flips $\downarrow$ & tortuosity $\downarrow$ \\
\colrule
\textbf{MIRAP-S} & 1.01 & 0.844 & 0.067 & 0.164 & 1.338 & \textbf{0.0789} & 1.333 & \textbf{1.001} \\
\textbf{MIRAP-M} & 0.862 & 0.74 & 0.065 & 0.153 & 1.066 & 0.0907 & 1.368 & \textbf{1.001} \\
\textbf{MIRAP-L} & 1.95 & 0.942 & 0.084 & 0.272 & 2.884 & 0.126 & 1.598 & 1.006 \\
\textbf{MIRAP-XL} & 0.788 & 1.07 & 0.074 & 0.138 & 0.741 & 0.221 & 1.453 & 1.004 \\
\textbf{MIRAP-X} & 1.03 & 0.749 & \textbf{0.060} & \textbf{0.111} & 1.244 & 0.103 & 1.345 & 1.002 \\
Nequip-OAM-L & \textbf{0.618} & \textbf{0.605} & 0.064 & 0.247 & 0.506 & 0.103 & 1.575 & 1.004 \\
Allegro-OAM-L & 0.921 & 1.09 & 0.146 & 0.121 & 0.385 & 0.0822 & 1.368 & 1.046 \\
TACE-OAM-L & 0.963 & 0.955 & 0.112 & 0.202 & 0.615 & 0.125 & 1.598 & 1.007 \\
Nequip-OAM-XL & 0.756 & 0.899 & 0.066 & 0.261 & 0.537 & 0.105 & \textbf{1.287} & 1.003 \\
GRACE-3L-OAM-L & 1.1 & 0.959 & 0.162 & 0.419 & 0.867 & 0.418 & 3.345 & 1.046 \\
MatRIS-10M-OAM & 1.23 & 1.55 & 0.079 & 0.210 & 0.652 & 0.295 & 2.816 & 1.033 \\
GRACE-2L-OAM-L & 1.93 & 1.29 & 0.141 & 0.201 & 1.535 & 0.616 & 1.897 & 1.053 \\
eSEN-30M-OAM & 1.06 & 2.03 & 0.231 & 0.168 & \textbf{0.298} & 0.531 & 2.322 & 1.091 \\
GRACE-1L-OAM & 3.43 & 1.68 & 0.155 & 0.197 & 3.257 & 0.899 & 2.149 & 1.086 \\
GRACE-2L-OAM & 3.42 & 1.53 & 0.138 & 0.265 & 3.284 & 1.72 & 2.195 & 1.075 \\
PET-OAM-XL & 3.77 & 2.97 & 0.349 & 1.189 & 2.904 & 0.168 & 1.770 & 1.028 \\
EquFlash & $1.1\times10^{29}$ & $1.8\times10^{30}$ & 0.132 & 0.159 & 0.336 & 345 & 1.398 & 1.021 \\
EquiformerV3+DeNS-OAM & 1.84 & 4.19 & 0.590 & 0.689 & 2.399 & 14.2 & 7.115 & 1.296 \\
\end{tabular}
\end{ruledtabular}
\end{table}

\textit{Trained on MPtrj alone.} In the compliant setting of the leaderboard MPtrj is the only training data.
Table~\ref{tab:mb_mptrj} compares the five MIRAP tiers trained from scratch on MPtrj (Methods) with the compliant
leaderboard models that report all three scores and the wall time of the molecular dynamics task.

\begin{table}[H]
\caption[Matbench Discovery, trained on MPtrj alone]{\textbf{Matbench Discovery, trained on MPtrj alone} (the leaderboard's compliant setting). The five MIRAP tiers
from scratch on MPtrj (100 epochs, the two-stage recipe with the ZBL takeover; Methods and Section~\ref{sec:zbl}), evaluated as in
Tables~\ref{tab:mb_cps}--\ref{tab:mb_cds_parts}; other models: the leaderboard's results (commit 8869a88, 31 October
2026) for the compliant models with all three scores and the wall time of the MD task, without those marked as
superseded. MD time: the 17 trajectories of the MD task, on an NVIDIA
H200 (MIRAP: GH200). The diatomic sweep of MIRAP-S to -XL ran on a V100, which lowers the speed part of their CDS;
that of MIRAP-X on an H200.}
\label{tab:mb_mptrj}
\begin{ruledtabular}
\begin{tabular}{lccccccr}
model & F1 & $\kappa_\mathrm{SRME}$ & RMSD (\AA) & CPS & CMDS & CDS & MD time (s) \\
\colrule
\textbf{MIRAP-S} & 0.658 & 0.742 & 0.0999 & 0.614 & 0.724 & 0.693 & 1,856 \\
\textbf{MIRAP-M} & 0.687 & 0.687 & 0.0962 & 0.642 & 0.739 & 0.660 & 2,268 \\
\textbf{MIRAP-L} & 0.710 & 0.681 & 0.0909 & 0.658 & 0.741 & 0.673 & 2,681 \\
\textbf{MIRAP-XL} & 0.707 & 0.574 & 0.0911 & 0.678 & 0.722 & 0.620 & 3,313 \\
\textbf{MIRAP-X} & 0.826 & 0.331 & 0.0737 & 0.798 & 0.744 & 0.694 & 17,005 \\
ORB v2 MPtrj & 0.765 & 1.726 & 0.1007 & 0.470 & 0.727 & 0.599 & 9,443 \\
MACE-SOYO-MPtrj & 0.777 & 0.350 & 0.0832 & 0.763 & 0.758 & 0.790 & 10,400 \\
GRACE-2L-MPtrj & 0.691 & 0.525 & 0.0897 & 0.681 & 0.698 & 0.355 & 14,813 \\
MACE-MP-0 & 0.669 & 0.682 & 0.0915 & 0.637 & 0.633 & 0.631 & 29,399 \\
Nequix MP & 0.751 & 0.446 & 0.0853 & 0.729 & 0.603 & 0.559 & 41,314 \\
BAM-MP-DeNS & 0.761 & 0.766 & 0.0832 & 0.672 & 0.610 & 0.710 & 53,100 \\
SevenNet-l3i5 & 0.760 & 0.550 & 0.0848 & 0.714 & 0.651 & 0.533 & 54,360 \\
Eqnorm MPtrj & 0.786 & 0.408 & 0.0837 & 0.756 & 0.639 & 0.709 & 61,241 \\
NequIP-MP-L & 0.761 & 0.466 & 0.0856 & 0.730 & 0.629 & 0.624 & 65,205 \\
HIENet & 0.777 & 0.642 & 0.0796 & 0.707 & 0.653 & 0.649 & 82,631 \\
CHGNet & 0.613 & 1.717 & 0.0950 & 0.400 & 0.554 & 0.298 & 87,024 \\
eqV2 S DeNS & 0.815 & 1.676 & 0.0757 & 0.522 & 0.615 & 0.255 & 93,184 \\
EquiformerV3+DeNS-MP & 0.863 & 0.275 & 0.0701 & 0.830 & 0.622 & 0.412 & 178,178 \\
eSEN-30M-MP & 0.831 & 0.340 & 0.0752 & 0.797 & 0.593 & 0.418 & 214,090 \\
DPA-4.0.1-Pro-MPtrj & 0.857 & 0.211 & 0.0687 & 0.840 & 0.598 & 0.123 & 263,604 \\
Allegro-MP-L & 0.751 & 0.504 & 0.0816 & 0.720 & 0.556 & 0.760 & 288,642 \\
MatRIS-10M-MP & 0.847 & 0.489 & 0.0717 & 0.778 & 0.593 & 0.281 & 508,484 \\
\end{tabular}
\end{ruledtabular}
\end{table}

\subsection{Short-range behaviour: the diatomics task}

The diatomics score of the wide tiers follows the depth of their fitting network. With three hidden layers of 384,
L scores 0.73 and XL 0.30: the deep networks extrapolate to wrong wall distances and bond lengths for several
transition-metal dimers (for XL the Cr and Ru wall distances are off by 2.6 and 1.8~\AA). With one hidden layer of
512, L scores 0.88 and the transition-metal dimers of XL are right. The released XL uses the one-layer network; L
keeps three layers, whose combined performance score is 0.029 higher (0.826 against 0.797).

One dimer remains wrong for XL: He$_2$, whose energy diverges below 0.39~\AA{} ($-2.6\times10^6$~eV at 0.1~\AA).
The cause is the message layer. For the compressed dimer the standardised message features at the input of the
fitting network reach $10^5$--$10^7$ in magnitude, while the standardised local features stay below 8; clipping the
message features to $[-1, 1]$ at the network input removes the divergence, clipping the local features changes
nothing. The standardisation divides each feature by a range fixed before training (Eqs.~\ref{eq:standardise} and
\ref{eq:mp_out}): the 824 local features have ranges between 0.081 and 19, the 1,016 message features, whose ranges
were taken with the initial weights, between $4.3\times10^{-4}$ and 9.1 (median 0.17, 10\% below 0.010), so a few
message features that hardly vary in bulk structures are amplified by up to $2.3\times10^3$. Helium is
the rarest element of the training data: it occurs in 484 of the 100.8 million OMat24 frames (8,410 atoms), in 80
MPtrj and in 19 sAlex frames, and the shortest He--He distance in any training frame is 1.24~\AA; the four worst
dimers of XL are the noble gases He, Xe, Ne and Kr, whose parameters are fixed by a few hundred frames each. The
leaderboard lets a model leave out formulas with a stated reason, at a cost of $1/87$ of the score per formula;
AlphaNet-v1-OAM and SevenNet-l3i5 leave out He--He for the same reason. We do the same: XL scores 0.828 without the
He--He curve and 0.40 with it.

\clearpage
\section{SPICE}
\label{sec:spice}

This section gives the results on SPICE that main-text Fig.~5b--e summarises: the test errors per subset, the torsion
barriers, the protocols and results of the simulations of water, a peptide and a protein, the MD speed on water and
the energy of stretched bonds.

\textit{Test errors.} Every model was evaluated in FP32 on all 50,195 frames of the MACE-OFF23 test set;
Table~\ref{tab:spice} gives the energy and force errors on each of its subsets.

\begin{table}[H]
\caption[SPICE test errors per subset]{\textbf{SPICE test errors per subset} (the MACE-OFF23 test set, 50,195 frames, all of them): energy
(meV/atom) / force (meV/\AA) MAEs, FP32. MIRAP trained from scratch on the MACE-OFF23 training set
(100 epochs, 8,192 atoms per step; XL with three hidden layers of 384); MIRAP-2M and -2XL with the neutral SPICE~2
additions of MACE-OFF24 (Methods); MACE-OFF23: the released models evaluated with the same script, which reproduces
the published per-subset errors.}
\label{tab:spice}
\begin{ruledtabular}
\begin{tabular}{lcccccccccc}
 & \multicolumn{7}{c}{MIRAP} & \multicolumn{3}{c}{MACE-OFF23} \\
subset & S & M & L & XL & X & 2M & 2XL & S & M & L \\
\colrule
PubChem & 4.14/75.8 & 2.30/46.8 & 1.32/34.6 & 0.81/22.1 & \textbf{0.17/4.9} & 2.30/47.5 & 0.79/22.4 & 1.43/36.8 & 0.92/21.7 & 0.91/15.8 \\
DES370K monomers & 1.85/36.2 & 1.00/20.7 & 0.61/15.3 & 0.44/9.6 & \textbf{0.13/1.5} & 0.95/21.1 & 0.43/9.7 & 1.04/17.6 & 0.63/9.4 & 0.59/6.6 \\
DES370K dimers & 1.42/25.5 & 0.79/13.7 & 0.53/9.1 & 0.37/5.6 & \textbf{0.13/1.7} & 0.80/14.4 & 0.37/5.8 & 0.98/16.3 & 0.58/9.1 & 0.55/6.7 \\
dipeptides & 1.72/53.3 & 1.02/32.5 & 0.75/24.7 & 0.37/13.3 & \textbf{0.07/2.5} & 1.04/32.6 & 0.34/13.2 & 0.84/25.1 & 0.52/14.3 & 0.42/10.2 \\
solvated amino acids & 2.30/62.8 & 1.85/46.0 & 1.59/41.2 & 0.63/19.7 & \textbf{0.21/4.7} & 1.50/39.8 & 0.49/15.3 & 1.60/38.6 & 1.21/23.3 & 0.98/19.4 \\
water & 1.91/34.7 & 1.28/22.7 & 1.09/19.8 & 0.48/11.0 & \textbf{0.27/3.3} & 0.92/17.9 & 0.41/7.9 & 1.67/28.5 & 0.76/15.3 & 0.83/13.6 \\
QMugs & 2.47/85.1 & 1.41/57.5 & 1.23/46.6 & 0.67/29.2 & \textbf{0.10/4.5} & 1.53/58.3 & 0.72/29.6 & 1.03/41.5 & 0.69/23.6 & 0.45/16.9 \\
\colrule
all & 3.29/67.4 & 1.82/41.3 & 1.08/30.5 & 0.67/19.3 & \textbf{0.16/4.3} & 1.83/42.0 & 0.66/19.6 & 1.29/33.3 & 0.81/19.5 & 0.79/14.3 \\
\end{tabular}
\end{ruledtabular}
\end{table}

\textit{Torsion barriers.} TorsionNet-500 as recomputed at the level of SPICE ($\omega$B97M-D3(BJ)/def2-TZVPPD) for
MACE-OFF: 500 drug-like fragments, each with a torsion scan of 24 points at 15$^\circ$ intervals. At every point the
model relaxes the DFT geometry with the scanned dihedral held at its grid value, with geomeTRIC and the settings of
the reference scans (delocalised internal coordinates, constraint enforcement 0.1, the Q-Chem convergence criteria, at
most 300 iterations). For each fragment the profile is taken relative to its minimum; the barrier height is the
difference between its maximum and minimum, and the error is the absolute difference between the model's barrier and
that of DFT, averaged over the fragments. The RMSD between the relaxed and the DFT geometries (all atoms, after
optimal superposition) is averaged over the points. Table~\ref{tab:torsion} gives the errors of every
model.

\begin{table}[H]
\caption[TorsionNet-500]{\textbf{TorsionNet-500} (500 fragments, 24 points each, constrained relaxations from the DFT geometries,
float64): MAE (median) of the torsion barriers, the RMS error of the profiles (kcal/mol) and the RMSD
of the relaxed geometries from DFT (\AA).}
\label{tab:torsion}
\begin{ruledtabular}
\begin{tabular}{lccc}
model & barrier MAE (median) & profile RMSE & RMSD \\
\colrule
MIRAP-S & 1.32 (0.99) & 1.01 & 0.131 \\
MIRAP-M & 0.83 (0.59) & 0.66 & 0.081 \\
MIRAP-L & 0.64 (0.44) & 0.51 & 0.063 \\
MIRAP-XL & 0.37 (0.26) & 0.28 & 0.037 \\
MIRAP-X & \textbf{0.049 (0.036)} & \textbf{0.039} & \textbf{0.004} \\
MIRAP-2M & 0.80 (0.56) & 0.62 & 0.076 \\
MIRAP-2XL & 0.33 (0.23) & 0.27 & 0.034 \\
MACE-OFF23 S & 0.54 (0.42) & 0.42 & 0.056 \\
MACE-OFF23 M & 0.31 (0.24) & 0.24 & 0.035 \\
MACE-OFF23 L & 0.24 (0.17) & 0.18 & 0.023 \\
MACE-OFF24 M & 0.42 (0.36) & 0.31 & 0.038 \\
\end{tabular}
\end{ruledtabular}
\end{table}

\subsection{Simulations with the SPICE models}
\label{sec:spice_sim}

The tests follow those of MACE-OFF~\cite{kovacs2025maceoff}, and the MACE-OFF models were run by us with the same
inputs on the same GPU rather than taken from the paper. Every simulation used LAMMPS on one NVIDIA GH200: MIRAP S--XL
with \texttt{mirap/kk}, MIRAP-X and MACE-OFF23 S, M, L and MACE-OFF24 M through the ML-IAP interface with Kokkos, the
MACE-OFF models exported in FP32 with cuEquivariance kernels (mace-torch 0.3.16, cuequivariance 0.12.0). On a
192-atom water box the LAMMPS forces agree with the models' float64 ASE calculators to $1.5\times10^{-5}$~eV/\AA\ or
better (MIRAP S, XL and X, MACE-OFF23 M and MACE-OFF24 M).

\textit{Water.} A cubic box of 512 molecules was built at 0.997~g\,cm$^{-3}$ (molecules on a grid, randomly oriented),
minimised and equilibrated for 20~ps at 300~K with MIRAP-M; a box of 64 molecules was prepared the same way. For the
structure, each model ran 200~ps of NVT
dynamics at 0.997~g\,cm$^{-3}$ and
298.15~K, with the radial distribution functions averaged over frames every 0.5~ps after the first 50~ps, and 500~ps
of NPT dynamics at 298.15~K and 1~atm (Nos\'e--Hoover thermostat and isotropic barostat with damping times of 0.1 and
1~ps, 1~fs time step), with the density the mean over the last 400~ps and the standard error of five blocks. The
references are the density of water at 298~K,
0.997~g\,cm$^{-3}$, and the O--O radial distribution function from X-ray diffraction at 295~K with its
uncertainty~\cite{skinner2013benchmark}; the O--H and H--H functions, whose intramolecular and hydrogen-bond peaks are
broadened by nuclear quantum effects that classical dynamics lacks, are compared with neutron diffraction only in
Supplementary Fig.~\ref{fig:water_rdf}~\cite{soper2000radial}.

\begin{figure}[H]
\centering
\includegraphics[width=\textwidth]{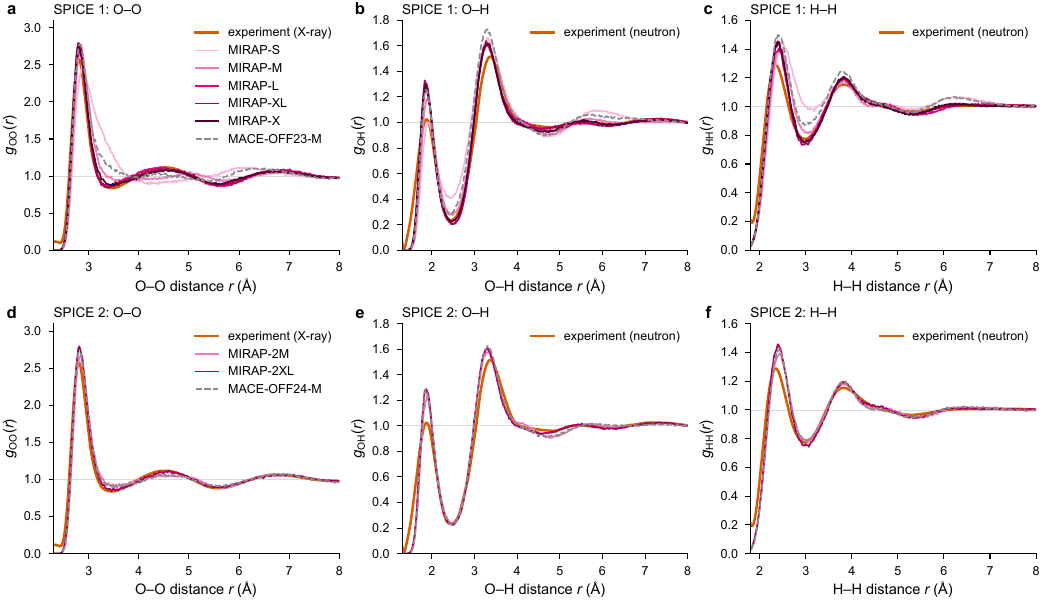}
\caption[Radial distribution functions of liquid water]{\textbf{Radial distribution functions of liquid water} with the SPICE models (512 molecules, NVT at
0.997~g\,cm$^{-3}$ and 298.15~K, frames every 0.5~ps over 50--200~ps; \textbf{a}--\textbf{c}, SPICE~1 models,
\textbf{d}--\textbf{f}, with the SPICE~2 additions). O--O against X-ray diffraction with its uncertainty (band)~\cite{skinner2013benchmark}; O--H and H--H
against neutron diffraction~\cite{soper2000radial}, without the intramolecular peaks. The first intermolecular O--H
and H--H peaks are higher than in experiment for every model (except the O--H peak of MIRAP-S), as expected of
classical nuclei.}
\label{fig:water_rdf}
\end{figure}

\textit{Peptide and protein.} Ace-(Ala)$_{15}$-Nme was built fully extended ($\phi = \psi = 180^\circ$) with OpenMM,
minimised in vacuum and simulated with a Langevin thermostat (damping time 1~ps) at 300~K for 500~ps, then heated from
300 to 900~K over 3~ns; the secondary structure of each frame (1~ps apart) was assigned with DSSP (mdtraj), and the
helix fraction counts the alanines in $\alpha$-, $3_{10}$- or $\pi$-helices. Crambin was taken from PDB entry 1EJG
(0.54~\AA), with the alternate locations A (Pro22, Leu25), without the crystal solvent, completed to pH~7 with
PDBFixer (net charge zero) and solvated with 3,776 water molecules in an orthorhombic box extending 1.2~nm beyond the
protein (11,970 atoms, no ions). After a minimisation it ran 1.6~ns of NPT dynamics at 300~K and 1~atm (1~fs, the
water settings above); after the first 0.3~ns, the C$_\alpha$ RMSD to the crystal structure and the per-residue
C$_\alpha$ RMSF are compared with the fluctuations implied by the crystallographic B-factors,
$\sqrt{3B/8\pi^2}$. MIRAP-X, through ML-IAP, ran for 215~ps in the 31~h of one job, with the first 50~ps left out.

\textit{Bond integrity.} The covalent bonds of the first frame (X--H shorter than 1.3~\AA, heavy-atom pairs shorter
than 1.7~\AA) count as broken in a frame when stretched beyond 2.0~\AA\ (X--H) or 2.4~\AA\ (heavy atoms). Besides the
ramp, Ace-(Ala)$_{15}$-Nme was minimised and held at 1500~K (Langevin, damping time 0.1~ps) for 100~ps with 0.5-fs
steps, two replicas per model: X--H bonds of 4--5~eV do not break at this temperature within 100~ps, so that a model
that breaks them extrapolates the stretched bond too softly.

\begin{figure}[H]
\centering
\includegraphics[width=\textwidth]{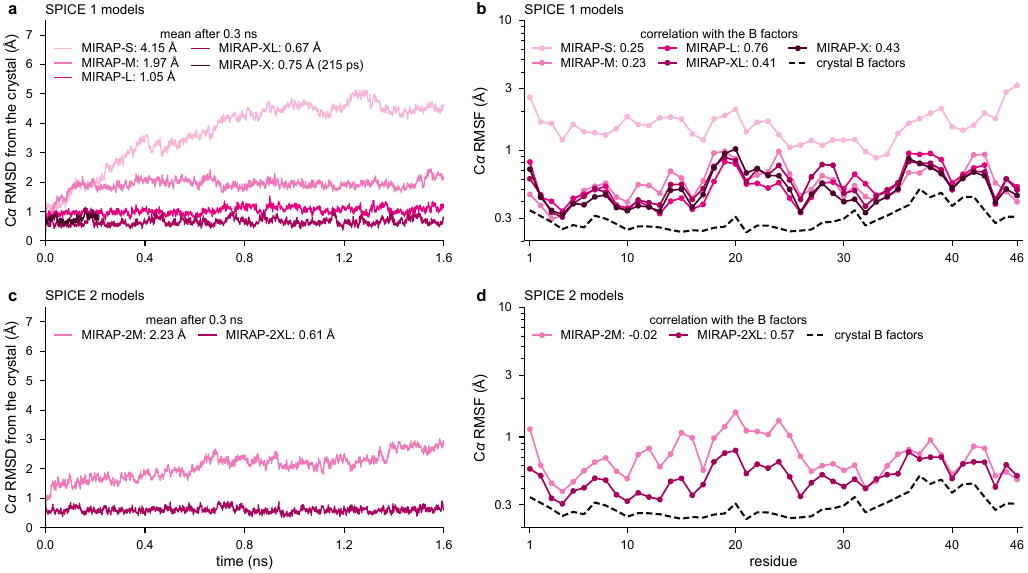}
\caption[Crambin in water with every SPICE model]{\textbf{Crambin in water with every SPICE model} (PDB 1EJG, 3,776 waters, NPT at 300~K and 1~atm, 1~fs;
\textbf{a}, \textbf{b}, SPICE~1 models, \textbf{c}, \textbf{d}, with the SPICE~2 additions). \textbf{a}, \textbf{c}, C$_\alpha$ RMSD from the crystal
structure, with its mean after 0.3~ns. \textbf{b}, \textbf{d}, Per-residue C$_\alpha$ RMSF after 0.3~ns against the
fluctuations implied by the crystallographic B factors, $\sqrt{3B/8\pi^2}$ (dashed), with their correlation. With
MIRAP-S and -2M backbone amide hydrogens leave the protein (Table~\ref{tab:spice_md}). MIRAP-X ran for 215~ps, its
mean and RMSF after 50~ps.}
\label{fig:crambin}
\end{figure}

\textit{Stability.} In water and in crambin at 300~K MIRAP-M, -L, -XL, -2XL and -X (215~ps) keep every covalent bond, except
one N--H of crambin that MIRAP-2XL stretches past 2~\AA\ in two frames at 1.48~ns before it returns. With
MIRAP-S and -2M backbone amide hydrogens of crambin move into the solvent within tens of picoseconds (15 and 14
hydrogens by 1.6~ns), and the structure drifts by 2--4~\AA; with MIRAP-M it keeps its bonds but drifts to 2.0~\AA,
and its residue fluctuations no longer follow the B factors (Fig.~\ref{fig:crambin}, Table~\ref{tab:spice_md}).
Once a simulation leaves the data, the local tiers break bonds. In the ramp of Ace-(Ala)$_{15}$-Nme to 900~K bonds,
mostly N--H, break in 14 of the 18 runs of the six local models, from 684~K up (none with MIRAP-S), and at 1500~K
every local SPICE model breaks a C--H, N--H or C--C bond within 0.5 to 53~ps, whereas MIRAP-X and MACE-OFF24-M keep
every bond for 100~ps in both replicas (MACE-OFF23-M in one of two). Section~\ref{sec:stretch} traces the difference
to the energy of stretched bonds.

\begin{table}[H]
\caption[The SPICE models in simulation]{\textbf{The SPICE models in simulation.} Water: NPT density at 298~K and 1~atm (g/cm$^3$; experiment
0.997) and the RMS difference of $g_\mathrm{OO}(r)$ at 0.997~g/cm$^3$ from X-ray diffraction over 2.3--8~\AA.
Crambin: mean C$_\alpha$ RMSD from the crystal after 0.3~ns (\AA), correlation of the C$_\alpha$ RMSF with the
B-factor fluctuations, and the number of hydrogen atoms that left their heavy atom by 1.6~ns (MIRAP-X: a run of
215~ps, after 50~ps). Ace-(Ala)$_{15}$-Nme:
replicas (of three) with a broken bond during the 300--900~K ramp and the set temperature of the first break; at
1500~K the time of the first broken bond in each replica (100~ps: none).}
\label{tab:spice_md}
\begin{ruledtabular}
\begin{tabular}{lccccccc}
model & density & $g_\mathrm{OO}$ RMS & crambin RMSD & RMSF--B corr. & H lost & ramp: broken & 1500~K: first break (ps) \\
\colrule
MIRAP-S & 1.137 & 0.257 & 4.15 & 0.25 & 15 & 0/3 & 8.0, 2.5 \\
MIRAP-M & 1.143 & 0.133 & 1.97 & 0.23 & 0 & 3/3 (712--787~K) & 5.0, 3.5 \\
MIRAP-L & 1.033 & 0.056 & 1.05 & 0.76 & 0 & 3/3 (684--771~K) & 2.0, 0.5 \\
MIRAP-XL & 1.003 & 0.060 & 0.67 & 0.41 & 0 & 2/3 (802--870~K) & 52.5, 3.0 \\
MIRAP-X & 0.997 & 0.064 & 0.75 & 0.43 & 0 & -- & 100, 100 \\
MACE-OFF23 M & 1.178 & 0.140 & -- & -- & -- & -- & 29.0, 100 \\
MIRAP-2M & 0.990 & 0.096 & 2.23 & $-0.02$ & 14 & 3/3 (771--870~K) & 1.5, 24.0 \\
MIRAP-2XL & 1.026 & 0.070 & 0.61 & 0.57 & 0 & 3/3 (753--859~K) & 11.5, 2.0 \\
MACE-OFF24 M & 1.073 & 0.084 & -- & -- & -- & -- & 100, 100 \\
\end{tabular}
\end{ruledtabular}
\end{table}

\textit{MD speed.} NVE runs (1~fs, velocities drawn at 300~K, 1~\AA\ skin) of the 64-molecule box and of the
512-molecule box replicated $n\times n\times n$ times were timed for 60~s each after a warm-up, up to the largest size
that fits in the GPU memory, every model in FP32 (Table~\ref{tab:water_speed}).

\begin{table}[H]
\caption[MD speed on liquid water]{\textbf{MD speed on liquid water}, one GH200, FP32: ns/day for 64 and 512
molecules (192 and 1,536 atoms), the highest throughput over the replicated boxes (Matom$\cdot$step/s, with the
number of atoms in parentheses) and the largest box of the sweep ($n$ = 1, 2, 4, 8, 16, 24, 32, 48) that fitted in
the GPU memory (for S, M and L the next, $1.7\times10^8$ atoms, did not; Section~\ref{sec:spice_sim}). MIRAP-S to -XL in
\texttt{mirap/kk}, MIRAP-X and MACE-OFF through ML-IAP; MIRAP-2M and -2XL have the architectures and the speed of M and
XL. MACE-OFF: the runs of 21 October 2026 on the same GPU type with the same inputs.}
\label{tab:water_speed}
\begin{ruledtabular}
\begin{tabular}{lcccc}
model & 192 atoms & 1,536 atoms & highest throughput & largest box \\
\colrule
MIRAP-S & 152.4 & 140.5 & 62.5 (50,331,648) & 50,331,648 \\
MIRAP-M & 113.2 & 105.9 & 28.5 (50,331,648) & 50,331,648 \\
MIRAP-L & 78.5 & 70.1 & 14.2 (50,331,648) & 50,331,648 \\
MIRAP-XL & 52.8 & 45.3 & 5.25 (786,432) & 21,233,664 \\
MIRAP-X & 1.0 & 0.9 & 0.0235 (12,288) & 12,288 \\
\colrule
MACE-OFF23 S & 2.8 & 2.8 & 0.447 (98,304) & 98,304 \\
MACE-OFF23 M & 2.2 & 2.0 & 0.168 (12,288) & 12,288 \\
MACE-OFF23 L & 1.5 & 1.5 & 0.0642 (12,288) & 12,288 \\
MACE-OFF24 M & 2.0 & 2.1 & 0.112 (12,288) & 12,288 \\
\end{tabular}
\end{ruledtabular}
\end{table}

\subsection{Bonds stretched beyond the data}
\label{sec:stretch}

SPICE holds no X--H bond longer than about 1.2~\AA\ (N--H data end at 1.15~\AA, C--H at 1.25~\AA, O--H at
1.10~\AA, then a few hundred pairs per 0.05~\AA\ against $5\times10^5$ in the peak) and no radicals or free atoms,
so the energy of a breaking bond is an extrapolation for every model trained on it. To see how each model
extrapolates, three bonds of each kind were stretched in the starting structure of Ace-(Ala)$_{15}$-Nme (backbone
N--H, C$_\alpha$--H, methyl C--H: the hydrogen moved along the bond; C$_\alpha$--C$_\beta$: the methyl group moved as
a whole), with everything else fixed, and the energies from the start were averaged over the three (float64; MIRAP
per-atom energies, MACE-OFF node energies). At 1.5~\AA, where the data thin out, the local MIRAP tiers lie 0.1 to
1.3~eV below MACE-OFF. From 2 to 3~\AA\ the X--H energies of MACE-OFF rise by a further 0.4--1.1~eV, while those of
MIRAP-S, -M and -L change by less than 0.2~eV (Table~\ref{tab:stretch}). The C$_\alpha$--C$_\beta$ bond behaves
differently: from 2.5 to 3.5~\AA\ its energy rises by 0.2--0.9~eV with every MIRAP model and falls by 0.2--0.7~eV
with MACE-OFF. An energy that falls as a bond is stretched further, as also for N--H with MIRAP-X and MIRAP-2XL, is
an artefact of the extrapolation. Split
by atom (C$_\alpha$--H at 2~\AA), the carbon gains about as much energy with the MIRAP models as with MACE-OFF (1.3--2.0 against
1.8--1.9~eV), but the hydrogen gains 0.2--0.9~eV against 0.9--1.7~eV: an atom far from its neighbours keeps much of
the energy of a bound one, since the data fix no isolated-atom energy, whereas MACE-OFF anchors each atom at its DFT
isolated-atom energy. Training MIRAP with these
energies fixed corrected the dissociation limit but did not prevent the bond breaks at 1500~K in our tests.

\begin{table}[H]
\caption[Bonds stretched inside Ace-(Ala)$_{15}$-Nme]{\textbf{Bonds stretched inside Ace-(Ala)$_{15}$-Nme}: energy from the starting structure (eV), mean of three
bonds of each kind, at the given bond length; the C$_\alpha$--H bond at 2.0~\AA\ split into the hydrogen, the carbon
and the carbon's other bonded neighbours. The three parts do not add up to the total; the rest, $-0.10$ to
$+0.23$~eV, is on the other atoms.}
\label{tab:stretch}
\begin{ruledtabular}
\begin{tabular}{lccccccccccc}
 & \multicolumn{2}{c}{N--H} & \multicolumn{2}{c}{C$_\alpha$--H} & \multicolumn{2}{c}{methyl C--H} &
 \multicolumn{2}{c}{C$_\alpha$--C$_\beta$} & \multicolumn{3}{c}{C$_\alpha$--H at 2~\AA: H / C / neighbours} \\
model & 2.0~\AA & 3.0~\AA & 2.0~\AA & 3.0~\AA & 2.0~\AA & 3.0~\AA & 2.5~\AA & 3.5~\AA & & & \\
\colrule
MIRAP-S & 1.47 & 1.50 & 1.97 & 1.80 & 2.23 & 2.14 & 2.94 & 3.14 & 0.42 & 2.02 & $-0.43$ \\
MIRAP-M & 1.53 & 1.58 & 1.75 & 1.68 & 2.10 & 2.11 & 2.95 & 3.22 & 0.49 & 1.57 & $-0.21$ \\
MIRAP-L & 1.17 & 1.20 & 1.40 & 1.46 & 1.62 & 1.79 & 2.83 & 3.01 & 0.18 & 1.45 & $-0.16$ \\
MIRAP-XL & 2.27 & 2.45 & 1.94 & 2.18 & 2.15 & 2.47 & 3.20 & 3.94 & 0.58 & 1.32 & $-0.02$ \\
MIRAP-X & 2.62 & 1.90 & 2.63 & 2.61 & 3.10 & 3.18 & 4.01 & 4.91 & 0.30 & 1.65 & 0.45 \\
MIRAP-2M & 1.96 & 2.05 & 2.12 & 2.07 & 2.37 & 2.48 & 2.73 & 2.96 & 0.85 & 1.58 & $-0.22$ \\
MIRAP-2XL & 2.20 & 1.97 & 1.60 & 1.97 & 2.08 & 2.56 & 3.67 & 4.20 & 0.30 & 1.27 & $-0.02$ \\
MACE-OFF23 S & 3.45 & 4.10 & 3.72 & 4.59 & 4.26 & 4.70 & 4.94 & 4.28 & 1.71 & 1.91 & $-0.02$ \\
MACE-OFF23 M & 2.57 & 3.02 & 2.82 & 3.92 & 3.22 & 3.93 & 4.68 & 4.52 & 0.92 & 1.85 & $-0.16$ \\
MACE-OFF24 M & 3.39 & 4.14 & 3.86 & 4.46 & 3.86 & 4.48 & 4.95 & 4.56 & 1.69 & 1.83 & 0.16 \\
\end{tabular}
\end{ruledtabular}
\end{table}

\clearpage
\section{UNEP16}
\label{sec:unep16}

This section gives the results on the 16-element alloy dataset that main-text Fig.~5f,g summarises: the test errors
per subset, the protocols of the properties and the properties of every element.

\begin{figure}[H]
\centering
\includegraphics[width=\textwidth]{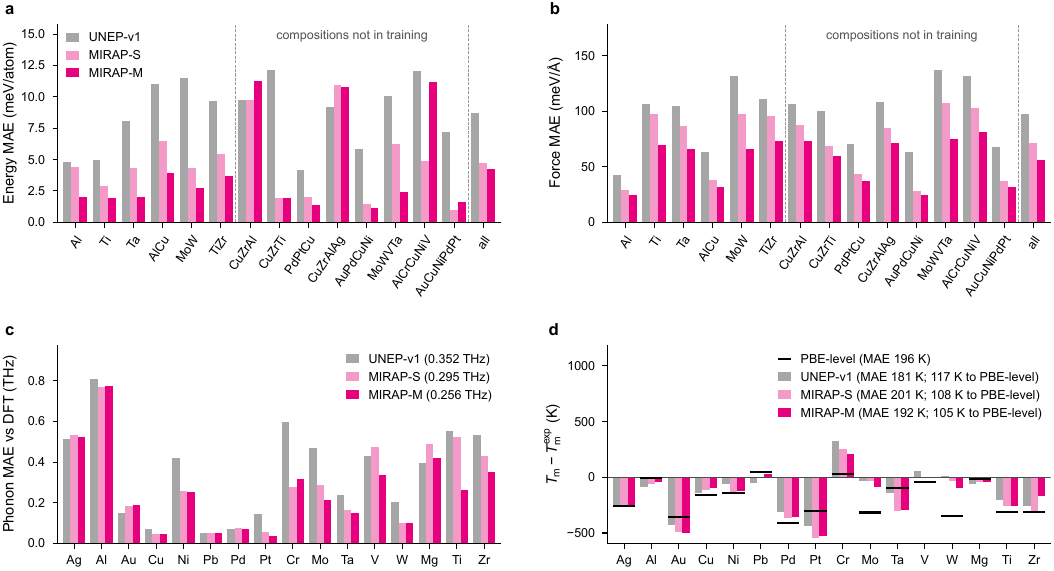}
\caption[MIRAP on the 16-element alloy dataset UNEP16]{\textbf{MIRAP on the 16-element alloy dataset UNEP16} (summarised in main-text Fig.~5f,g). MIRAP-S and
MIRAP-M trained on the UNEP16 training set, against the published UNEP-v1 (SNES-NEP n44). \textbf{a}, \textbf{b},
Energy and force MAEs on the 14 test subsets and the whole test set (``all''); the dashed lines
separate the elements and binaries, kinds of composition in training, from the ternary to quinary alloys, none of
whose element combinations is in training (stress errors: Table~\ref{tab:u16_subsets}). \textbf{c}, MAE
of the phonon dispersions against DFT per element (Fig.~\ref{fig:u16_phonons}; mean over the elements in the
legend). \textbf{d}, Deviation of the melting points from experiment, from two-phase coexistence simulations; black
bars: the PBE-level values of Table~\ref{tab:u16_props} (in the legend the MAE against experiment and against the
PBE-level values). Elastic constants, vacancy formation energies and surface energies: Tables~\ref{tab:u16_props},
\ref{tab:u16_elastic} and \ref{tab:u16_surface}. UNEP-v1 values of \textbf{c} and \textbf{d} from the TorchNEP evaluation.}
\label{fig:unep16}
\end{figure}

\textit{Test subsets.} The test set of the UNEP16 dataset~\cite{song2024general} holds 1,673 frames in 14 subsets:
the elements Al, Ti and Ta and the binaries Al--Cu, Mo--W and Ti--Zr, kinds of composition that occur in training,
and eight ternary to quinary alloys, none of whose element combinations does (Table~\ref{tab:u16_subsets}; energy and force errors also in
Fig.~\ref{fig:unep16}a,b). UNEP-v1
is the published model, evaluated with the same script.

\begin{table}[H]
\caption[UNEP16 test errors per subset]{\textbf{UNEP16 test errors per subset}: energy (meV/atom) / force (meV/\AA) / stress (GPa) MAEs
(stress over the six components of the frames with a virial label). Above the line the elements and
binaries, kinds of composition in training; below it the ternary to quinary alloys, none of whose element
combinations is in training.}
\label{tab:u16_subsets}
\begin{ruledtabular}
\begin{tabular}{lrccc}
subset & frames & UNEP-v1 & MIRAP-S & MIRAP-M \\
\colrule
Al & 103 & 4.8 / 43 / 0.20 & 4.4 / 29 / 0.19 & 2.0 / 25 / 0.18 \\
Ti & 103 & 5.0 / 107 / 0.25 & 2.9 / 98 / 0.18 & 1.9 / 70 / 0.12 \\
Ta & 103 & 8.1 / 105 / 0.23 & 4.3 / 87 / 0.19 & 2.0 / 66 / 0.11 \\
AlCu & 124 & 11.0 / 63 / 0.34 & 6.5 / 38 / 0.21 & 3.9 / 32 / 0.18 \\
MoW & 124 & 11.5 / 132 / 0.44 & 4.3 / 97 / 0.28 & 2.7 / 66 / 0.15 \\
TiZr & 124 & 9.6 / 111 / 0.24 & 5.4 / 96 / 0.15 & 3.7 / 73 / 0.11 \\
\colrule
CuZrAl & 124 & 9.8 / 107 / 0.30 & 9.7 / 87 / 0.12 & 11.2 / 73 / 0.11 \\
CuZrTi & 124 & 12.2 / 100 / 0.28 & 1.9 / 69 / 0.09 & 1.9 / 59 / 0.07 \\
PdPtCu & 124 & 4.2 / 70 / 0.21 & 2.0 / 43 / 0.13 & 1.4 / 37 / 0.09 \\
CuZrAlAg & 124 & 9.2 / 108 / 0.33 & 11.0 / 85 / 0.11 & 10.8 / 71 / 0.11 \\
AuPdCuNi & 124 & 5.8 / 63 / 0.20 & 1.5 / 28 / 0.05 & 1.1 / 25 / 0.04 \\
MoWVTa & 124 & 10.1 / 137 / 0.54 & 6.2 / 107 / 0.25 & 2.4 / 75 / 0.13 \\
AlCrCuNiV & 124 & 12.1 / 131 / 0.63 & 4.9 / 103 / 0.24 & 11.2 / 81 / 0.18 \\
AuCuNiPdPt & 124 & 7.2 / 68 / 0.19 & 1.0 / 37 / 0.07 & 1.6 / 32 / 0.03 \\
\colrule
all & 1,673 & 8.7 / 97 / 0.32 & 4.8 / 71 / 0.16 & 4.2 / 57 / 0.11 \\
\end{tabular}
\end{ruledtabular}
\end{table}

\begin{figure}[H]
\centering
\includegraphics[width=\textwidth]{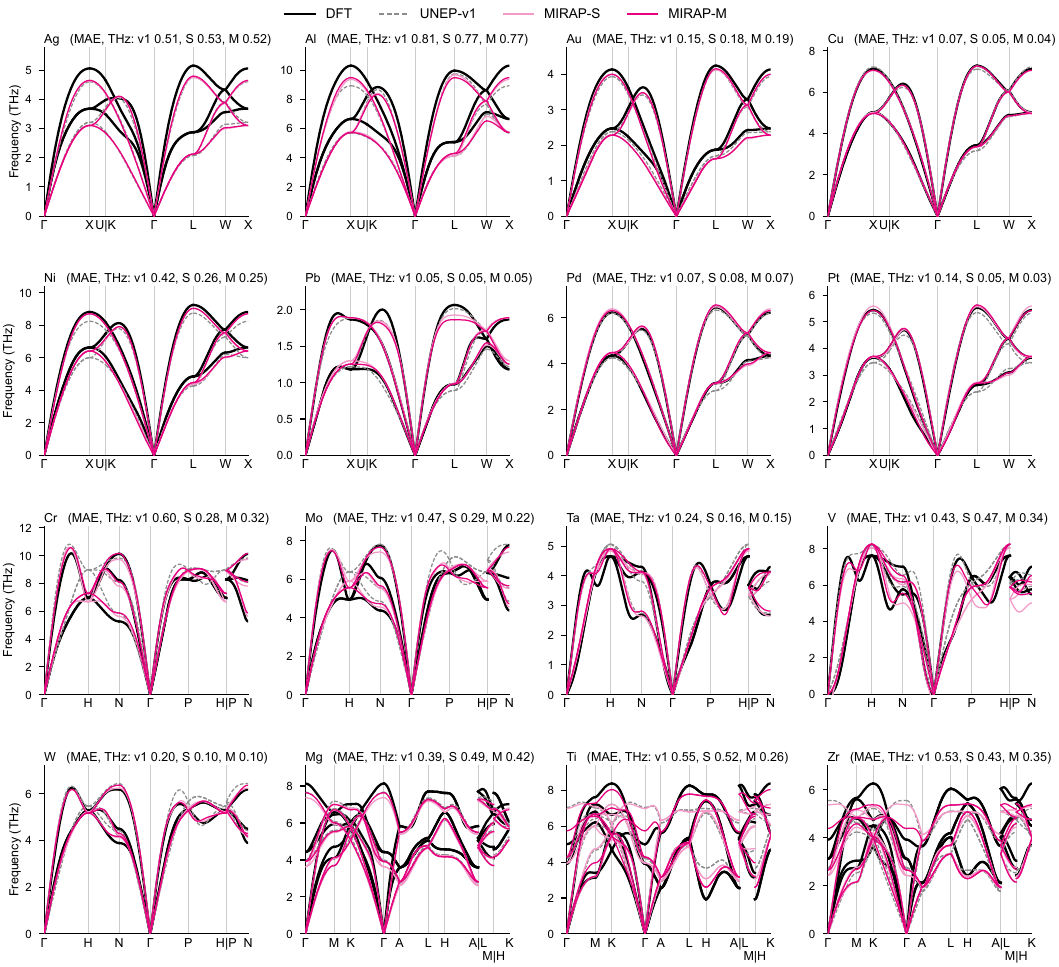}
\caption[Phonon dispersions of the 16 UNEP16 elements]{\textbf{Phonon dispersions of the 16 UNEP16 elements}: DFT (black), UNEP-v1 (grey, dashed), MIRAP-S and
MIRAP-M along the high-symmetry path of each structure (frequencies sorted at each $q$-point; a label A$|$B marks a
jump in the path). Above each panel the MAEs of the three models (Supplementary Fig.~\ref{fig:unep16}c,
Table~\ref{tab:u16_props}).}
\label{fig:u16_phonons}
\end{figure}

\textit{Property protocols.} The properties follow the TorchNEP evaluation~\cite{wu2026torchnep} of the published
models with MDAPY 1.0.7~\cite{mdapy}
and phonopy~\cite{phonopy}, MIRAP through its ASE calculator in float64. Each element starts from its experimental lattice
constants (fcc Ag, Al, Au, Cu, Ni, Pb, Pd, Pt; bcc Cr, Mo, Ta, V, W; hcp Mg, Ti, Zr); all relaxations use FIRE
with the cell free unless stated. Vacancy formation energies:
$4\times4\times4$ cells (256 atoms for fcc, 128 for bcc and hcp) relaxed with the cell, one atom removed and the
atoms relaxed at fixed cell, $E_\text{v} = E_{N-1} - (N-1)E_N/N$ with $E_N$ the energy of the perfect cell of $N$
atoms and $E_{N-1}$ that of the cell with the vacancy. Surface energies: the \{100\}, \{110\} and \{111\}
surfaces of the cubic metals and the basal, prismatic (10$\bar1$0) and pyramidal (10$\bar1$1) surfaces of the hcp
metals (the (10$\bar1$1) slab built from two directions in that plane), six-layer slabs with the box height raised 2.5-fold, atoms relaxed to 10$^{-3}$~eV/\AA,
$\gamma = (E_\text{slab} - N E_\text{bulk})/2A$ with $N$ the atoms of the slab, $E_\text{bulk}$ the energy per atom of
the relaxed bulk and $A$ the area of one face. The prismatic and pyramidal planes of hcp alternate narrow and wide
spacings; their slabs are cut in a wide gap, the termination of lowest energy, for which the DFT reference is given.
Cut in a narrow gap, as in the TorchNEP evaluation, they come out 0.16--0.54~J/m$^2$ higher with each of the three
models, so these six values of UNEP-v1 were recomputed here. Phonons: the unit cell relaxed with each model, finite
displacements of 0.01~\AA{} in a supercell at least 15~\AA{} thick in every direction, and 501 $q$-points per segment
of the high-symmetry path of the UNEP-v1-relaxed cell, the $q$-points of the DFT dispersions. The frequencies are
sorted at each $q$-point and compared with DFT branch by branch; the error is the mean over branches, segments and
$q$-points (Fig.~\ref{fig:u16_phonons}). The DFT references are those of the TorchNEP evaluation, from
Refs.~\cite{de2015charting,tran2016surface,song2024general}; the phonon dispersions were computed in the UNEP16
work~\cite{song2024general} with the DFT settings of its training data (VASP, PBE, 600~eV, $\Gamma$-centred
$k$-point spacing of 0.2~\AA$^{-1}$, Gaussian smearing of 0.02~eV). In Ag and Al the
three models agree with one another better than with the DFT dispersions. Melting points: two-phase coexistence~\cite{morris1994melting}. Cells of about $70\times35\times35$~\AA{}
(3,840--8,450 atoms) are equilibrated by NPT at $T_0/2$ for 20~ps, the half with $x$ above the middle is melted by a
Langevin thermostat at $2T_0$ for 40~ps while the other half is held rigid, and the whole cell then evolves at zero
pressure (NPH) for 500~ps. $T_\text{m}$ is the mean temperature of the last 50~ps; a run is accepted when the
fraction of atoms that polyhedral template matching~\cite{larsen2016robust} does not assign to a crystal structure
lies between 0.25 and 0.76, otherwise it is repeated with another $T_0$ (higher after complete solidification, lower
after complete melting). The first $T_0$ is 50~K above an estimate of the melting point of UNEP-v1, as in the
evaluation of the published models. Where several runs were accepted, $T_\text{m}$ is their mean
(Table~\ref{tab:u16_props}); the two values agree to within 15~K except for Ti (50 and 107~K for MIRAP-S and
MIRAP-M). As for UNEP-v1, Ti starts from its hcp ground state.

\begin{table}[H]
\caption[UNEP16 elemental properties]{\textbf{UNEP16 elemental properties}: vacancy formation energy $E_\text{v}$ against DFT, MAE
of the phonon dispersions against DFT (Supplementary Fig.~\ref{fig:u16_phonons}) and melting point $T_\text{m}$
from two-phase coexistence against experiment and against a PBE-level reference, one value per element from PBE
calculations or from potentials trained on PBE data: $^a$potentials trained on PBE, two-phase coexistence, Ti with
hcp as the solid as in our runs~\cite{andolina2024predicting} (Al, Cu, Mg, Ti from the text, the others read from its
Fig.~3A, about $\pm10$~K); $^b$DFT molecular dynamics, small-cell coexistence, with the semicore p states in the
valence~\cite{hong2021theoretical}; $^c$DFT free energies including the electronic excitations~\cite{zhu2024melting};
$^d$a non-magnetic potential trained on PBE, two-phase
coexistence~\cite{khazieva2025accuracy}. S, M: MIRAP-S and -M. Last rows: the MAEs over the 16
elements.}
\label{tab:u16_props}
\begin{ruledtabular}
\begin{tabular}{lcccccccccccc}
 & \multicolumn{4}{c}{$E_\text{v}$ (eV)} & \multicolumn{3}{c}{phonon MAE (THz)} & \multicolumn{5}{c}{$T_\text{m}$ (K)} \\
element & DFT & UNEP-v1 & S & M & UNEP-v1 & S & M & exp. & PBE-level & UNEP-v1 & S & M \\
\colrule
Ag & 0.96 & 0.80 & 0.78 & 0.79 & 0.51 & 0.53 & 0.52 & 1235 & 980$^a$ & 970 & 981 & 987 \\
Al & 0.55 & 0.61 & 0.73 & 0.71 & 0.81 & 0.77 & 0.77 & 933 & 923$^a$ & 842 & 872 & 894 \\
Au & 0.51 & 0.57 & 0.46 & 0.43 & 0.15 & 0.18 & 0.19 & 1337 & 980$^a$ & 905 & 845 & 837 \\
Cu & 1.12 & 1.03 & 1.08 & 1.07 & 0.07 & 0.05 & 0.04 & 1358 & 1197$^a$ & 1216 & 1241 & 1266 \\
Ni & 1.41 & 1.42 & 1.52 & 1.50 & 0.42 & 0.26 & 0.25 & 1728 & 1590$^a$ & 1671 & 1591 & 1605 \\
Pb & 0.39 & 0.44 & 0.48 & 0.49 & 0.05 & 0.05 & 0.05 & 601 & 650$^a$ & 553 & 607 & 634 \\
Pd & 1.23 & 1.19 & 1.35 & 1.26 & 0.07 & 0.08 & 0.07 & 1828 & 1420$^a$ & 1514 & 1465 & 1471 \\
Pt & 0.68 & 1.04 & 1.03 & 0.78 & 0.14 & 0.05 & 0.03 & 2041 & 1740$^a$ & 1600 & 1492 & 1511 \\
Cr & 2.54 & 3.05 & 2.99 & 2.85 & 0.60 & 0.28 & 0.32 & 2180 & 2212$^d$ & 2504 & 2437 & 2385 \\
Mo & 2.77 & 3.08 & 2.90 & 2.87 & 0.47 & 0.29 & 0.22 & 2896 & 2580$^a$ & 2860 & 2860 & 2812 \\
Ta & 2.82 & 2.80 & 2.63 & 2.87 & 0.24 & 0.16 & 0.15 & 3290 & 3194$^b$ & 3148 & 2990 & 2993 \\
V & 2.28 & 2.35 & 2.28 & 2.42 & 0.43 & 0.47 & 0.34 & 2183 & 2140$^c$ & 2243 & 2186 & 2184 \\
W & 3.34 & 3.74 & 3.54 & 3.40 & 0.20 & 0.10 & 0.10 & 3695 & 3349$^c$ & 3706 & 3665 & 3596 \\
Mg & 0.85 & 0.80 & 0.82 & 0.83 & 0.39 & 0.49 & 0.42 & 923 & 911$^a$ & 862 & 880 & 882 \\
Ti & 2.00 & 2.37 & 2.34 & 2.27 & 0.55 & 0.52 & 0.26 & 1941 & 1633$^a$ & 1733 & 1687 & 1686 \\
Zr & 2.00 & 2.20 & 2.45 & 2.40 & 0.53 & 0.43 & 0.35 & 2128 & 1820$^a$ & 1869 & 1810 & 1961 \\
\colrule
MAE & & 0.17 & 0.18 & 0.13 & 0.35 & 0.30 & 0.26 & & 196 & 181 & 201 & 192 \\
MAE to PBE-level & & & & & & & & & & 117 & 108 & 105 \\
\end{tabular}
\end{ruledtabular}
\end{table}

\textit{Elastic constants.} Cells of 108 (fcc, $3\times3\times3$), 128 (bcc,
$4\times4\times4$) and 108 atoms (hcp, orthogonal $3\times3\times3$) relaxed to 10$^{-4}$~eV/\AA, normal and shear
strains of $\pm0.5$ and $\pm1\%$ with the atoms relaxed at fixed cell, and the constants fitted to the stresses minus
the equilibrium stress; $C_{11}$, $C_{12}$ and $C_{44}$ are scored for the cubic metals and $C_{11}$, $C_{12}$,
$C_{13}$, $C_{33}$ and $C_{44}$ for the hcp ones (Table~\ref{tab:u16_elastic}).

\begin{table}[H]
\caption[UNEP16 elastic constants]{\textbf{UNEP16 elastic constants} (GPa) against DFT~\cite{de2015charting}. MAEs over the 54 constants: UNEP-v1
10.7, MIRAP-S 9.7 and MIRAP-M 8.6~GPa. For $C_{44}$ of V
(16~GPa) the phonons computed with the DFT settings of UNEP16 (Fig.~\ref{fig:u16_phonons}) give a value close to
zero: their transverse acoustic frequencies along $\Gamma$--H near $\Gamma$ correspond to $C_{44} \approx -0.3$~GPa.}
\label{tab:u16_elastic}
\begin{ruledtabular}
\begin{tabular}{llrrrrllrrrr}
 & & DFT & UNEP-v1 & MIRAP-S & MIRAP-M & & & DFT & UNEP-v1 & MIRAP-S & MIRAP-M \\
\colrule
Ag & $C_{11}$ & 100 & 110 & 110 & 111 & Mo & $C_{11}$ & 472 & 462 & 457 & 471 \\
 & $C_{12}$ & 82 & 82 & 80 & 81 &  & $C_{12}$ & 158 & 174 & 167 & 157 \\
 & $C_{44}$ & 41 & 42 & 41 & 42 &  & $C_{44}$ & 106 & 88 & 124 & 112 \\
Al & $C_{11}$ & 104 & 121 & 122 & 119 & Ta & $C_{11}$ & 265 & 262 & 245 & 255 \\
 & $C_{12}$ & 73 & 54 & 57 & 58 &  & $C_{12}$ & 158 & 166 & 172 & 163 \\
 & $C_{44}$ & 32 & 39 & 35 & 35 &  & $C_{44}$ & 69 & 47 & 39 & 48 \\
Au & $C_{11}$ & 144 & 155 & 157 & 155 & V & $C_{11}$ & 276 & 333 & 271 & 261 \\
 & $C_{12}$ & 134 & 118 & 130 & 132 &  & $C_{12}$ & 131 & 123 & 143 & 149 \\
 & $C_{44}$ & 29 & 33 & 26 & 24 &  & $C_{44}$ & 16 & 19 & $-4$ & 2 \\
Cu & $C_{11}$ & 180 & 176 & 172 & 173 & W & $C_{11}$ & 510 & 506 & 512 & 520 \\
 & $C_{12}$ & 127 & 128 & 120 & 121 &  & $C_{12}$ & 201 & 208 & 204 & 197 \\
 & $C_{44}$ & 78 & 79 & 81 & 80 &  & $C_{44}$ & 143 & 122 & 165 & 156 \\
Ni & $C_{11}$ & 276 & 273 & 253 & 241 & Mg & $C_{11}$ & 58 & 63 & 62 & 64 \\
 & $C_{12}$ & 159 & 179 & 174 & 181 &  & $C_{12}$ & 30 & 28 & 28 & 27 \\
 & $C_{44}$ & 132 & 113 & 114 & 114 &  & $C_{13}$ & 22 & 20 & 21 & 21 \\
Pb & $C_{11}$ & 47 & 49 & 51 & 51 &  & $C_{33}$ & 66 & 73 & 73 & 74 \\
 & $C_{12}$ & 32 & 36 & 37 & 37 &  & $C_{44}$ & 20 & 17 & 17 & 19 \\
 & $C_{44}$ & 18 & 15 & 16 & 14 & Ti & $C_{11}$ & 177 & 173 & 162 & 171 \\
Pd & $C_{11}$ & 187 & 191 & 195 & 184 &  & $C_{12}$ & 83 & 94 & 84 & 85 \\
 & $C_{12}$ & 147 & 150 & 157 & 161 &  & $C_{13}$ & 76 & 69 & 67 & 70 \\
 & $C_{44}$ & 71 & 72 & 69 & 69 &  & $C_{33}$ & 191 & 208 & 236 & 198 \\
Pt & $C_{11}$ & 303 & 305 & 287 & 268 &  & $C_{44}$ & 42 & 40 & 47 & 54 \\
 & $C_{12}$ & 220 & 227 & 231 & 242 & Zr & $C_{11}$ & 144 & 141 & 144 & 137 \\
 & $C_{44}$ & 54 & 72 & 49 & 49 &  & $C_{12}$ & 65 & 82 & 82 & 66 \\
Cr & $C_{11}$ & 499 & 578 & 496 & 499 &  & $C_{13}$ & 67 & 62 & 66 & 69 \\
 & $C_{12}$ & 139 & 123 & 132 & 143 &  & $C_{33}$ & 162 & 138 & 172 & 170 \\
 & $C_{44}$ & 102 & 85 & 106 & 118 &  & $C_{44}$ & 26 & 21 & 38 & 35 \\
\end{tabular}
\end{ruledtabular}
\end{table}

\textit{Surface energies.} Over the 48 surfaces the MAE against DFT falls from 0.086~J/m$^2$ for UNEP-v1 to 0.061
for MIRAP-S and 0.049 for MIRAP-M (Table~\ref{tab:u16_surface}). All three models place the surfaces of Ti below
DFT, by 0.17--0.43~J/m$^2$.

\begin{table}[H]
\caption[UNEP16 surface energies]{\textbf{UNEP16 surface energies} (J/m$^2$) against DFT~\cite{tran2016surface}: the
\{100\}, \{110\} and \{111\} surfaces of the cubic metals and the basal, prismatic and pyramidal surfaces of the hcp
metals, the latter two with the low-energy termination. Last row: the MAEs over the 48 surfaces.}
\label{tab:u16_surface}
\begin{ruledtabular}
\begin{tabular}{llrrrrllrrrr}
 & & DFT & UNEP-v1 & MIRAP-S & MIRAP-M & & & DFT & UNEP-v1 & MIRAP-S & MIRAP-M \\
\colrule
Ag & (100) & 0.82 & 0.82 & 0.82 & 0.83 & Cr & (100) & 3.63 & 3.59 & 3.63 & 3.71 \\
 & (110) & 0.87 & 0.86 & 0.86 & 0.87 &  & (110) & 3.22 & 3.09 & 3.25 & 3.24 \\
 & (111) & 0.76 & 0.73 & 0.70 & 0.72 &  & (111) & 3.44 & 3.53 & 3.50 & 3.53 \\
Al & (100) & 0.91 & 0.92 & 0.96 & 0.96 & Mo & (100) & 3.18 & 3.10 & 3.23 & 3.23 \\
 & (110) & 0.98 & 0.97 & 0.97 & 0.97 &  & (110) & 2.78 & 2.68 & 2.81 & 2.80 \\
 & (111) & 0.77 & 0.86 & 0.80 & 0.80 &  & (111) & 2.96 & 3.09 & 3.05 & 3.03 \\
Au & (100) & 0.86 & 0.90 & 0.88 & 0.89 & Ta & (100) & 2.47 & 2.75 & 2.53 & 2.48 \\
 & (110) & 0.91 & 0.90 & 0.89 & 0.89 &  & (110) & 2.34 & 2.37 & 2.42 & 2.34 \\
 & (111) & 0.71 & 0.74 & 0.70 & 0.70 &  & (111) & 2.70 & 2.80 & 2.83 & 2.72 \\
Cu & (100) & 1.47 & 1.47 & 1.42 & 1.44 & V & (100) & 2.38 & 2.74 & 2.45 & 2.41 \\
 & (110) & 1.56 & 1.56 & 1.52 & 1.53 &  & (110) & 2.41 & 2.43 & 2.43 & 2.40 \\
 & (111) & 1.34 & 1.32 & 1.25 & 1.27 &  & (111) & 2.70 & 2.74 & 2.75 & 2.72 \\
Ni & (100) & 2.21 & 2.19 & 2.23 & 2.27 & W & (100) & 3.95 & 3.84 & 3.99 & 4.04 \\
 & (110) & 2.29 & 2.34 & 2.37 & 2.37 &  & (110) & 3.23 & 3.17 & 3.29 & 3.30 \\
 & (111) & 1.92 & 1.97 & 1.99 & 1.96 &  & (111) & 3.47 & 3.70 & 3.68 & 3.57 \\
Pb & (100) & 0.33 & 0.29 & 0.29 & 0.31 & Mg & (0001) & 0.51 & 0.61 & 0.57 & 0.59 \\
 & (110) & 0.33 & 0.32 & 0.31 & 0.32 &  & (10$\bar1$0) & 0.60 & 0.64 & 0.61 & 0.62 \\
 & (111) & 0.26 & 0.26 & 0.26 & 0.26 &  & (10$\bar1$1) & 0.63 & 0.65 & 0.62 & 0.64 \\
Pd & (100) & 1.52 & 1.48 & 1.55 & 1.56 & Ti & (0001) & 2.15 & 1.82 & 1.96 & 1.93 \\
 & (110) & 1.57 & 1.57 & 1.64 & 1.64 &  & (10$\bar1$0) & 2.22 & 1.89 & 1.94 & 2.05 \\
 & (111) & 1.36 & 1.34 & 1.38 & 1.36 &  & (10$\bar1$1) & 2.25 & 1.82 & 1.86 & 1.89 \\
Pt & (100) & 1.86 & 1.77 & 1.84 & 1.84 & Zr & (0001) & 1.60 & 1.41 & 1.52 & 1.52 \\
 & (110) & 1.87 & 1.82 & 1.90 & 1.87 &  & (10$\bar1$0) & 1.66 & 1.49 & 1.58 & 1.64 \\
 & (111) & 1.49 & 1.46 & 1.50 & 1.46 &  & (10$\bar1$1) & 1.57 & 1.48 & 1.53 & 1.54 \\
\colrule
 & & & & & & MAE & & & 0.086 & 0.061 & 0.049 \\
\end{tabular}
\end{ruledtabular}
\end{table}

\clearpage
\bibliography{myref}